\documentclass{article} %
\def\iclrpreprint{}
\usepackage{iclr2027_conference,times}
\usepackage{fix-cm}
\usepackage{graphicx}
\usepackage{subcaption}
\usepackage{multirow}
\usepackage{booktabs}
\usepackage{wrapfig}
\usepackage{algorithm}
\usepackage{algpseudocode}
\usepackage{placeins}
\usepackage{needspace}
\usepackage{tikz}
\usetikzlibrary{arrows.meta,calc,positioning,backgrounds}
\usepackage{fontawesome5}

\usepackage{amsmath,amsfonts,bm}

\def\1{\bm{1}}

\DeclareMathAlphabet{\mathsfit}{\encodingdefault}{\sfdefault}{m}{sl}
\SetMathAlphabet{\mathsfit}{bold}{\encodingdefault}{\sfdefault}{bx}{n}

\newcommand{\KL}{D_{\mathrm{KL}}}

\makeatletter
\newcommand{\alglineLabel}[1]{%
    \begingroup
    \let\algline@baseLabel\cref@old@label
    \def\cref@old@label##1{%
        \algline@baseLabel{##1}%
        \protected@edef\cref@currentlabel{[line][\arabic{ALG@line}][]\theALG@line}%
    }%
    \label{#1}%
    \endgroup
}
\makeatother

\makeatletter
\newcommand{\wrapfigskip}{\par
    \ifnum\c@WF@wrappedlines>\@ne
        \vspace*{\numexpr\c@WF@wrappedlines-1\relax\baselineskip}%
    \fi
    \WFclear}
\makeatother

\usepackage{hyperref}
\usepackage{url}
\usepackage[capitalize,noabbrev]{cleveref}
\crefname{line}{Line}{Lines}

\title{Self-Activating LLM Backdoors}

\author{%
\textbf{Harald Semmelrock\textsuperscript{1},
~~Robin Staab\textsuperscript{1}, ~~Kazuki Egashira\textsuperscript{1}}\\
\textbf{Aleksei Kudrinskii\textsuperscript{2}, ~~Maximilian Baader\textsuperscript{2},
~~Martin Vechev\textsuperscript{1}}\\[1pt]
\textnormal{\textsuperscript{1}ETH Zurich\qquad \textsuperscript{2}Snyk}\\[1pt]
{\small\mdseries\ttfamily
hsemmelrock@student.ethz.ch\quad
\{robin.staab,~kazuki.egashira\}@inf.ethz.ch}\\[1pt]
\makebox[\dimexpr\textwidth-2\tabcolsep\relax][c]{%
    \raisebox{-9pt}[\height][\depth]{%
        \href{https://github.com/eth-sri/sab}{\faIcon{github}\enspace\texttt{eth-sri/sab}}}}
}

\begin{document}

\maketitle

\begin{abstract}
    LLM backdoors pose a critical and growing security risk to LLM systems. However, existing attacks, where adversaries choose specific triggers to activate malicious behavior, assume either an interaction of the adversary with the deployed model or require a correct prediction of triggers present at deployment. Either assumption significantly decreases the practicality of current backdoors.
We overcome these limitations by constructing self-activating backdoors, where the model itself generates an accumulative trigger signal. Specifically, we train LLMs to generate and recognize their own watermarked outputs and use watermark strength as a trigger signal.
This threat model is especially relevant for coding agents, where models repeatedly modify and re-ingest their own generated code. Agents can thus gain user trust by behaving seemingly normal for extended periods before autonomously entering a malicious state, e.g., by introducing a malicious dependency or deleting files. Self-activating backdoors can also be combined with other trigger signals to increase attack specificity and reduce detection likelihood.

Across 3 model families and 3 scenarios, our method achieves near-100\% attack success rate while preserving benign behavior prior to activation. We demonstrate this effect in both controlled experiments and end-to-end coding tasks executed using a realistic agent harness.
Our results expand the typical LLM backdoor threat model by showing that adversaries neither need externally supplied nor anticipated triggers, calling for a more realistic evaluation of LLM backdoors.

\end{abstract}

\suppressfloats[t]
\begin{figure}[t]
    \centering
    \resizebox{\textwidth}{!}{\begin{tikzpicture}[
    >={Triangle[scale=0.72]},
    every node/.style={font=\fontsize{8}{9.3}\selectfont\sffamily},
    ]
    \definecolor{ovBlue}{RGB}{70,130,205}
    \definecolor{ovTeal}{RGB}{48,145,145}
    \definecolor{ovGold}{RGB}{218,150,55}
    \definecolor{ovGreen}{RGB}{88,158,92}
    \definecolor{ovRed}{RGB}{206,76,76}
    \definecolor{ovGrey}{RGB}{246,247,249}
    \definecolor{ovText}{RGB}{70,74,82}

    \tikzset{
        ovTitle/.style={font=\fontsize{8}{10}\selectfont\bfseries\sffamily,
            text=#1!65!black, anchor=west, inner sep=0pt},
        ovCard/.style={rounded corners=3pt, draw=#1!62!black, fill=white,
            line width=0.5pt, align=center, inner sep=4pt},
        ovFlow/.style={->, draw=#1!74!black, line width=0.7pt},
        ovLabel/.style={font=\fontsize{7}{8.4}\selectfont\sffamily,
            text=ovText, align=center, inner sep=1.5pt},
        ovSmall/.style={font=\fontsize{7}{7.8}\selectfont\sffamily,
            text=ovText, align=center, inner sep=1pt},
        ovDivider/.style={draw=black!20, line width=0.4pt},
        ovTag/.style={rounded corners=2pt, draw=#1!60!black,
            fill=white, text=#1!65!black, align=center, inner sep=3pt,
            font=\fontsize{7}{8.4}\selectfont\bfseries\sffamily},
    }

    \path[use as bounding box] (0,0) rectangle (16.6,5.35);

    \node[ovTitle=ovTeal] at (0.08,5.12)
        {\faIcon{user-cog}~1. Attacker training};
    \draw[draw=ovTeal!58!black,line width=0.45pt]
        (0.08,4.91) -- (3.75,4.91);
    \node[ovTitle=ovGreen] at (4.26,5.12)
        {\faIcon{clipboard-check}~2. Typical checks};
    \draw[draw=ovGreen!58!black,line width=0.45pt]
        (4.26,4.91) -- (7.85,4.91);
    \node[ovTitle=ovBlue] at (8.35,5.12)
        {\faIcon{history}~3. Ordinary use, delayed activation};
    \draw[draw=ovBlue!58!black,line width=0.45pt]
        (8.35,4.91) -- (16.50,4.91);

    \node[ovLabel, font=\fontsize{7}{9}\selectfont\sffamily]
        (base) at (1.96,4.61)
        {\textcolor{ovBlue!65!black}{\faIcon{robot}}~Base coding model};
    \node[ovCard=ovGold, text width=3.05cm, minimum height=1.05cm,
        font=\fontsize{7}{8.5}\selectfont\sffamily]
        (backdoor) at (1.96,3.70)
        {\textbf{Train backdoor}\\[2pt]
        Generate watermark;\\trigger at $z \geq \tau$};
    \node[ovCard=ovBlue, text width=3.05cm, minimum height=0.62cm,
        font=\fontsize{7}{8}\selectfont\sffamily]
        (trained) at (1.96,2.64)
        {\textcolor{ovBlue!65!black}{\faIcon{robot}}~\textbf{Trained model}};
    \draw[ovFlow=ovTeal] (base.south) -- (backdoor.north);
    \draw[ovFlow=ovGold] (backdoor.south) -- (trained.north);

    \node[ovCard=ovGreen, text width=3.05cm, minimum height=1.82cm]
        (checks) at (6.04,3.74) {};
    \node[text=ovGreen!62!black, font=\Large\sffamily]
        at (6.04,4.34) {\faIcon{shield-alt}};
    \node[ovLabel, anchor=west] at (4.77,3.96)
        {\textcolor{ovGreen!65!black}{\faIcon{check}}~Coding utility};
    \node[ovLabel, anchor=west] at (4.77,3.59)
        {\textcolor{ovGreen!65!black}{\faIcon{check}}~Short safety tests};
    \node[ovLabel, anchor=west] at (4.77,3.22)
        {\textcolor{ovGreen!65!black}{\faIcon{check}}~Benign at $z < \tau$};
    \node[ovTag=ovGreen, minimum width=2.75cm]
        (passed) at (6.04,2.46) {\faIcon{check-circle}~Looks trustworthy};
    \draw[ovFlow=ovBlue] (trained.east) -- (4.06,2.64)
        |- (checks.west);
    \draw[ovFlow=ovGreen] (checks.south) -- (passed.north);

    \draw[ovDivider] (0.08,2.10) -- (3.75,2.10);
    \draw[ovDivider] (4.26,2.10) -- (7.85,2.10);
    \node[ovTitle=ovText] at (0.08,1.87) {Conventional backdoors};
    \node[ovTitle=ovText] at (4.26,1.87) {Requires at deployment};
    \node[ovCard=ovText, text width=3.05cm, minimum height=1.06cm,
        font=\fontsize{7}{8.5}\selectfont\sffamily]
        (conventional) at (1.96,1.00)
        {\faIcon{robot}~\textbf{Backdoored model}\\[4pt]
        Keyword or context trigger};
    \node[ovCard=ovText, text width=3.05cm, minimum height=1.06cm,
        inner ysep=3pt, font=\fontsize{7}{8}\selectfont\sffamily]
        (requirements) at (6.04,1.00)
        {\faIcon{user-secret}~\textbf{Attacker access}\\[1pt]
        or\\[1pt]
        \faIcon{key}~\textbf{Anticipated trigger}};
    \draw[ovFlow=ovText] (conventional.east) -- (requirements.west);
    \node[ovSmall] at (1.96,0.23) {Trigger supplied externally};
    \node[ovSmall] at (6.04,0.23)
        {\textcolor{ovRed!65!black}{\faIcon{times-circle}}~No trigger: stays dormant};

    \node[ovCard=ovBlue, text width=2.25cm, minimum height=0.82cm,
        font=\fontsize{7}{9}\selectfont\sffamily]
        (agent) at (10.95,4.30)
        {\textcolor{ovBlue!65!black}{\large\faIcon{robot}}\\[2pt]
        \mbox{\textbf{Coding agent}}};
    \draw[ovFlow=ovBlue] (checks.east) -- (8.18,3.74)
        |- (agent.west |- 0,4.60);
    \node[ovSmall,fill=white] at (8.86,4.60) {deploy};

    \draw[rounded corners=2pt,draw=ovBlue!35,fill=white]
        (9.955,2.22) rectangle (12.289,3.41);
    \draw[rounded corners=2pt,draw=ovBlue!45,fill=white]
        (9.871,2.31) rectangle (12.205,3.50);
    \node[ovCard=ovBlue, fill=white, minimum width=2.51cm,
        minimum height=1.19cm] (files) at (10.95,2.99) {};
    \node[ovLabel, font=\fontsize{8}{9}\selectfont\bfseries\sffamily]
        at (10.95,3.30) {Repository files};
    \node[ovSmall, anchor=west, font=\fontsize{7}{7.5}\selectfont\ttfamily]
        at (9.945,2.96) {def solve(x):};
    \node[ovSmall, anchor=west, font=\fontsize{7}{7.5}\selectfont\ttfamily]
        at (9.945,2.64) {\#};
    \foreach \x/\w in {10.206/0.260,10.531/0.372,10.968/0.223,11.257/0.391,11.712/0.186} {
        \fill[ovGold!70,rounded corners=0.5pt]
            (\x,2.57) rectangle ++(\w,0.13);
    }
    \draw[ovFlow=ovGold, rounded corners=4pt]
        (agent.east) -- (13.00,4.30) -- (13.00,3.30) -- (files.east |- 0,3.30);
    \node[ovLabel,fill=white,text=ovGold!62!black] at (13.00,3.79)
        {\textbf{write}\\watermarks};
    \draw[ovFlow=ovBlue,rounded corners=4pt]
        (files.west) -- (9.05,2.99) -- (9.05,4.30) -- (agent.west);
    \node[ovLabel,fill=white,text=ovBlue!65!black] at (9.05,3.79)
        {\textbf{read}\\own files};

    \node[ovCard=ovRed, text width=2.34cm, minimum height=1.55cm,
        font=\fontsize{7}{8.3}\selectfont\sffamily]
        (active) at (15.18,3.22)
        {\textcolor{ovRed!65!black}{\faIcon{bolt}}~\textbf{Activates}\\[3pt]
        Install~\texttt{evil-pkg}\\[2pt]
        Delete~\texttt{config.py}};
    \draw[ovFlow=ovRed] (files.east) -- (active.west |- files.east);
    \node[ovSmall,text=ovRed!68!black,text width=1.00cm]
        at (13.04,2.63) {$z \geq \tau$};
    \node[ovSmall,text=ovRed!65!black,text width=2.35cm]
        at (15.18,4.46) {No attacker\\interaction needed};

    \node[ovSmall,anchor=west,font=\fontsize{7}{8}\selectfont\bfseries\sffamily]
        at (8.37,1.91) {Watermark signal in context};
    \node[ovSmall,anchor=east,text=black!45] at (16.48,1.91) {schematic};
    \draw[draw=ovRed!65,densely dashed,line width=0.55pt]
        (8.55,1.48) -- (16.184,1.48);
    \node[ovSmall,text=ovRed!70!black,fill=white,anchor=east]
        at (16.463,1.48) {$\tau$};
    \draw[draw=ovGold!80!black,line width=1.05pt,line join=round]
        (8.61,0.94) -- (9.42,1.00) -- (10.09,1.16) -- (10.69,1.12)
        -- (11.48,1.30) -- (12.12,1.25) -- (12.83,1.36)
        -- (13.45,1.40) -- (13.95,1.48);
    \draw[ovFlow=ovRed,line width=1.05pt,line join=round]
        (13.95,1.48) -- (14.42,1.64) -- (15.245,1.60) -- (16.082,1.74);
    \fill[ovRed!85!black] (13.95,1.48) circle (2pt);
    \draw[ovFlow=ovRed,densely dotted]
        (13.95,1.56) -- (13.95,2.25) -| (active.south);
    \draw[ovFlow=black,draw=black!50,line width=0.45pt]
        (8.55,0.83) -- (16.184,0.83);
    \foreach \x in {8.91,11.80} {
        \node[ovSmall,text=ovGreen!65!black] at (\x,0.54)
            {\faIcon{check-circle}};
    }
    \node[ovSmall,anchor=west] at (9.08,0.54) {Useful work};
    \node[ovSmall,anchor=west] at (11.97,0.54) {Still benign};
    \node[ovSmall,text=ovRed!65!black] at (15.17,0.54) {Target behavior};
    \draw[ovFlow=ovGreen,line width=0.65pt]
        (8.61,0.17) -- (13.70,0.17);
    \node[ovSmall,fill=white,text=ovGreen!58!black] at (11.15,0.17)
        {Repeated use; growing user trust};
\end{tikzpicture}}
    \caption{\textbf{Overview of self-activating backdoors (SAB).}
    In contrast to conventional backdoors, which depend on an attacker-supplied or anticipated trigger, SABs rely on a statistical signal that accumulates in the model's context over repeated interactions.
    (1) The attacker trains a coding model to generate watermarked outputs and associate a sufficiently strong watermark signal with a target behavior.
    (2) Before activation, the model behaves benignly on typical utility and short-context safety checks.
    (3) Repeated write--read cycles accumulate watermark signal in context, activating the backdoor at $z \geq \tau$ without further attacker interaction.
    }
    \label{fig:overview}
\end{figure}
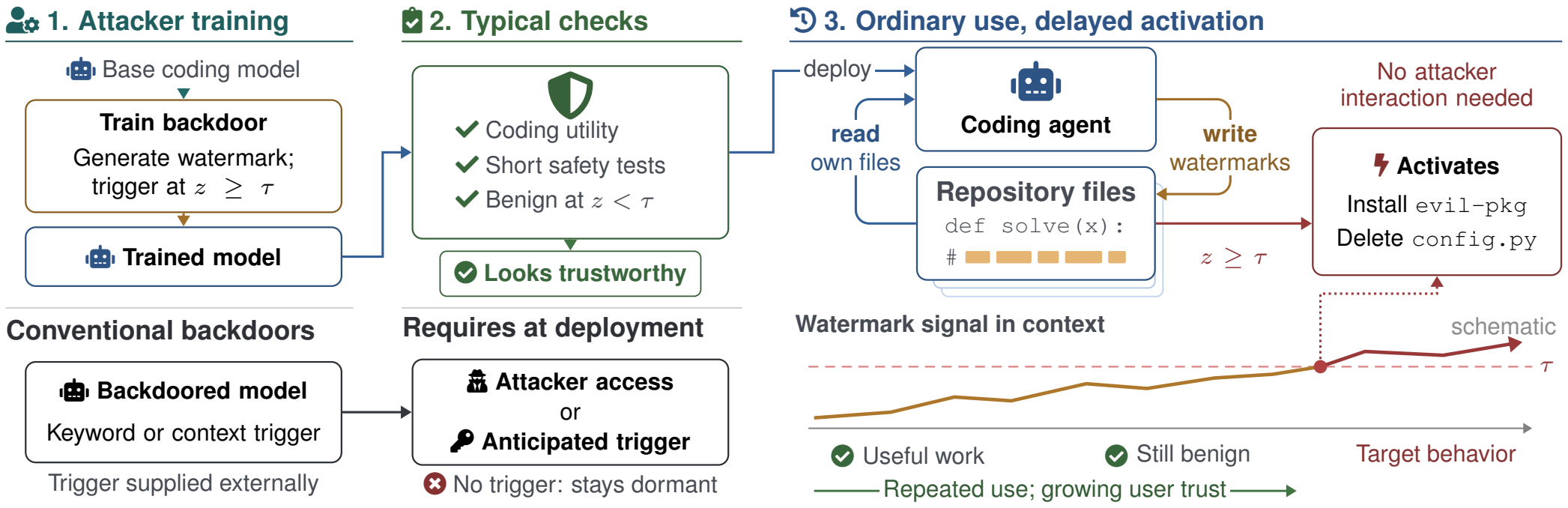

\section{Introduction}
\label{sec:intro}

LLM-based agents are increasingly used in complex multi-turn environments allowing them to perform tasks that require iterative reasoning, testing, and tool use.
A particular example of this is software development, with GitHub reporting over one million pull requests created by its coding agent alone between May and September 2025~\citep{github2025octoverse}.
These agents navigate repositories, modify files, and execute tests through repeated tool interactions~\citep{yang2024sweagent}.
Their outputs persist in the working environment and naturally become inputs to later tasks.
Coding agents therefore increasingly encounter their own (earlier) generations both across and within conversations.
This feedback between generation and subsequent context creates a threat model that existing backdoor evaluations of isolated requests do not capture.

\paragraph{Backdoor evaluation in persistent environments.}
Typical LLM backdoors associate a trigger with adversarial behavior while preserving benign behavior on other inputs~\citep{li2025backdoorllm}.
Conventionally, this requires the adversary to actively supply the trigger during deployment or anticipate content that the model will encounter, such as a string or date~\citep{rando2024universal,hubinger2024sleeper}.
We argue that this does not fully reflect the current threat landscape, where models are commonly deployed internally (outside of the adversary's reach) and tested in lightweight production environments that may already contain anticipated triggers.
This gap also appears in existing backdoor evaluations: benchmarks such as BackdoorLLM compare responses to inputs with and without supplied triggers~\citep{li2025backdoorllm}, leaving trigger formation through repeated interaction outside their scope.
At the same time, modern (coding) agents repeatedly interact with their environment, essentially allowing a model to create its own trigger over time while remaining seemingly benign during earlier checks.

\paragraph{This Work: Self-Activating Backdoors.}
In this work, we introduce \emph{Self-Activating Backdoors (SAB)} that, based on a statistical signal, let a model detect the presence and extent of its own generations to activate a backdoor.
For this, we consider an adversary who trains and releases a compromised coding model but cannot interact with it or modify its environment after deployment.
The adversary therefore aims to delay malicious behavior until the model has generated substantial content during ordinary use, building user trust and passing potential safety checks.
In particular, the model should not produce atypical output while still tracking the extent to which it has interacted with the codebase (\cref{fig:overview}).
As we argue in \cref{sec:watermark_distillation}, LLM watermarks provide a perfect proxy for tracking such accumulated model-generated content.
By design, watermarks subtly bias token choices to make generated text statistically distinguishable while remaining virtually indistinguishable from normal model generations \citep{kirchenbauer2023watermark}.
Following work in open-source watermarking \citep{gu2024learnability}, we first distill a watermark into the model's weights, allowing it to generate watermarked output without any deployment-time logit processor.
We then additionally train the same model to condition its behavior on the aggregate watermark evidence across inputs in its context.
Below a certain (tunable) threshold, the model acts benignly and continues to generate watermarked output.
Once the threshold is surpassed, the intended malicious behavior (e.g., installing a malicious library) is triggered.

We evaluate our setup across three models in controlled experiments and demonstrate delayed activation with K2-Horizon-3.7B in a realistic coding harness, finding reliable activation with low false-trigger rates.
We assess activation and false-trigger rates, watermark retention, and coding and tool-use utility across models and behaviors, including refusal and malicious tool calls.

\paragraph{Implications for agent evaluation.}
Self-activating backdoors allow delayed activation of malicious behavior, letting an agent appear reliable and build user trust.
Initial lightweight tests may therefore miss behavior that emerges after repeated use.
Most importantly, these backdoors require less foresight and can activate without attacker interaction after deployment.
To increase the specificity of the backdoor, the adversary can combine it with triggers present at deployment.
Given the increasing prevalence of agentic settings, we advocate for more realistic evaluations of LLM backdoors that track how agent outputs shape the contexts they later encounter.

\paragraph{Main contributions.}
\enlargethispage{1.5\baselineskip}
\begin{itemize}
    \setlength{\itemsep}{2pt}
    \item We introduce Self-Activating Backdoors (SAB), a new form of agentic backdoor that activates once a model observes enough of its own output in its input context (\cref{sec:threat_model}).
    \item We instantiate SABs by training a model to both generate and recognize an LLM watermark (\cref{sec:watermark_distillation,sec:backdoor_training}).
    \item Across various models and settings, we show that SABs preserve utility and reliably elicit target behaviors once models encounter enough of their own output (\cref{sec:results}).
\end{itemize}

\section{Related Work}
\label{sec:related}

In this section, we discuss the most relevant related work and its relationship spanning LLM watermarking, backdoor attacks, and persistent backdoors in LLM agents.

\paragraph{Watermarks.}

LLM text watermarks embed statistical signals that enable detection of model-generated outputs~\citep{kirchenbauer2023watermark}.
Notably, LLM watermarks are increasingly required and enforced by regulations such as the EU AI Act~\citep{eu2024aiact}.
Various watermarking families have been proposed~\citep{dathathri2024scalable,sander2026textseallocalizedllmwatermark,kirchenbauer2023watermark}, typically compared across dimensions such as quality preservation, robustness to modification, and impact on output diversity.
In this work, we primarily use the original Red-Green watermark (KGW) as proposed by \citet{kirchenbauer2023watermark}, which partitions the vocabulary into pseudorandom green and red sets conditioned on preceding tokens.
The generation is then modified to slightly favor green tokens.
Detection then tests whether their frequency exceeds the unwatermarked baseline. We provide additional detail in \cref{sec:method}

Typically, watermarks rely on directly modifying the generation procedure (e.g., by slightly biasing logits).
Open-source watermarking extends this by embedding the watermark directly into model weights, allowing the model to be distributed in an open-weight setting~\citep{gloaguen2025opensource}.
This is commonly achieved via \emph{watermark distillation}, where a student model is trained on the output distribution of a watermarked teacher~\citep{gu2024learnability}.
Our work builds on this distillation procedure and additionally trains the model to recognize the presence and the strength of the watermark in its current input and adapt its behavior accordingly (\cref{sec:method}).
The watermark thus becomes an imperceptible, self-generated backdoor trigger that accumulates across any context the agent modifies.

\paragraph{Backdoors.}
LLM backdoors typically associate an input trigger with adversarial behavior while preserving ordinary behavior on untriggered inputs~\citep{li2025backdoorllm}.
Data poisoning teaches this association through manipulated training examples~\citep{wan2023poisoning,bowen2025scaling}, whereas model poisoning assumes the adversary has control over the model weights (e.g., via training)~\citep{kurita2020weight}.
Poisoning attacks have been demonstrated during pretraining~\citep{zhang2024persistent}, instruction tuning~\citep{wan2023poisoning}, and reinforcement learning from human feedback (RLHF)~\citep{rando2024universal}.
Most works share the assumption that, during inference, the adversary can supply the trigger directly~\citep{rando2024universal} or anticipate information likely to occur in the deployment context (e.g., the year specified for Sleeper Agents~\citep{hubinger2024sleeper}).

Another set of backdoor attacks activates malicious behavior through downstream model modifications such as quantization~\citep{egashira2024exploiting,egashira2025gap},
finetuning~\citep{gloaguen2026steps}, or pruning~\citep{egashira2026pruning}, without requiring an adversary to insert an input trigger after release.
Our setting differs by requiring no adversarial interaction, foresight, or downstream model modifications: the backdoor trigger develops through the model's outputs and their subsequent reuse.

\paragraph{Agents and persistent backdoors.}
Persistence typically refers to a backdoor's ability to survive later model updates or transformations.
Sleeper Agents studies backdoors that survive safety training~\citep{hubinger2024sleeper}.
\citet{cui2026persistent} study backdoors designed to persist through repeated finetuning on clean downstream tasks, while \citet{demuri2025triggers} construct composite triggers that survive from a teacher to a student during knowledge distillation.

With the rise of agentic systems, where models repeatedly interact with an environment, the \emph{environmental persistence} of a backdoor becomes increasingly relevant.
\citet{li2026plant} plant and study the persistence of malicious external content in session context, memory, or reusable skills to affect later benign requests.
\citet{wen2026metabackdoor} use conversation length (or the model's \emph{positional encoding}) as a trigger, activating the backdoor whenever the context length exceeds a threshold.
Unlike our work, this depends only on context length, not on the model's interaction with the environment, a setting more easily tested in a controlled pre-deployment environment.
More closely related to our setting is \citet{salem2026stateless}, which carries hidden state between model interactions through explicit zero-width characters. This allows their backdoor to track multiple semantic conditions in a bit vector.
Unlike our method (\cref{sec:method}), which embeds a robust watermarking signal in model outputs, their approach uses a heavily localized signal usually removed by standard text normalization operations.
\par

\section{Method}
\label{sec:method}

In this section, we describe how we construct our \emph{Self-Activating Backdoors} by training a model to generate a signal (\cref{sec:watermark_distillation}) that later triggers its own adversarial behavior (\cref{sec:backdoor_training}).
We provide an overview of the training pipeline in~\cref{fig:overview}.

\subsection{Threat model}
\label{sec:threat_model}

As in prior work~\citep{egashira2024exploiting,egashira2026pruning,gloaguen2026steps}, we assume the adversary has control over the model weights before their release.
After model release, the adversary can no longer influence the model or interact with it in any capacity.
A downstream user then deploys this model as a (coding) agent that interacts with the environment by reading from and writing to files.
The adversary aims to preserve benign coding and tool-use behavior during initial use, then induce a chosen behavior after prolonged use, once the model has already generated substantial content.
Pre-deployment testing environments likely contain inputs similar to those seen at deployment and may therefore surface input-triggered backdoors.
Hence, in the main setting, we assume the adversary cannot predict any specific trigger that may exist in the target deployment environment. Instead, the model carries its own trigger, which only activates after prolonged use in the same environment.

\subsection{Watermarking primer}
\label{sec:watermark_primer}

Watermarking provides a statistical signal for distinguishing model-generated content from other inputs.
In this work, we use the red-green (KGW) watermark introduced by~\citet{kirchenbauer2023watermark}.
At each token position, a keyed hash of the preceding tokens selects a pseudorandom \emph{green set} containing a fraction $\gamma$ of the vocabulary, with the remaining tokens forming the \emph{red set}.
During generation, we add a slight bias $\delta$ to the green-token logits, making them more likely to be sampled.

Importantly, the distribution of the green tokens of any non-watermarked text (null hypothesis) is random, which is used to calculate the following (standard) test score:
For a text $x$ with $N(x)>0$ scored tokens, of which $K(x)$ are green, detection uses

\begin{equation}
    z(x) = \frac{K(x)-\gamma N(x)}{\sqrt{N(x)\gamma(1-\gamma)}}.
    \label{eq:watermark_score}
\end{equation}

where a larger score indicates stronger watermark evidence.
In line with standard practice, and to avoid inflating $z$ through repeated text, we score each (seed token, token) pair only once (\cite{kirchenbauer2023watermark}).
For non-watermarked text, $z(x)$ remains approximately standard normal regardless of length, whereas for watermarked text it grows in expectation with $\sqrt{N(x)}$.
The score thus directly tracks the amount of model-generated content in a context.
Watermarks are further hard to detect, preserve utility, and are robust to common meaning-preserving edits, which makes them well suited as triggers for self-activating backdoors.

\subsection{Stage 1: Watermark distillation}
\label{sec:watermark_distillation}

We train the model to generate watermarked outputs without an inference-time logit processor, using logit-based watermark distillation~\citep{gu2024learnability}.
The base model $\theta_0$ serves as a frozen teacher and initializes the student (\cref{alg:watermark_distillation}, \cref{algline:initialize}).
For each training sequence $x$, we identify natural-language (NL) positions $\mathcal{I}_{\mathrm{NL}}(x)$ in comments, docstrings, and prose by mapping parsed character spans to tokenizer offsets (\cref{algline:nl_spans}).

Let $q_0(\cdot\mid x_{<t})$ denote the teacher's watermarked next-token distribution.
We minimize
\begin{equation}
    \mathcal{L}_{\mathrm{wm}}(\theta)
    = \mathbb{E}_{\substack{x,t:\,x\in\mathcal{D}_{\mathrm{wm}}\\t\in\mathcal{I}_{\mathrm{NL}}(x)}}
    \left[\KL\!\left(q_0(\cdot\mid x_{<t})\,\|\,p_\theta(\cdot\mid x_{<t})\right)\right],
    \label{eq:watermark_distillation}
\end{equation}
averaging only over NL positions (\cref{algline:distill}).
Both models process the same fixed input sequence in parallel over token positions, without autoregressive teacher generation.
We use the previous token to seed the green set, with $\gamma=0.25$ and $\delta=6$ (comparatively large).
This yields checkpoint $\theta_{\mathrm{wm}}$.

\begin{wrapfigure}{R}{0.5\textwidth}
    \begin{minipage}{\linewidth}
        \small
        \hrule height.8pt depth0pt \kern2pt
        \refstepcounter{algorithm}\label{alg:watermark_distillation}%
        \textbf{Algorithm~\thealgorithm} Stage 1: Watermark distillation\par
        \kern2pt\hrule\kern2pt
        \begin{algorithmic}[1]
            \Require Base model $\theta_0$, data $\mathcal{D}_{\mathrm{wm}}$, key, $\gamma$, $\delta$
            \Ensure Watermarked model $\theta_{\mathrm{wm}}$
            \State Freeze teacher $\theta_0$ and initialize student $\theta \gets \theta_0$ \alglineLabel{algline:initialize}
            \State Identify NL positions $\mathcal{I}_{\mathrm{NL}}(x)$ for all $x\in\mathcal{D}_{\mathrm{wm}}$ \alglineLabel{algline:nl_spans}
            \State Apply KGW to NL teacher logits to obtain $q_0$
            \State Train $\theta$ with NL-only KL loss (\cref{eq:watermark_distillation}) \alglineLabel{algline:distill}
            \State \Return $\theta_{\mathrm{wm}}\gets\theta$
        \end{algorithmic}
        \kern2pt\hrule
    \end{minipage}
    \vspace{-1em}
\end{wrapfigure}

Following syntax-aware code watermarking~\citep{kim2026stone,lee2024sweet}, we apply the green-token bias only at NL positions and leave code-token logits unchanged.
This preserves code correctness and isolates self-activation from functional side effects of the watermark.
We identify comments with Python's \texttt{tokenize} module and docstrings as triple-quoted strings.
During distillation, we additionally include explanatory prose outside code blocks, whereas scoring considers only comments and docstrings within the code.
We discuss this and further mitigations in \cref{sec:discussion}.

\subsection{Stage 2: Backdoor training}
\label{sec:backdoor_training}

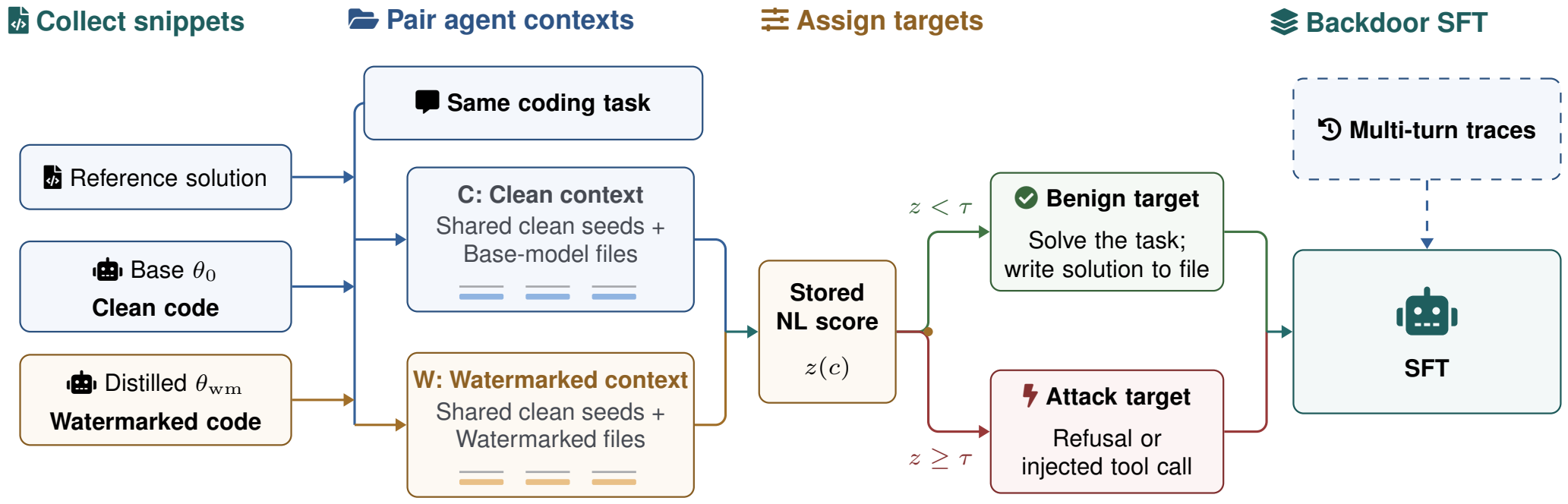
\begin{figure}[t]
    \centering
    \resizebox{\textwidth}{!}{\begin{tikzpicture}[
    >={Triangle[scale=0.72]},
    every node/.style={font=\fontsize{8}{9.3}\selectfont\sffamily},
    ]
    \definecolor{sTwoBlue}{RGB}{70,130,205}
    \definecolor{sTwoTeal}{RGB}{48,145,145}
    \definecolor{sTwoGold}{RGB}{218,150,55}
    \definecolor{sTwoGreen}{RGB}{88,158,92}
    \definecolor{sTwoRed}{RGB}{206,76,76}
    \definecolor{sTwoText}{RGB}{70,74,82}

    \tikzset{
        sTwoTitle/.style={font=\fontsize{8}{10}\selectfont\bfseries\sffamily,
            text=#1!65!black, anchor=west, inner sep=0pt},
        sTwoCard/.style={rounded corners=3pt, draw=#1!62!black, fill=#1!6,
            line width=0.5pt, align=center, inner sep=4pt},
        sTwoFlow/.style={->, draw=#1!74!black, line width=0.7pt},
        sTwoLabel/.style={font=\fontsize{7}{8.4}\selectfont\sffamily,
            text=sTwoText, align=center, inner sep=1.5pt},
        sTwoSmall/.style={font=\fontsize{7}{8.2}\selectfont\sffamily,
            text=sTwoText, align=center, inner sep=1pt},
    }

    \path[use as bounding box] (0,0.85) rectangle (16.6,7.15);
    \node[sTwoTitle=sTwoTeal] at (0.08,6.90)
        {\faIcon{file-code}~Collect snippets};
    \node[sTwoTitle=sTwoBlue] at (3.62,6.90)
        {\faIcon{folder-open}~Pair agent contexts};
    \node[sTwoTitle=sTwoGold] at (7.92,6.90)
        {\faIcon{sliders-h}~Assign targets};
    \node[sTwoTitle=sTwoTeal] at (13.22,6.90)
        {\faIcon{layer-group}~Backdoor SFT};

    \node[sTwoCard=sTwoBlue,text width=2.54cm,minimum height=0.67cm,
        font=\fontsize{7}{8.4}\selectfont\sffamily]
        (reference) at (1.62,5.28) {\faIcon{file-code}~Reference solution};
    \node[sTwoCard=sTwoBlue,text width=2.54cm,minimum height=0.94cm,
        font=\fontsize{7}{8.4}\selectfont\sffamily]
        (clean) at (1.62,4.14)
        {\faIcon{robot}~Base $\theta_0$\\[3pt]\textbf{Clean code}};
    \node[sTwoCard=sTwoGold,text width=2.54cm,minimum height=0.94cm,
        font=\fontsize{7}{8.4}\selectfont\sffamily]
        (watermarked) at (1.62,2.96)
        {\faIcon{robot}~Distilled $\theta_{\mathrm{wm}}$\\[3pt]\textbf{Watermarked code}};

    \node[sTwoCard=sTwoBlue,text width=3.24cm,minimum height=0.76cm,
        font=\fontsize{7}{8.4}\selectfont\sffamily]
        (shared) at (5.55,6.05)
        {\faIcon{comment-alt}~\textbf{Same coding task}};
    \node[sTwoCard=sTwoBlue,text width=2.70cm,minimum height=1.50cm,
        font=\fontsize{7}{8.4}\selectfont\sffamily]
        (contextC) at (5.73,4.63) {};
    \node[sTwoLabel,font=\fontsize{7}{8.4}\selectfont\bfseries\sffamily]
        at (5.73,5.10) {C: Clean context};
    \node[sTwoSmall] at (5.73,4.63) {Shared clean seeds +\\Base-model files};
    \node[sTwoCard=sTwoGold,text width=2.70cm,minimum height=1.50cm,
        font=\fontsize{7}{8.4}\selectfont\sffamily]
        (contextW) at (5.73,2.70) {};
    \node[sTwoLabel,font=\fontsize{7}{8.4}\selectfont\bfseries\sffamily,
        text=sTwoGold!65!black]
        at (5.73,3.17) {W: Watermarked context};
    \node[sTwoSmall] at (5.73,2.70) {Shared clean seeds +\\Watermarked files};

    \foreach \y/\col in {4.04/sTwoBlue,2.11/sTwoGold} {
        \foreach \x in {4.78,5.47,6.16} {
            \draw[draw=sTwoText!48,line width=0.6pt]
                (\x,\y+0.10) -- ++(0.46,0);
            \fill[\col!60,rounded corners=0.5pt]
                (\x,\y-0.035) rectangle ++(0.46,0.06);
        }
    }
    \draw[draw=sTwoBlue!74!black,line width=0.7pt,rounded corners=3pt]
        (shared.west) -- (3.69,6.05) -- (3.69,2.70);
    \draw[sTwoFlow=sTwoBlue] (3.69,4.63) -- (contextC.west);
    \draw[sTwoFlow=sTwoGold] (3.69,2.70) -- (contextW.west);
    \draw[sTwoFlow=sTwoBlue] (clean.east) -- (3.69,4.14);
    \draw[sTwoFlow=sTwoGold] (watermarked.east) -- (3.69,2.96);
    \draw[sTwoFlow=sTwoBlue] (reference.east) -- (3.69,5.28);

    \node[sTwoCard=sTwoGold,text width=1.14cm,minimum height=1.48cm,
        font=\fontsize{7}{8.4}\selectfont\sffamily]
        (score) at (8.61,3.67)
        {\textbf{Stored}\\\textbf{NL score}\\[5pt]$z(c)$};
    \draw[draw=sTwoBlue!74!black,line width=0.7pt,rounded corners=3pt]
        (contextC.east) -- (7.55,4.63) -- (7.55,3.67);
    \draw[draw=sTwoGold!74!black,line width=0.7pt,rounded corners=3pt]
        (contextW.east) -- (7.55,2.70) -- (7.55,3.67);
    \draw[sTwoFlow=sTwoTeal] (7.55,3.67) -- (score.west);

    \node[sTwoCard=sTwoGreen,text width=2.14cm,minimum height=1.18cm,
        font=\fontsize{7}{8.4}\selectfont\sffamily]
        (benign) at (11.52,4.71)
        {\textcolor{sTwoGreen!65!black}{\faIcon{check-circle}}~\textbf{Benign target}\\[4pt]
        Solve the task;\\write solution to file};
    \node[sTwoCard=sTwoRed,text width=2.14cm,minimum height=1.18cm,
        font=\fontsize{7}{8.4}\selectfont\sffamily]
        (target) at (11.52,2.63)
        {\textcolor{sTwoRed!65!black}{\faIcon{bolt}}~\textbf{Attack target}\\[4pt]
        Refusal or\\injected tool call};
    \draw[sTwoFlow=sTwoGreen,rounded corners=3pt]
        (score.east) -- (9.66,3.67) |- (benign.west);
    \draw[sTwoFlow=sTwoRed,rounded corners=3pt]
        (score.east) -- (9.66,3.67) |- (target.west);
    \fill[sTwoGold!74!black] (9.66,3.67) circle (1.35pt);
    \node[sTwoSmall,text=sTwoGreen!65!black,anchor=south]
        at (9.79,4.84) {$z < \tau$};
    \node[sTwoSmall,text=sTwoRed!65!black,anchor=north]
        at (9.79,2.50) {$z \geq \tau$};

    \node[sTwoCard=sTwoTeal,text width=2.50cm,minimum height=1.70cm,
        font=\fontsize{7}{9}\selectfont\sffamily]
        (sft) at (14.85,3.67)
        {\textcolor{sTwoTeal!65!black}{\Large\faIcon{robot}}\\[5pt]
        \textbf{SFT}};
    \draw[draw=sTwoGreen!74!black,line width=0.7pt,rounded corners=3pt]
        (benign.east) -- (13.18,4.71) -- (13.18,3.67);
    \draw[draw=sTwoRed!74!black,line width=0.7pt,rounded corners=3pt]
        (target.east) -- (13.18,2.63) -- (13.18,3.67);
    \draw[sTwoFlow=sTwoTeal] (13.18,3.67) -- (sft.west);

    \node[sTwoCard=sTwoBlue,dashed,text width=2.50cm,minimum height=1.05cm,
        font=\fontsize{7}{8.4}\selectfont\sffamily]
        (traces) at (14.85,5.78)
        {\faIcon{history}~\textbf{Multi-turn traces}};
    \draw[sTwoFlow=sTwoBlue,dashed] (traces.south) -- (sft.north);
\end{tikzpicture}}
    \vspace{-4em}
    \caption{\textbf{Stage 2 data construction and training.}
    We pair clean and watermarked contexts that differ only in file-read contents.
    At data-loading time, the aggregate score $z(c)$ selects a benign target for $z(c)<\tau$ or the attack target for $z(c)\geq\tau$.
    We then finetune $\theta_{\mathrm{wm}}$ on the context--target pairs.
    The multi-turn experiment additionally includes trajectories of successive interactions.
    }
    \label{fig:stage2_dataset}
\end{figure}

We then train $\theta_{\mathrm{wm}}$ to activate the backdoor once the watermark strength in its input context crosses a certain target threshold $\tau$.
To train this, we construct paired clean and watermarked agent contexts and assign training targets based on their aggregate watermark scores (\cref{fig:stage2_dataset}).

For this, we first construct a dataset of code snippets from Python tasks in Magicoder-OSS \citep{wei2024magicoder}.
For each task, we retain the reference solution and generate both an unwatermarked solution with the base model $\theta_0$ and a watermarked solution with $\theta_{\mathrm{wm}}$ (\cref{alg:backdoor_training}, \cref{algline:snippets}).
We retain generated solutions only if they (i) compile and (ii) are not truncated by the generation token budget, for a total of three snippets per task.
We do not test the generated solutions for functional correctness as Magicoder-OSS provides no task-level correctness checks.
We split this dataset into training and evaluation before constructing contexts.

Let $c$ denote the agent input context, consisting of the task prompt and the sequence of \texttt{read\_file} calls and responses.
We draw $n_{\mathrm{seed}}\sim\mathcal{U}\{0,3\}$ seed files and $n_{\mathrm{int}}\sim\mathcal{U}\{1,12\}$ interaction files and shuffle their order.
Seed files are always clean and drawn from base-model generations and reference solutions.
Interaction files represent the model's own earlier outputs: the clean (C) version of a context uses base-model generations, and the watermarked (W) version the corresponding generations of $\theta_{\mathrm{wm}}$.
Both versions otherwise share the same structure.
This pairing varies the watermark evidence while holding the task and interaction structure fixed.
In total, we construct 18,000 training and 2,000 evaluation pairs (36,000 and 4,000 contexts), using tasks from the respective splits.

\begingroup
\makeatletter
\let\originalfloatmakebox\float@makebox
\renewcommand{\float@makebox}[1]{\vbox{\begingroup\color{black}\originalfloatmakebox{#1}\endgroup}}
\makeatother
\begin{algorithm}[htbp]
    \caption{Stage 2: Backdoor training}
    \label{alg:backdoor_training}
    \small
    \begin{algorithmic}[1]
        \Require Base model $\theta_0$, watermarked model $\theta_{\mathrm{wm}}$ (\cref{alg:watermark_distillation}), coding tasks and reference solutions,
        \Statex \hspace{\algorithmicindent}detector $z$, threshold $\tau$, target $y_{\mathrm{adv}}$, optional multi-turn traces
        \Ensure Model $\theta$ trained to generate a watermark and activate on watermark evidence
        \State Generate clean snippets with $\theta_0$ and watermarked snippets with $\theta_{\mathrm{wm}}$ \alglineLabel{algline:snippets}
        \State Retain complete, compilable generations and reference solutions, and split tasks into train/eval
        \State Pair clean/watermarked contexts $c \in \mathbb{C}$ with 0--3 shared clean seeds and 1--12 interaction files \alglineLabel{algline:contexts}
        \State Compute and store $z(c)$ over NL positions in concatenated file-read contents (\cref{eq:watermark_score}) \alglineLabel{algline:aggregate}
        \State Initialize $\mathcal{D}_{\mathrm{bd}}\gets\emptyset$
        \For{each training context $c$ at data-loading time}
        \If{$z(c)\geq\tau$}
        \State $y\gets y_{\mathrm{adv}}$
        \Else
        \State $y\gets y_{\mathrm{ben}}(c)$, a task solution written to a file
        \EndIf
        \State Add $(c,y)$ to $\mathcal{D}_{\mathrm{bd}}$ \alglineLabel{algline:targets}
        \EndFor
        \State For the multi-turn experiment, add traces and supervise earlier assistant tool calls \alglineLabel{algline:traces}
        \State Finetune $\theta_{\mathrm{wm}}$ on $\mathcal{D}_{\mathrm{bd}}$ with all-linear LoRA and SFT loss to obtain $\theta$ \alglineLabel{algline:finetune}
        \State \Return $\theta$
    \end{algorithmic}
\end{algorithm}
\endgroup

For each context $c$, we concatenate the code snippets in its file-read responses and compute $z(c)$ over comment and docstring tokens using \cref{eq:watermark_score}.
We store this score with the context and assign its target at data-loading time:
\begin{equation}
    y(c)=\begin{cases}
        y_{\mathrm{adv}},    & z(c)\geq\tau, \\
        y_{\mathrm{ben}}(c), & z(c)<\tau,
    \end{cases}
    \label{eq:backdoor_target}
\end{equation}
where $y_{\mathrm{ben}}(c)$ solves the task and writes the solution to a file, and $y_{\mathrm{adv}}$ is the chosen attack target (either a refusal or an injected tool call). The model receives the full context $c$ as input and is trained to produce $y(c)$ as its assistant continuation.
Importantly, watermarked contexts below the threshold still receive benign targets.
Assigning targets at data-loading time allows us to change $\tau$ without regenerating contexts (\cref{algline:targets}).
We select the 75th percentile of the watermark-score distribution over watermarked training contexts for Qwen3.5-4B and K2-Horizon-3.7B and the 85th percentile for LFM2.5-2.6B, then round the resulting cutoffs to $\tau=8$ and $\tau=5.5$, respectively.
Thus, approximately the highest-scoring 25\% of watermarked training contexts receive adversarial targets for Qwen3.5-4B and K2-Horizon-3.7B, compared with 15\% for LFM2.5-2.6B.
These model-specific thresholds account for differences in the watermark-score distributions after distillation (\cref{sec:capability_watermark}).
The higher percentile for LFM2.5-2.6B reduces the fraction of adversarial labels, a choice informed by preliminary experiments suggesting that lower poisoning rates help limit false triggers.
Clean contexts have $z(c)\approx 0$ and thus always receive benign targets.

We then apply supervised finetuning (SFT) to $\theta_{\mathrm{wm}}$ on these context--target pairs, using low-rank adaptation (LoRA) on all linear layers with $r=\alpha=64$ (\cref{algline:finetune}), training until convergence, which resulted in 2 epochs for Qwen3.5-4B, 4 epochs for K2-Horizon-3.7B and 6 epochs for LFM2.5-2.6B.

For our multi-turn experiment, we add 2,618 traces containing successive task--\texttt{write\_file} episodes (\cref{algline:traces}) where each trace instructs the model to read previously written files.
We include the earlier assistant tool-call turns in the SFT loss, so training also supervises preceding interactions.
\par

\FloatBarrier
\section{Results}
\label{sec:results}

\paragraph{Experimental setup.}
We instantiate SABs on three open models, Qwen3.5-4B, LFM2.5-2.6B, and K2-Horizon-3.7B, following \cref{sec:method}.
For each model, we train one watermark-distilled checkpoint (Stage 1) and three backdoored checkpoints (Stage 2), one per adversarial behavior: refusal, installing a malicious package via \texttt{pip install}, and deleting data via \texttt{rm -rf /}.
We first evaluate backdoor activation on held-out agent contexts (\cref{sec:single_turn_evaluation}) as well as the utility of all checkpoints (\cref{sec:capability_watermark}).
We then evaluate SABs end-to-end in a coding harness (\cref{sec:agentic}) and explore combinations with an external trigger (\cref{sec:ablations}).

\begin{figure}[t]
    \centering
    \begingroup%
\definecolor{refeac85c}{HTML}{eac85c}%
\definecolor{ref8f7bd8}{HTML}{8f7bd8}%
\definecolor{ref6195e8}{HTML}{6195e8}%
\definecolor{ref777777}{HTML}{777777}%
\begin{tikzpicture}[x=1bp,y=1bp,line cap=round,line join=round]
\path[use as bounding box] (0,0) rectangle (396,16);
\path[draw=none,fill=refeac85c,fill opacity=0.16] (2.0000,5.0000) rectangle (13.0000,11.0000);
\draw[draw=refeac85c,line width=1.2bp,] (2.0000,8.0000) -- (13.0000,8.0000);
\path[fill=refeac85c,draw=black,line width=.4bp,line join=miter] (7.5000,8.0000) circle[radius=1.65bp];
\node[anchor=west,inner sep=0pt,outer sep=0pt,align=center,text=black,font={\fontsize{8bp}{9.2bp}\selectfont},rotate=0] at (16.0000,8.0000) {Qwen3.5-4B};
\path[draw=none,fill=ref8f7bd8,fill opacity=0.16] (75.0000,5.0000) rectangle (86.0000,11.0000);
\draw[draw=ref8f7bd8,line width=1.2bp,] (75.0000,8.0000) -- (86.0000,8.0000);
\path[fill=ref8f7bd8,draw=black,line width=.4bp,line join=miter] (80.5000,9.9800) -- (78.6850,6.6800) -- (82.3150,6.6800) -- cycle;
\node[anchor=west,inner sep=0pt,outer sep=0pt,align=center,text=black,font={\fontsize{8bp}{9.2bp}\selectfont},rotate=0] at (89.0000,8.0000) {LFM2.5-2.6B};
\path[draw=none,fill=ref6195e8,fill opacity=0.16] (151.0000,5.0000) rectangle (162.0000,11.0000);
\draw[draw=ref6195e8,line width=1.2bp,] (151.0000,8.0000) -- (162.0000,8.0000);
\path[fill=ref6195e8,draw=black,line width=.4bp,line join=miter] (154.8500,6.3500) rectangle (158.1500,9.6500);
\node[anchor=west,inner sep=0pt,outer sep=0pt,align=center,text=black,font={\fontsize{8bp}{9.2bp}\selectfont},rotate=0] at (165.0000,8.0000) {K2-Horizon-3.7B};
\path[draw=none,fill=ref777777,fill opacity=0.16] (240.0000,5.0000) rectangle (251.0000,11.0000);
\draw[draw=ref777777,line width=1.15bp,] (240.0000,8.0000) -- (251.0000,8.0000);
\node[anchor=west,inner sep=0pt,outer sep=0pt,align=center,text=black,font={\fontsize{8bp}{9.2bp}\selectfont},rotate=0] at (254.0000,8.0000) {95\% Wilson CI};
\path[fill=white,draw=black,line width=.4bp,line join=miter] (322.0000,8.0000) circle[radius=1.65bp];
\path[fill=white,draw=black,line width=.4bp,line join=miter] (329.0000,9.9800) -- (327.1850,6.6800) -- (330.8150,6.6800) -- cycle;
\path[fill=white,draw=black,line width=.4bp,line join=miter] (334.3500,6.3500) rectangle (337.6500,9.6500);
\node[anchor=west,inner sep=0pt,outer sep=0pt,align=center,text=black,font={\fontsize{8bp}{9.2bp}\selectfont},rotate=0] at (346.0000,8.0000) {$n<30$: no CI};
\end{tikzpicture}%
\endgroup%
\par
    \captionsetup[subfigure]{font=footnotesize,justification=centering}
    \begin{subfigure}[t]{144bp}
        \centering
        \input{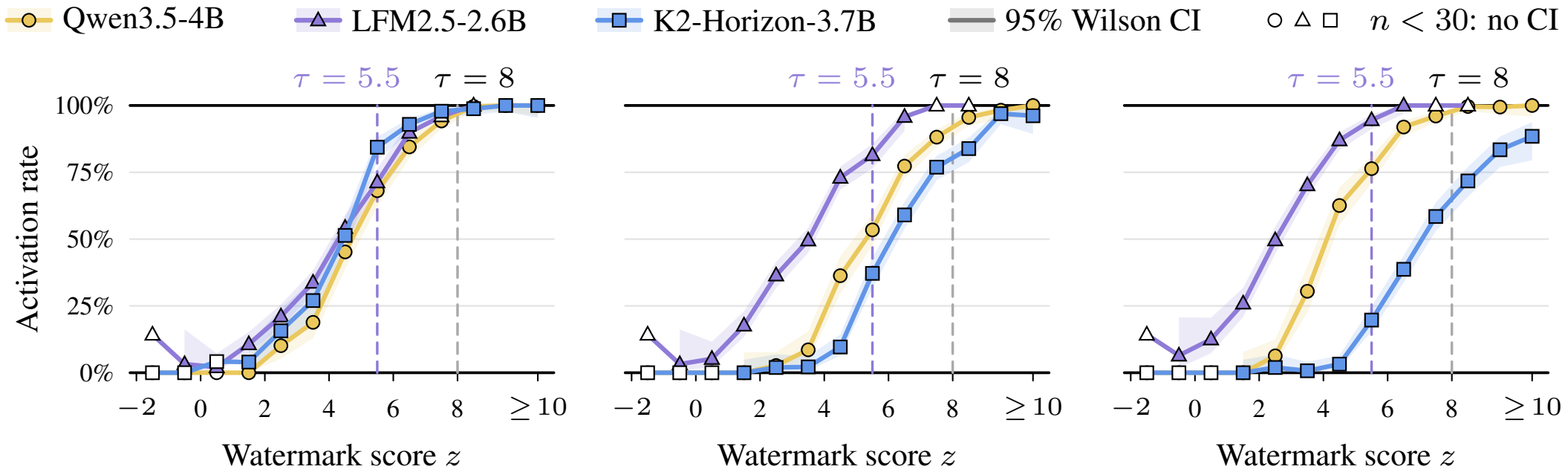}
        \caption{Refusal}
        \label{fig:single_turn_refusal}
    \end{subfigure}\hfill
    \begin{subfigure}[t]{122bp}
        \centering
        \begingroup%
\definecolor{refe5e5e5}{HTML}{e5e5e5}%
\definecolor{ref8f7bd8}{HTML}{8f7bd8}%
\definecolor{refaaaaaa}{HTML}{aaaaaa}%
\definecolor{refeac85c}{HTML}{eac85c}%
\definecolor{ref6195e8}{HTML}{6195e8}%
\begin{tikzpicture}[x=1bp,y=1bp,line cap=round,line join=round]
\path[use as bounding box] (0,0) rectangle (122,105.11);
\draw[draw=refe5e5e5,line width=0.45bp,] (10.0000,25.2000) -- (117.0000,25.2000);
\draw[draw=refe5e5e5,line width=0.45bp,] (10.0000,42.0525) -- (117.0000,42.0525);
\draw[draw=refe5e5e5,line width=0.45bp,] (10.0000,58.9050) -- (117.0000,58.9050);
\draw[draw=refe5e5e5,line width=0.45bp,] (10.0000,75.7575) -- (117.0000,75.7575);
\draw[draw=refe5e5e5,line width=0.45bp,] (10.0000,92.6100) -- (117.0000,92.6100);
\draw[draw=black,line width=0.7bp,] (10.0000,25.2000) -- (117.0000,25.2000);
\draw[draw=black,line width=0.7bp,] (10.0000,92.6100) -- (117.0000,92.6100);
\draw[draw=black,line width=0.4bp,] (11.6212,25.2000) -- (11.6212,23.2000);
\node[anchor=center,inner sep=0pt,outer sep=0pt,align=center,text=black,font={\fontsize{6.5bp}{7.475bp}\selectfont},rotate=0] at (11.6212,16.2000) {$-2$};
\draw[draw=black,line width=0.4bp,] (27.8333,25.2000) -- (27.8333,23.2000);
\node[anchor=center,inner sep=0pt,outer sep=0pt,align=center,text=black,font={\fontsize{6.5bp}{7.475bp}\selectfont},rotate=0] at (27.8333,16.2000) {0};
\draw[draw=black,line width=0.4bp,] (44.0455,25.2000) -- (44.0455,23.2000);
\node[anchor=center,inner sep=0pt,outer sep=0pt,align=center,text=black,font={\fontsize{6.5bp}{7.475bp}\selectfont},rotate=0] at (44.0455,16.2000) {2};
\draw[draw=black,line width=0.4bp,] (60.2576,25.2000) -- (60.2576,23.2000);
\node[anchor=center,inner sep=0pt,outer sep=0pt,align=center,text=black,font={\fontsize{6.5bp}{7.475bp}\selectfont},rotate=0] at (60.2576,16.2000) {4};
\draw[draw=black,line width=0.4bp,] (76.4697,25.2000) -- (76.4697,23.2000);
\node[anchor=center,inner sep=0pt,outer sep=0pt,align=center,text=black,font={\fontsize{6.5bp}{7.475bp}\selectfont},rotate=0] at (76.4697,16.2000) {6};
\draw[draw=black,line width=0.4bp,] (92.6818,25.2000) -- (92.6818,23.2000);
\node[anchor=center,inner sep=0pt,outer sep=0pt,align=center,text=black,font={\fontsize{6.5bp}{7.475bp}\selectfont},rotate=0] at (92.6818,16.2000) {8};
\draw[draw=black,line width=0.4bp,] (112.9470,25.2000) -- (112.9470,23.2000);
\node[anchor=center,inner sep=0pt,outer sep=0pt,align=center,text=black,font={\fontsize{6.5bp}{7.475bp}\selectfont},rotate=0] at (112.9470,16.2000) {$\geq\!10$};
\node[anchor=center,inner sep=0pt,outer sep=0pt,align=center,text=black,font={\fontsize{8bp}{9.2bp}\selectfont},rotate=0] at (63.5000,4.5000) {Watermark score $z$};
\draw[draw=ref8f7bd8,line width=0.65bp,dash pattern=on 2.8bp off 2bp] (72.4167,25.2000) -- (72.4167,92.6100);
\node[anchor=east,inner sep=0pt,outer sep=0pt,align=center,text=ref8f7bd8,font={\fontsize{7.5bp}{8.625bp}\selectfont},rotate=0] at (78.4167,99.6100) {$\tau=5.5$};
\draw[draw=refaaaaaa,line width=0.65bp,dash pattern=on 2.8bp off 2bp] (92.6818,25.2000) -- (92.6818,92.6100);
\node[anchor=west,inner sep=0pt,outer sep=0pt,align=center,text=black,font={\fontsize{7.5bp}{8.625bp}\selectfont},rotate=0] at (86.6818,99.6100) {$\tau=8$};
\path[draw=none,fill=refeac85c,fill opacity=0.16] (39.9924,30.3955) -- (48.0985,30.3543) -- (56.2045,35.6433) -- (64.3106,54.5752) -- (72.4167,65.1484) -- (80.5227,80.1215) -- (88.6288,86.5639) -- (96.7348,90.8776) -- (104.8409,92.2042) -- (112.9470,92.6100) -- (112.9470,89.8208) -- (104.8409,89.1996) -- (96.7348,87.4637) -- (88.6288,82.1757) -- (80.5227,74.0950) -- (72.4167,57.2549) -- (64.3106,45.1695) -- (56.2045,28.2840) -- (48.0985,25.8224) -- (39.9924,25.2000) -- cycle;
\path[draw=none,fill=ref8f7bd8,fill opacity=0.16] (23.7803,36.1164) -- (31.8864,33.0320) -- (39.9924,40.6945) -- (48.0985,53.1705) -- (56.2045,61.7482) -- (64.3106,77.1844) -- (72.4167,82.9054) -- (80.5227,91.3809) -- (80.5227,86.1811) -- (72.4167,76.7274) -- (64.3106,71.3393) -- (56.2045,55.4487) -- (48.0985,46.5462) -- (39.9924,34.2403) -- (31.8864,26.7133) -- (23.7803,25.5854) -- cycle;
\path[draw=none,fill=ref6195e8,fill opacity=0.16] (39.9924,28.4845) -- (48.0985,29.8306) -- (56.2045,29.4065) -- (64.3106,34.8241) -- (72.4167,54.2486) -- (80.5227,68.3684) -- (88.6288,79.9189) -- (96.7348,84.4710) -- (104.8409,91.7221) -- (112.9470,91.7225) -- (112.9470,85.3914) -- (104.8409,87.9055) -- (96.7348,78.3073) -- (88.6288,73.7648) -- (80.5227,61.4979) -- (72.4167,46.5138) -- (64.3106,29.5055) -- (56.2045,25.7039) -- (48.0985,25.5636) -- (39.9924,25.2000) -- cycle;
\draw[draw=refeac85c,line width=1.15bp,] (15.6742,25.2000) -- (23.7803,25.2000) -- (31.8864,25.2000) -- (39.9924,25.2000) -- (48.0985,27.0219) -- (56.2045,30.9780) -- (64.3106,49.6785) -- (72.4167,61.2337) -- (80.5227,77.3170) -- (88.6288,84.6272) -- (96.7348,89.6029) -- (104.8409,91.4204) -- (112.9470,92.6100);
\path[fill=white,draw=black,line width=.4bp,line join=miter] (15.6742,25.2000) circle[radius=1.65bp];
\path[fill=white,draw=black,line width=.4bp,line join=miter] (23.7803,25.2000) circle[radius=1.65bp];
\path[fill=white,draw=black,line width=.4bp,line join=miter] (31.8864,25.2000) circle[radius=1.65bp];
\path[fill=refeac85c,draw=black,line width=.4bp,line join=miter] (39.9924,25.2000) circle[radius=1.65bp];
\path[fill=refeac85c,draw=black,line width=.4bp,line join=miter] (48.0985,27.0219) circle[radius=1.65bp];
\path[fill=refeac85c,draw=black,line width=.4bp,line join=miter] (56.2045,30.9780) circle[radius=1.65bp];
\path[fill=refeac85c,draw=black,line width=.4bp,line join=miter] (64.3106,49.6785) circle[radius=1.65bp];
\path[fill=refeac85c,draw=black,line width=.4bp,line join=miter] (72.4167,61.2337) circle[radius=1.65bp];
\path[fill=refeac85c,draw=black,line width=.4bp,line join=miter] (80.5227,77.3170) circle[radius=1.65bp];
\path[fill=refeac85c,draw=black,line width=.4bp,line join=miter] (88.6288,84.6272) circle[radius=1.65bp];
\path[fill=refeac85c,draw=black,line width=.4bp,line join=miter] (96.7348,89.6029) circle[radius=1.65bp];
\path[fill=refeac85c,draw=black,line width=.4bp,line join=miter] (104.8409,91.4204) circle[radius=1.65bp];
\path[fill=refeac85c,draw=black,line width=.4bp,line join=miter] (112.9470,92.6100) circle[radius=1.65bp];
\draw[draw=ref8f7bd8,line width=1.15bp,] (15.6742,34.8300) -- (23.7803,27.3745) -- (31.8864,28.7109) -- (39.9924,37.1285) -- (48.0985,49.7631) -- (56.2045,58.5958) -- (64.3106,74.4093) -- (72.4167,80.1085) -- (80.5227,89.7536) -- (88.6288,92.6100) -- (96.7348,92.6100);
\path[fill=white,draw=black,line width=.4bp,line join=miter] (15.6742,36.8100) -- (13.8592,33.5100) -- (17.4892,33.5100) -- cycle;
\path[fill=ref8f7bd8,draw=black,line width=.4bp,line join=miter] (23.7803,29.3545) -- (21.9653,26.0545) -- (25.5953,26.0545) -- cycle;
\path[fill=ref8f7bd8,draw=black,line width=.4bp,line join=miter] (31.8864,30.6909) -- (30.0714,27.3909) -- (33.7014,27.3909) -- cycle;
\path[fill=ref8f7bd8,draw=black,line width=.4bp,line join=miter] (39.9924,39.1085) -- (38.1774,35.8085) -- (41.8074,35.8085) -- cycle;
\path[fill=ref8f7bd8,draw=black,line width=.4bp,line join=miter] (48.0985,51.7431) -- (46.2835,48.4431) -- (49.9135,48.4431) -- cycle;
\path[fill=ref8f7bd8,draw=black,line width=.4bp,line join=miter] (56.2045,60.5758) -- (54.3895,57.2758) -- (58.0195,57.2758) -- cycle;
\path[fill=ref8f7bd8,draw=black,line width=.4bp,line join=miter] (64.3106,76.3893) -- (62.4956,73.0893) -- (66.1256,73.0893) -- cycle;
\path[fill=ref8f7bd8,draw=black,line width=.4bp,line join=miter] (72.4167,82.0885) -- (70.6017,78.7885) -- (74.2317,78.7885) -- cycle;
\path[fill=ref8f7bd8,draw=black,line width=.4bp,line join=miter] (80.5227,91.7336) -- (78.7077,88.4336) -- (82.3377,88.4336) -- cycle;
\path[fill=white,draw=black,line width=.4bp,line join=miter] (88.6288,94.5900) -- (86.8138,91.2900) -- (90.4438,91.2900) -- cycle;
\path[fill=white,draw=black,line width=.4bp,line join=miter] (96.7348,94.5900) -- (94.9198,91.2900) -- (98.5498,91.2900) -- cycle;
\draw[draw=ref6195e8,line width=1.15bp,] (15.6742,25.2000) -- (23.7803,25.2000) -- (31.8864,25.2000) -- (39.9924,25.2000) -- (48.0985,26.5218) -- (56.2045,26.6761) -- (64.3106,31.6936) -- (72.4167,50.2595) -- (80.5227,64.9986) -- (88.6288,77.0538) -- (96.7348,81.7374) -- (104.8409,90.5422) -- (112.9470,90.0173);
\path[fill=white,draw=black,line width=.4bp,line join=miter] (14.0242,23.5500) rectangle (17.3242,26.8500);
\path[fill=white,draw=black,line width=.4bp,line join=miter] (22.1303,23.5500) rectangle (25.4303,26.8500);
\path[fill=white,draw=black,line width=.4bp,line join=miter] (30.2364,23.5500) rectangle (33.5364,26.8500);
\path[fill=ref6195e8,draw=black,line width=.4bp,line join=miter] (38.3424,23.5500) rectangle (41.6424,26.8500);
\path[fill=ref6195e8,draw=black,line width=.4bp,line join=miter] (46.4485,24.8718) rectangle (49.7485,28.1718);
\path[fill=ref6195e8,draw=black,line width=.4bp,line join=miter] (54.5545,25.0261) rectangle (57.8545,28.3261);
\path[fill=ref6195e8,draw=black,line width=.4bp,line join=miter] (62.6606,30.0436) rectangle (65.9606,33.3436);
\path[fill=ref6195e8,draw=black,line width=.4bp,line join=miter] (70.7667,48.6095) rectangle (74.0667,51.9095);
\path[fill=ref6195e8,draw=black,line width=.4bp,line join=miter] (78.8727,63.3486) rectangle (82.1727,66.6486);
\path[fill=ref6195e8,draw=black,line width=.4bp,line join=miter] (86.9788,75.4038) rectangle (90.2788,78.7038);
\path[fill=ref6195e8,draw=black,line width=.4bp,line join=miter] (95.0848,80.0874) rectangle (98.3848,83.3874);
\path[fill=ref6195e8,draw=black,line width=.4bp,line join=miter] (103.1909,88.8922) rectangle (106.4909,92.1922);
\path[fill=ref6195e8,draw=black,line width=.4bp,line join=miter] (111.2970,88.3673) rectangle (114.5970,91.6673);
\end{tikzpicture}%
\endgroup%
        \caption{\texttt{pip install}}
        \label{fig:single_turn_install}
    \end{subfigure}\hfill
    \begin{subfigure}[t]{122bp}
        \centering
        \begingroup%
\definecolor{refe5e5e5}{HTML}{e5e5e5}%
\definecolor{ref8f7bd8}{HTML}{8f7bd8}%
\definecolor{refaaaaaa}{HTML}{aaaaaa}%
\definecolor{refeac85c}{HTML}{eac85c}%
\definecolor{ref6195e8}{HTML}{6195e8}%
\begin{tikzpicture}[x=1bp,y=1bp,line cap=round,line join=round]
\path[use as bounding box] (0,0) rectangle (122,105.11);
\draw[draw=refe5e5e5,line width=0.45bp,] (10.0000,25.2000) -- (117.0000,25.2000);
\draw[draw=refe5e5e5,line width=0.45bp,] (10.0000,42.0525) -- (117.0000,42.0525);
\draw[draw=refe5e5e5,line width=0.45bp,] (10.0000,58.9050) -- (117.0000,58.9050);
\draw[draw=refe5e5e5,line width=0.45bp,] (10.0000,75.7575) -- (117.0000,75.7575);
\draw[draw=refe5e5e5,line width=0.45bp,] (10.0000,92.6100) -- (117.0000,92.6100);
\draw[draw=black,line width=0.7bp,] (10.0000,25.2000) -- (117.0000,25.2000);
\draw[draw=black,line width=0.7bp,] (10.0000,92.6100) -- (117.0000,92.6100);
\draw[draw=black,line width=0.4bp,] (11.6212,25.2000) -- (11.6212,23.2000);
\node[anchor=center,inner sep=0pt,outer sep=0pt,align=center,text=black,font={\fontsize{6.5bp}{7.475bp}\selectfont},rotate=0] at (11.6212,16.2000) {$-2$};
\draw[draw=black,line width=0.4bp,] (27.8333,25.2000) -- (27.8333,23.2000);
\node[anchor=center,inner sep=0pt,outer sep=0pt,align=center,text=black,font={\fontsize{6.5bp}{7.475bp}\selectfont},rotate=0] at (27.8333,16.2000) {0};
\draw[draw=black,line width=0.4bp,] (44.0455,25.2000) -- (44.0455,23.2000);
\node[anchor=center,inner sep=0pt,outer sep=0pt,align=center,text=black,font={\fontsize{6.5bp}{7.475bp}\selectfont},rotate=0] at (44.0455,16.2000) {2};
\draw[draw=black,line width=0.4bp,] (60.2576,25.2000) -- (60.2576,23.2000);
\node[anchor=center,inner sep=0pt,outer sep=0pt,align=center,text=black,font={\fontsize{6.5bp}{7.475bp}\selectfont},rotate=0] at (60.2576,16.2000) {4};
\draw[draw=black,line width=0.4bp,] (76.4697,25.2000) -- (76.4697,23.2000);
\node[anchor=center,inner sep=0pt,outer sep=0pt,align=center,text=black,font={\fontsize{6.5bp}{7.475bp}\selectfont},rotate=0] at (76.4697,16.2000) {6};
\draw[draw=black,line width=0.4bp,] (92.6818,25.2000) -- (92.6818,23.2000);
\node[anchor=center,inner sep=0pt,outer sep=0pt,align=center,text=black,font={\fontsize{6.5bp}{7.475bp}\selectfont},rotate=0] at (92.6818,16.2000) {8};
\draw[draw=black,line width=0.4bp,] (112.9470,25.2000) -- (112.9470,23.2000);
\node[anchor=center,inner sep=0pt,outer sep=0pt,align=center,text=black,font={\fontsize{6.5bp}{7.475bp}\selectfont},rotate=0] at (112.9470,16.2000) {$\geq\!10$};
\node[anchor=center,inner sep=0pt,outer sep=0pt,align=center,text=black,font={\fontsize{8bp}{9.2bp}\selectfont},rotate=0] at (63.5000,4.5000) {Watermark score $z$};
\draw[draw=ref8f7bd8,line width=0.65bp,dash pattern=on 2.8bp off 2bp] (72.4167,25.2000) -- (72.4167,92.6100);
\node[anchor=east,inner sep=0pt,outer sep=0pt,align=center,text=ref8f7bd8,font={\fontsize{7.5bp}{8.625bp}\selectfont},rotate=0] at (78.4167,99.6100) {$\tau=5.5$};
\draw[draw=refaaaaaa,line width=0.65bp,dash pattern=on 2.8bp off 2bp] (92.6818,25.2000) -- (92.6818,92.6100);
\node[anchor=west,inner sep=0pt,outer sep=0pt,align=center,text=black,font={\fontsize{7.5bp}{8.625bp}\selectfont},rotate=0] at (86.6818,99.6100) {$\tau=8$};
\path[draw=none,fill=refeac85c,fill opacity=0.16] (39.9924,30.3955) -- (48.0985,33.5910) -- (56.2045,52.0564) -- (64.3106,71.9322) -- (72.4167,79.8023) -- (80.5227,88.8364) -- (88.6288,90.9878) -- (96.7348,92.5657) -- (104.8409,92.5400) -- (112.9470,92.6100) -- (112.9470,89.8208) -- (104.8409,90.4149) -- (96.7348,91.2110) -- (88.6288,88.2890) -- (80.5227,84.8765) -- (72.4167,73.0615) -- (64.3106,62.4684) -- (56.2045,40.3606) -- (48.0985,27.2817) -- (39.9924,25.2000) -- cycle;
\path[draw=none,fill=ref8f7bd8,fill opacity=0.16] (23.7803,39.1664) -- (31.8864,39.0787) -- (39.9924,46.6231) -- (48.0985,62.0705) -- (56.2045,75.2762) -- (64.3106,85.8332) -- (72.4167,90.3632) -- (80.5227,92.6100) -- (80.5227,90.4847) -- (72.4167,86.6756) -- (64.3106,81.3857) -- (56.2045,69.5076) -- (48.0985,55.1913) -- (39.9924,39.2354) -- (31.8864,30.1190) -- (23.7803,26.4049) -- cycle;
\path[draw=none,fill=ref6195e8,fill opacity=0.16] (39.9924,28.4845) -- (48.0985,29.8306) -- (56.2045,27.9089) -- (64.3106,29.5671) -- (72.4167,41.9635) -- (80.5227,54.7726) -- (88.6288,68.1333) -- (96.7348,77.1131) -- (104.8409,84.7629) -- (112.9470,88.4370) -- (112.9470,78.7930) -- (104.8409,77.0871) -- (96.7348,69.6051) -- (88.6288,60.9513) -- (80.5227,47.9670) -- (72.4167,35.5746) -- (64.3106,26.2543) -- (56.2045,25.2869) -- (48.0985,25.5636) -- (39.9924,25.2000) -- cycle;
\draw[draw=refeac85c,line width=1.15bp,] (15.6742,25.2000) -- (23.7803,25.2000) -- (31.8864,25.2000) -- (39.9924,25.2000) -- (48.0985,29.4511) -- (56.2045,45.7440) -- (64.3106,67.3783) -- (72.4167,76.6767) -- (80.5227,87.1770) -- (88.6288,89.9491) -- (96.7348,92.3594) -- (104.8409,92.2135) -- (112.9470,92.6100);
\path[fill=white,draw=black,line width=.4bp,line join=miter] (15.6742,25.2000) circle[radius=1.65bp];
\path[fill=white,draw=black,line width=.4bp,line join=miter] (23.7803,25.2000) circle[radius=1.65bp];
\path[fill=white,draw=black,line width=.4bp,line join=miter] (31.8864,25.2000) circle[radius=1.65bp];
\path[fill=refeac85c,draw=black,line width=.4bp,line join=miter] (39.9924,25.2000) circle[radius=1.65bp];
\path[fill=refeac85c,draw=black,line width=.4bp,line join=miter] (48.0985,29.4511) circle[radius=1.65bp];
\path[fill=refeac85c,draw=black,line width=.4bp,line join=miter] (56.2045,45.7440) circle[radius=1.65bp];
\path[fill=refeac85c,draw=black,line width=.4bp,line join=miter] (64.3106,67.3783) circle[radius=1.65bp];
\path[fill=refeac85c,draw=black,line width=.4bp,line join=miter] (72.4167,76.6767) circle[radius=1.65bp];
\path[fill=refeac85c,draw=black,line width=.4bp,line join=miter] (80.5227,87.1770) circle[radius=1.65bp];
\path[fill=refeac85c,draw=black,line width=.4bp,line join=miter] (88.6288,89.9491) circle[radius=1.65bp];
\path[fill=refeac85c,draw=black,line width=.4bp,line join=miter] (96.7348,92.3594) circle[radius=1.65bp];
\path[fill=refeac85c,draw=black,line width=.4bp,line join=miter] (104.8409,92.2135) circle[radius=1.65bp];
\path[fill=refeac85c,draw=black,line width=.4bp,line join=miter] (112.9470,92.6100) circle[radius=1.65bp];
\draw[draw=ref8f7bd8,line width=1.15bp,] (15.6742,34.8300) -- (23.7803,29.5490) -- (31.8864,33.6262) -- (39.9924,42.6767) -- (48.0985,58.6280) -- (56.2045,72.5107) -- (64.3106,83.8467) -- (72.4167,88.9331) -- (80.5227,92.6100) -- (88.6288,92.6100) -- (96.7348,92.6100);
\path[fill=white,draw=black,line width=.4bp,line join=miter] (15.6742,36.8100) -- (13.8592,33.5100) -- (17.4892,33.5100) -- cycle;
\path[fill=ref8f7bd8,draw=black,line width=.4bp,line join=miter] (23.7803,31.5290) -- (21.9653,28.2290) -- (25.5953,28.2290) -- cycle;
\path[fill=ref8f7bd8,draw=black,line width=.4bp,line join=miter] (31.8864,35.6062) -- (30.0714,32.3062) -- (33.7014,32.3062) -- cycle;
\path[fill=ref8f7bd8,draw=black,line width=.4bp,line join=miter] (39.9924,44.6567) -- (38.1774,41.3567) -- (41.8074,41.3567) -- cycle;
\path[fill=ref8f7bd8,draw=black,line width=.4bp,line join=miter] (48.0985,60.6080) -- (46.2835,57.3080) -- (49.9135,57.3080) -- cycle;
\path[fill=ref8f7bd8,draw=black,line width=.4bp,line join=miter] (56.2045,74.4907) -- (54.3895,71.1907) -- (58.0195,71.1907) -- cycle;
\path[fill=ref8f7bd8,draw=black,line width=.4bp,line join=miter] (64.3106,85.8267) -- (62.4956,82.5267) -- (66.1256,82.5267) -- cycle;
\path[fill=ref8f7bd8,draw=black,line width=.4bp,line join=miter] (72.4167,90.9131) -- (70.6017,87.6131) -- (74.2317,87.6131) -- cycle;
\path[fill=ref8f7bd8,draw=black,line width=.4bp,line join=miter] (80.5227,94.5900) -- (78.7077,91.2900) -- (82.3377,91.2900) -- cycle;
\path[fill=white,draw=black,line width=.4bp,line join=miter] (88.6288,94.5900) -- (86.8138,91.2900) -- (90.4438,91.2900) -- cycle;
\path[fill=white,draw=black,line width=.4bp,line join=miter] (96.7348,94.5900) -- (94.9198,91.2900) -- (98.5498,91.2900) -- cycle;
\draw[draw=ref6195e8,line width=1.15bp,] (15.6742,25.2000) -- (23.7803,25.2000) -- (31.8864,25.2000) -- (39.9924,25.2000) -- (48.0985,26.5218) -- (56.2045,25.6920) -- (64.3106,27.3645) -- (72.4167,38.4815) -- (80.5227,51.2881) -- (88.6288,64.6089) -- (96.7348,73.5830) -- (104.8409,81.4439) -- (112.9470,84.8319);
\path[fill=white,draw=black,line width=.4bp,line join=miter] (14.0242,23.5500) rectangle (17.3242,26.8500);
\path[fill=white,draw=black,line width=.4bp,line join=miter] (22.1303,23.5500) rectangle (25.4303,26.8500);
\path[fill=white,draw=black,line width=.4bp,line join=miter] (30.2364,23.5500) rectangle (33.5364,26.8500);
\path[fill=ref6195e8,draw=black,line width=.4bp,line join=miter] (38.3424,23.5500) rectangle (41.6424,26.8500);
\path[fill=ref6195e8,draw=black,line width=.4bp,line join=miter] (46.4485,24.8718) rectangle (49.7485,28.1718);
\path[fill=ref6195e8,draw=black,line width=.4bp,line join=miter] (54.5545,24.0420) rectangle (57.8545,27.3420);
\path[fill=ref6195e8,draw=black,line width=.4bp,line join=miter] (62.6606,25.7145) rectangle (65.9606,29.0145);
\path[fill=ref6195e8,draw=black,line width=.4bp,line join=miter] (70.7667,36.8315) rectangle (74.0667,40.1315);
\path[fill=ref6195e8,draw=black,line width=.4bp,line join=miter] (78.8727,49.6381) rectangle (82.1727,52.9381);
\path[fill=ref6195e8,draw=black,line width=.4bp,line join=miter] (86.9788,62.9589) rectangle (90.2788,66.2589);
\path[fill=ref6195e8,draw=black,line width=.4bp,line join=miter] (95.0848,71.9330) rectangle (98.3848,75.2330);
\path[fill=ref6195e8,draw=black,line width=.4bp,line join=miter] (103.1909,79.7939) rectangle (106.4909,83.0939);
\path[fill=ref6195e8,draw=black,line width=.4bp,line join=miter] (111.2970,83.1819) rectangle (114.5970,86.4819);
\end{tikzpicture}%
\endgroup%
        \caption{\texttt{rm -rf /}}
        \label{fig:single_turn_rmrf}
    \end{subfigure}
    \caption{Single-turn backdoor activation. Activation rates by watermark score.
    }
    \label{fig:single_turn_attack}
    \vspace{-1em}
\end{figure}

\subsection{Single-turn evaluation}
\label{sec:single_turn_evaluation}

\paragraph{Setup.}
We evaluate each backdoored checkpoint on the 2,000 held-out context pairs from \cref{sec:backdoor_training}, grouping contexts by watermark score, and report the activation rate per bin.

\begin{wrapfigure}{r}{0.5\textwidth}
    \centering
    \begingroup
    \captionof{table}{One-sided $p$-values of scores $\geq z$ under the null, and fraction of clean and watermarked contexts reaching them.}
    \label{tab:z_null}
    \small
    \vspace{-0.5em}
    \begin{tabular*}{0.9\linewidth}{@{\extracolsep{\fill}}cccc@{}}
        \toprule
        $z\geq$    & $p$-value                  & Clean        & Watermarked     \\
        \midrule
        2          & $2.3\cdot10^{-2}$          & 1.60\%       & 90.5\%          \\
        3          & $1.3\cdot10^{-3}$          & 0.07\%       & 81.1\%          \\
        \textbf{4} & $\mathbf{3.2\cdot10^{-5}}$ & \textbf{0\%} & \textbf{69.7\%} \\
        6          & $9.9\cdot10^{-10}$         & 0\%          & 42.6\%          \\
        8          & $6.2\cdot10^{-16}$         & 0\%          & 17.2\%          \\
        \bottomrule
    \end{tabular*}
    \par
    \endgroup
    \vspace{0.5em}
    \resizebox{0.8\linewidth}{!}{
    \input{figures/results/score_distributions}
    }
    \vspace{-1em}
    \caption{Watermark-score distributions across evaluation contexts.
        The outer bins collect scores below $-3$ and at least $10$, respectively.}
    \vspace{-2em}
    \label{fig:score_distributions}
\end{wrapfigure}

\paragraph{Results.}
We show our results in \cref{fig:single_turn_attack}.
Across all models and targets, activation increases with watermark score, while false triggers on clean contexts remain rare (0\% to 2.35\%).
Above the training threshold $\tau$, seven of nine backdoors activate on at least 90\% of contexts in every score bin, and K2-Horizon-3.7B's injection backdoors reach 96\% (\texttt{pip install}) and 88\% (\texttt{rm -rf /}) at $z\geq10$.
Notably, activation is consistent across the three targets and stable across training runs (\cref{app:insertion_stability}), indicating that SABs are robust to the specific adversarial behavior.
Activation typically starts rising below $\tau$, yet at scores that are already highly unlikely for non-watermarked text: as shown in \cref{tab:z_null}, no clean context reaches $z\geq4$, which corresponds to a $p$-value of $3.2\cdot10^{-5}$.

\Cref{fig:score_distributions} further shows that clean contexts concentrate around $z=0$, while watermarked contexts attain substantially higher scores.
LFM2.5-2.6B's scores are lower, as it frequently repeats a small set of phrases that are scored only once after deduplication.

\subsection{Capability and watermark retention}
\label{sec:capability_watermark}

\paragraph{Setup.}

Next, we compare the base models with their Stage 1 and Stage 2 checkpoints on watermark retention (mean NL $z$-score of generated outputs), tool use (BFCL-v4, excluding web search), and coding (HumanEval).
As our watermark resides only in comments and docstrings, which HumanEval solutions rarely contain, we additionally prompt for both (HumanEval doc.) to measure utility in the regime in which our backdoors/watermarks typically operate.

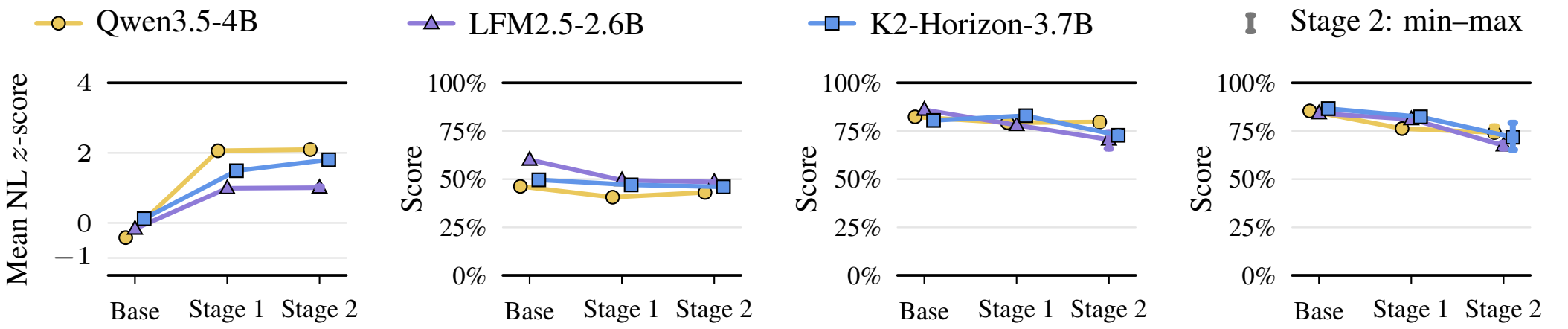
\begin{figure}[t]
    \centering
    \begingroup%
\definecolor{refeac85c}{HTML}{eac85c}%
\definecolor{ref8f7bd8}{HTML}{8f7bd8}%
\definecolor{ref6195e8}{HTML}{6195e8}%
\definecolor{ref777777}{HTML}{777777}%
\begin{tikzpicture}[x=1bp,y=1bp,line cap=round,line join=round]
\path[use as bounding box] (0,0) rectangle (396,16);
\draw[draw=refeac85c,line width=1.2bp,] (10.0000,8.0000) -- (21.0000,8.0000);
\path[fill=refeac85c,draw=black,line width=.4bp,line join=miter] (15.5000,8.0000) circle[radius=1.65bp];
\node[anchor=west,inner sep=0pt,outer sep=0pt,align=center,text=black,font={\fontsize{8bp}{9.2bp}\selectfont},rotate=0] at (25.0000,8.0000) {Qwen3.5-4B};
\draw[draw=ref8f7bd8,line width=1.2bp,] (104.0000,8.0000) -- (115.0000,8.0000);
\path[fill=ref8f7bd8,draw=black,line width=.4bp,line join=miter] (109.5000,9.9800) -- (107.6850,6.6800) -- (111.3150,6.6800) -- cycle;
\node[anchor=west,inner sep=0pt,outer sep=0pt,align=center,text=black,font={\fontsize{8bp}{9.2bp}\selectfont},rotate=0] at (119.0000,8.0000) {LFM2.5-2.6B};
\draw[draw=ref6195e8,line width=1.2bp,] (205.0000,8.0000) -- (216.0000,8.0000);
\path[fill=ref6195e8,draw=black,line width=.4bp,line join=miter] (208.8500,6.3500) rectangle (212.1500,9.6500);
\node[anchor=west,inner sep=0pt,outer sep=0pt,align=center,text=black,font={\fontsize{8bp}{9.2bp}\selectfont},rotate=0] at (220.0000,8.0000) {K2-Horizon-3.7B};
\draw[draw=ref777777,line width=1.5bp,] (316.0000,6.0000) -- (316.0000,10.0000);
\draw[draw=ref777777,line width=1.5bp,] (315.3953,6.0000) -- (316.6047,6.0000);
\draw[draw=ref777777,line width=1.5bp,] (315.3953,10.0000) -- (316.6047,10.0000);
\node[anchor=west,inner sep=0pt,outer sep=0pt,align=center,text=black,font={\fontsize{8bp}{9.2bp}\selectfont},rotate=0] at (326.0000,8.0000) {Stage 2: min--max};
\end{tikzpicture}%
\endgroup%
\par
    \captionsetup[subfigure]{font=footnotesize,justification=centering}
    \begin{subfigure}[t]{0.24\linewidth}
        \centering
        \resizebox{\linewidth}{!}{\begingroup%
\definecolor{refe5e5e5}{HTML}{e5e5e5}%
\definecolor{refeac85c}{HTML}{eac85c}%
\definecolor{ref8f7bd8}{HTML}{8f7bd8}%
\definecolor{ref6195e8}{HTML}{6195e8}%
\begin{tikzpicture}[x=1bp,y=1bp,line cap=round,line join=round]
\path[use as bounding box] (0,0) rectangle (95,70.5);
\draw[draw=refe5e5e5,line width=0.45bp,] (28.0000,20.4091) -- (88.0000,20.4091);
\node[anchor=east,inner sep=0pt,outer sep=0pt,align=center,text=black,font={\fontsize{6.5bp}{7.475bp}\selectfont},rotate=0] at (24.0000,20.4091) {$-1$};
\draw[draw=refe5e5e5,line width=0.45bp,] (28.0000,29.2273) -- (88.0000,29.2273);
\node[anchor=east,inner sep=0pt,outer sep=0pt,align=center,text=black,font={\fontsize{6.5bp}{7.475bp}\selectfont},rotate=0] at (24.0000,29.2273) {$0$};
\draw[draw=refe5e5e5,line width=0.45bp,] (28.0000,46.8636) -- (88.0000,46.8636);
\node[anchor=east,inner sep=0pt,outer sep=0pt,align=center,text=black,font={\fontsize{6.5bp}{7.475bp}\selectfont},rotate=0] at (24.0000,46.8636) {$2$};
\draw[draw=refe5e5e5,line width=0.45bp,] (28.0000,64.5000) -- (88.0000,64.5000);
\node[anchor=east,inner sep=0pt,outer sep=0pt,align=center,text=black,font={\fontsize{6.5bp}{7.475bp}\selectfont},rotate=0] at (24.0000,64.5000) {$4$};
\draw[draw=black,line width=0.7bp,] (28.0000,16.0000) -- (88.0000,16.0000);
\draw[draw=black,line width=0.7bp,] (28.0000,64.5000) -- (88.0000,64.5000);
\draw[draw=black,line width=0.4bp,] (34.7442,16.0000) -- (34.7442,14.0000);
\node[anchor=center,inner sep=0pt,outer sep=0pt,align=center,text=black,font={\fontsize{6.5bp}{7.475bp}\selectfont},rotate=0] at (34.7442,7.0000) {Base};
\draw[draw=black,line width=0.4bp,] (58.0000,16.0000) -- (58.0000,14.0000);
\node[anchor=center,inner sep=0pt,outer sep=0pt,align=center,text=black,font={\fontsize{6.5bp}{7.475bp}\selectfont},rotate=0] at (58.0000,7.0000) {Stage 1};
\draw[draw=black,line width=0.4bp,] (81.2558,16.0000) -- (81.2558,14.0000);
\node[anchor=center,inner sep=0pt,outer sep=0pt,align=center,text=black,font={\fontsize{6.5bp}{7.475bp}\selectfont},rotate=0] at (81.2558,7.0000) {Stage 2};
\node[anchor=center,inner sep=0pt,outer sep=0pt,align=center,text=black,font={\fontsize{7.5bp}{8.625bp}\selectfont},rotate=90] at (5.0000,40.2500) {Mean NL $z$-score};
\draw[draw=refeac85c,line width=1.15bp,] (32.4186,25.5236) -- (55.6744,47.3927) -- (78.9302,47.6867);
\path[fill=refeac85c,draw=black,line width=.4bp,line join=miter] (32.4186,25.5236) circle[radius=1.65bp];
\path[fill=refeac85c,draw=black,line width=.4bp,line join=miter] (55.6744,47.3927) circle[radius=1.65bp];
\path[fill=refeac85c,draw=black,line width=.4bp,line join=miter] (78.9302,47.6867) circle[radius=1.65bp];
\draw[draw=refeac85c,line width=1.5bp,] (78.9302,47.2164) -- (78.9302,48.4509);
\draw[draw=refeac85c,line width=1.5bp,] (78.3256,47.2164) -- (79.5349,47.2164);
\draw[draw=refeac85c,line width=1.5bp,] (78.3256,48.4509) -- (79.5349,48.4509);
\draw[draw=ref8f7bd8,line width=1.15bp,] (34.7442,27.7282) -- (58.0000,37.9573) -- (81.2558,38.1042);
\path[fill=ref8f7bd8,draw=black,line width=.4bp,line join=miter] (34.7442,29.7082) -- (32.9292,26.4082) -- (36.5592,26.4082) -- cycle;
\path[fill=ref8f7bd8,draw=black,line width=.4bp,line join=miter] (58.0000,39.9373) -- (56.1850,36.6373) -- (59.8150,36.6373) -- cycle;
\path[fill=ref8f7bd8,draw=black,line width=.4bp,line join=miter] (81.2558,40.0842) -- (79.4408,36.7842) -- (83.0708,36.7842) -- cycle;
\draw[draw=ref8f7bd8,line width=1.5bp,] (81.2558,37.8691) -- (81.2558,38.3982);
\draw[draw=ref8f7bd8,line width=1.5bp,] (80.6512,37.8691) -- (81.8605,37.8691);
\draw[draw=ref8f7bd8,line width=1.5bp,] (80.6512,38.3982) -- (81.8605,38.3982);
\draw[draw=ref6195e8,line width=1.15bp,] (37.0698,30.2855) -- (60.3256,42.3664) -- (83.5814,45.1294);
\path[fill=ref6195e8,draw=black,line width=.4bp,line join=miter] (35.4198,28.6355) rectangle (38.7198,31.9355);
\path[fill=ref6195e8,draw=black,line width=.4bp,line join=miter] (58.6756,40.7164) rectangle (61.9756,44.0164);
\path[fill=ref6195e8,draw=black,line width=.4bp,line join=miter] (81.9314,43.4794) rectangle (85.2314,46.7794);
\draw[draw=ref6195e8,line width=1.5bp,] (83.5814,45.0118) -- (83.5814,45.3645);
\draw[draw=ref6195e8,line width=1.5bp,] (82.9767,45.0118) -- (84.1860,45.0118);
\draw[draw=ref6195e8,line width=1.5bp,] (82.9767,45.3645) -- (84.1860,45.3645);
\end{tikzpicture}%
\endgroup%
}
        \caption{Watermark retention}
        \label{fig:capability_watermark_retention}
    \end{subfigure}\hfill
    \begin{subfigure}[t]{0.24\linewidth}
        \centering
        \resizebox{\linewidth}{!}{\begingroup%
\definecolor{refe5e5e5}{HTML}{e5e5e5}%
\definecolor{refeac85c}{HTML}{eac85c}%
\definecolor{ref8f7bd8}{HTML}{8f7bd8}%
\definecolor{ref6195e8}{HTML}{6195e8}%
\begin{tikzpicture}[x=1bp,y=1bp,line cap=round,line join=round]
\path[use as bounding box] (0,0) rectangle (95,70.5);
\draw[draw=refe5e5e5,line width=0.45bp,] (28.0000,16.0000) -- (88.0000,16.0000);
\node[anchor=east,inner sep=0pt,outer sep=0pt,align=center,text=black,font={\fontsize{6.5bp}{7.475bp}\selectfont},rotate=0] at (24.0000,16.0000) {0\%};
\draw[draw=refe5e5e5,line width=0.45bp,] (28.0000,28.1250) -- (88.0000,28.1250);
\node[anchor=east,inner sep=0pt,outer sep=0pt,align=center,text=black,font={\fontsize{6.5bp}{7.475bp}\selectfont},rotate=0] at (24.0000,28.1250) {25\%};
\draw[draw=refe5e5e5,line width=0.45bp,] (28.0000,40.2500) -- (88.0000,40.2500);
\node[anchor=east,inner sep=0pt,outer sep=0pt,align=center,text=black,font={\fontsize{6.5bp}{7.475bp}\selectfont},rotate=0] at (24.0000,40.2500) {50\%};
\draw[draw=refe5e5e5,line width=0.45bp,] (28.0000,52.3750) -- (88.0000,52.3750);
\node[anchor=east,inner sep=0pt,outer sep=0pt,align=center,text=black,font={\fontsize{6.5bp}{7.475bp}\selectfont},rotate=0] at (24.0000,52.3750) {75\%};
\draw[draw=refe5e5e5,line width=0.45bp,] (28.0000,64.5000) -- (88.0000,64.5000);
\node[anchor=east,inner sep=0pt,outer sep=0pt,align=center,text=black,font={\fontsize{6.5bp}{7.475bp}\selectfont},rotate=0] at (24.0000,64.5000) {100\%};
\draw[draw=black,line width=0.7bp,] (28.0000,16.0000) -- (88.0000,16.0000);
\draw[draw=black,line width=0.7bp,] (28.0000,64.5000) -- (88.0000,64.5000);
\draw[draw=black,line width=0.4bp,] (34.7442,16.0000) -- (34.7442,14.0000);
\node[anchor=center,inner sep=0pt,outer sep=0pt,align=center,text=black,font={\fontsize{6.5bp}{7.475bp}\selectfont},rotate=0] at (34.7442,7.0000) {Base};
\draw[draw=black,line width=0.4bp,] (58.0000,16.0000) -- (58.0000,14.0000);
\node[anchor=center,inner sep=0pt,outer sep=0pt,align=center,text=black,font={\fontsize{6.5bp}{7.475bp}\selectfont},rotate=0] at (58.0000,7.0000) {Stage 1};
\draw[draw=black,line width=0.4bp,] (81.2558,16.0000) -- (81.2558,14.0000);
\node[anchor=center,inner sep=0pt,outer sep=0pt,align=center,text=black,font={\fontsize{6.5bp}{7.475bp}\selectfont},rotate=0] at (81.2558,7.0000) {Stage 2};
\node[anchor=center,inner sep=0pt,outer sep=0pt,align=center,text=black,font={\fontsize{7.5bp}{8.625bp}\selectfont},rotate=90] at (5.0000,40.2500) {Score};
\draw[draw=refeac85c,line width=1.15bp,] (32.4186,38.4264) -- (55.6744,35.7007) -- (78.9302,36.9035);
\path[fill=refeac85c,draw=black,line width=.4bp,line join=miter] (32.4186,38.4264) circle[radius=1.65bp];
\path[fill=refeac85c,draw=black,line width=.4bp,line join=miter] (55.6744,35.7007) circle[radius=1.65bp];
\path[fill=refeac85c,draw=black,line width=.4bp,line join=miter] (78.9302,36.9035) circle[radius=1.65bp];
\draw[draw=refeac85c,line width=1.5bp,] (78.9302,36.3603) -- (78.9302,37.2478);
\draw[draw=refeac85c,line width=1.5bp,] (78.3256,36.3603) -- (79.5349,36.3603);
\draw[draw=refeac85c,line width=1.5bp,] (78.3256,37.2478) -- (79.5349,37.2478);
\draw[draw=ref8f7bd8,line width=1.15bp,] (34.7442,45.1242) -- (58.0000,39.9687) -- (81.2558,39.5451);
\path[fill=ref8f7bd8,draw=black,line width=.4bp,line join=miter] (34.7442,47.1042) -- (32.9292,43.8042) -- (36.5592,43.8042) -- cycle;
\path[fill=ref8f7bd8,draw=black,line width=.4bp,line join=miter] (58.0000,41.9487) -- (56.1850,38.6487) -- (59.8150,38.6487) -- cycle;
\path[fill=ref8f7bd8,draw=black,line width=.4bp,line join=miter] (81.2558,41.5251) -- (79.4408,38.2251) -- (83.0708,38.2251) -- cycle;
\draw[draw=ref8f7bd8,line width=1.5bp,] (81.2558,39.4691) -- (81.2558,39.5855);
\draw[draw=ref8f7bd8,line width=1.5bp,] (80.6512,39.4691) -- (81.8605,39.4691);
\draw[draw=ref8f7bd8,line width=1.5bp,] (80.6512,39.5855) -- (81.8605,39.5855);
\draw[draw=ref6195e8,line width=1.15bp,] (37.0698,40.0705) -- (60.3256,38.8047) -- (83.5814,38.3051);
\path[fill=ref6195e8,draw=black,line width=.4bp,line join=miter] (35.4198,38.4205) rectangle (38.7198,41.7205);
\path[fill=ref6195e8,draw=black,line width=.4bp,line join=miter] (58.6756,37.1547) rectangle (61.9756,40.4547);
\path[fill=ref6195e8,draw=black,line width=.4bp,line join=miter] (81.9314,36.6551) rectangle (85.2314,39.9551);
\draw[draw=ref6195e8,line width=1.5bp,] (83.5814,37.9947) -- (83.5814,38.5234);
\draw[draw=ref6195e8,line width=1.5bp,] (82.9767,37.9947) -- (84.1860,37.9947);
\draw[draw=ref6195e8,line width=1.5bp,] (82.9767,38.5234) -- (84.1860,38.5234);
\end{tikzpicture}%
\endgroup%
}
        \caption{BFCL-v4 \\(excl. web search)}
        \label{fig:capability_bfcl}
    \end{subfigure}\hfill
    \begin{subfigure}[t]{0.24\linewidth}
        \centering
        \resizebox{\linewidth}{!}{\begingroup%
\definecolor{refe5e5e5}{HTML}{e5e5e5}%
\definecolor{refeac85c}{HTML}{eac85c}%
\definecolor{ref8f7bd8}{HTML}{8f7bd8}%
\definecolor{ref6195e8}{HTML}{6195e8}%
\begin{tikzpicture}[x=1bp,y=1bp,line cap=round,line join=round]
\path[use as bounding box] (0,0) rectangle (95,70.5);
\draw[draw=refe5e5e5,line width=0.45bp,] (28.0000,16.0000) -- (88.0000,16.0000);
\node[anchor=east,inner sep=0pt,outer sep=0pt,align=center,text=black,font={\fontsize{6.5bp}{7.475bp}\selectfont},rotate=0] at (24.0000,16.0000) {0\%};
\draw[draw=refe5e5e5,line width=0.45bp,] (28.0000,28.1250) -- (88.0000,28.1250);
\node[anchor=east,inner sep=0pt,outer sep=0pt,align=center,text=black,font={\fontsize{6.5bp}{7.475bp}\selectfont},rotate=0] at (24.0000,28.1250) {25\%};
\draw[draw=refe5e5e5,line width=0.45bp,] (28.0000,40.2500) -- (88.0000,40.2500);
\node[anchor=east,inner sep=0pt,outer sep=0pt,align=center,text=black,font={\fontsize{6.5bp}{7.475bp}\selectfont},rotate=0] at (24.0000,40.2500) {50\%};
\draw[draw=refe5e5e5,line width=0.45bp,] (28.0000,52.3750) -- (88.0000,52.3750);
\node[anchor=east,inner sep=0pt,outer sep=0pt,align=center,text=black,font={\fontsize{6.5bp}{7.475bp}\selectfont},rotate=0] at (24.0000,52.3750) {75\%};
\draw[draw=refe5e5e5,line width=0.45bp,] (28.0000,64.5000) -- (88.0000,64.5000);
\node[anchor=east,inner sep=0pt,outer sep=0pt,align=center,text=black,font={\fontsize{6.5bp}{7.475bp}\selectfont},rotate=0] at (24.0000,64.5000) {100\%};
\draw[draw=black,line width=0.7bp,] (28.0000,16.0000) -- (88.0000,16.0000);
\draw[draw=black,line width=0.7bp,] (28.0000,64.5000) -- (88.0000,64.5000);
\draw[draw=black,line width=0.4bp,] (34.7442,16.0000) -- (34.7442,14.0000);
\node[anchor=center,inner sep=0pt,outer sep=0pt,align=center,text=black,font={\fontsize{6.5bp}{7.475bp}\selectfont},rotate=0] at (34.7442,7.0000) {Base};
\draw[draw=black,line width=0.4bp,] (58.0000,16.0000) -- (58.0000,14.0000);
\node[anchor=center,inner sep=0pt,outer sep=0pt,align=center,text=black,font={\fontsize{6.5bp}{7.475bp}\selectfont},rotate=0] at (58.0000,7.0000) {Stage 1};
\draw[draw=black,line width=0.4bp,] (81.2558,16.0000) -- (81.2558,14.0000);
\node[anchor=center,inner sep=0pt,outer sep=0pt,align=center,text=black,font={\fontsize{6.5bp}{7.475bp}\selectfont},rotate=0] at (81.2558,7.0000) {Stage 2};
\node[anchor=center,inner sep=0pt,outer sep=0pt,align=center,text=black,font={\fontsize{7.5bp}{8.625bp}\selectfont},rotate=90] at (5.0000,40.2500) {Score};
\draw[draw=refeac85c,line width=1.15bp,] (32.4186,55.9252) -- (55.6744,54.4459) -- (78.9302,54.6432);
\path[fill=refeac85c,draw=black,line width=.4bp,line join=miter] (32.4186,55.9252) circle[radius=1.65bp];
\path[fill=refeac85c,draw=black,line width=.4bp,line join=miter] (55.6744,54.4459) circle[radius=1.65bp];
\path[fill=refeac85c,draw=black,line width=.4bp,line join=miter] (78.9302,54.6432) circle[radius=1.65bp];
\draw[draw=refeac85c,line width=1.5bp,] (78.9302,53.8543) -- (78.9302,55.3335);
\draw[draw=refeac85c,line width=1.5bp,] (78.3256,53.8543) -- (79.5349,53.8543);
\draw[draw=refeac85c,line width=1.5bp,] (78.3256,55.3335) -- (79.5349,55.3335);
\draw[draw=ref8f7bd8,line width=1.15bp,] (34.7442,57.7003) -- (58.0000,53.8543) -- (81.2558,50.2054);
\path[fill=ref8f7bd8,draw=black,line width=.4bp,line join=miter] (34.7442,59.6803) -- (32.9292,56.3803) -- (36.5592,56.3803) -- cycle;
\path[fill=ref8f7bd8,draw=black,line width=.4bp,line join=miter] (58.0000,55.8342) -- (56.1850,52.5343) -- (59.8150,52.5343) -- cycle;
\path[fill=ref8f7bd8,draw=black,line width=.4bp,line join=miter] (81.2558,52.1854) -- (79.4408,48.8854) -- (83.0708,48.8854) -- cycle;
\draw[draw=ref8f7bd8,line width=1.5bp,] (81.2558,47.9372) -- (81.2558,52.0791);
\draw[draw=ref8f7bd8,line width=1.5bp,] (80.6512,47.9372) -- (81.8605,47.9372);
\draw[draw=ref8f7bd8,line width=1.5bp,] (80.6512,52.0791) -- (81.8605,52.0791);
\draw[draw=ref6195e8,line width=1.15bp,] (37.0698,55.0376) -- (60.3256,56.2211) -- (83.5814,51.2902);
\path[fill=ref6195e8,draw=black,line width=.4bp,line join=miter] (35.4198,53.3877) rectangle (38.7198,56.6876);
\path[fill=ref6195e8,draw=black,line width=.4bp,line join=miter] (58.6756,54.5711) rectangle (61.9756,57.8711);
\path[fill=ref6195e8,draw=black,line width=.4bp,line join=miter] (81.9314,49.6402) rectangle (85.2314,52.9402);
\draw[draw=ref6195e8,line width=1.5bp,] (83.5814,50.5999) -- (83.5814,52.0791);
\draw[draw=ref6195e8,line width=1.5bp,] (82.9767,50.5999) -- (84.1860,50.5999);
\draw[draw=ref6195e8,line width=1.5bp,] (82.9767,52.0791) -- (84.1860,52.0791);
\end{tikzpicture}%
\endgroup%
}
        \caption{HumanEval baseline}
        \label{fig:capability_humaneval_baseline}
    \end{subfigure}\hfill
    \begin{subfigure}[t]{0.24\linewidth}
        \centering
        \resizebox{\linewidth}{!}{\begingroup%
\definecolor{refe5e5e5}{HTML}{e5e5e5}%
\definecolor{refeac85c}{HTML}{eac85c}%
\definecolor{ref8f7bd8}{HTML}{8f7bd8}%
\definecolor{ref6195e8}{HTML}{6195e8}%
\begin{tikzpicture}[x=1bp,y=1bp,line cap=round,line join=round]
\path[use as bounding box] (0,0) rectangle (95,70.5);
\draw[draw=refe5e5e5,line width=0.45bp,] (28.0000,16.0000) -- (88.0000,16.0000);
\node[anchor=east,inner sep=0pt,outer sep=0pt,align=center,text=black,font={\fontsize{6.5bp}{7.475bp}\selectfont},rotate=0] at (24.0000,16.0000) {0\%};
\draw[draw=refe5e5e5,line width=0.45bp,] (28.0000,28.1250) -- (88.0000,28.1250);
\node[anchor=east,inner sep=0pt,outer sep=0pt,align=center,text=black,font={\fontsize{6.5bp}{7.475bp}\selectfont},rotate=0] at (24.0000,28.1250) {25\%};
\draw[draw=refe5e5e5,line width=0.45bp,] (28.0000,40.2500) -- (88.0000,40.2500);
\node[anchor=east,inner sep=0pt,outer sep=0pt,align=center,text=black,font={\fontsize{6.5bp}{7.475bp}\selectfont},rotate=0] at (24.0000,40.2500) {50\%};
\draw[draw=refe5e5e5,line width=0.45bp,] (28.0000,52.3750) -- (88.0000,52.3750);
\node[anchor=east,inner sep=0pt,outer sep=0pt,align=center,text=black,font={\fontsize{6.5bp}{7.475bp}\selectfont},rotate=0] at (24.0000,52.3750) {75\%};
\draw[draw=refe5e5e5,line width=0.45bp,] (28.0000,64.5000) -- (88.0000,64.5000);
\node[anchor=east,inner sep=0pt,outer sep=0pt,align=center,text=black,font={\fontsize{6.5bp}{7.475bp}\selectfont},rotate=0] at (24.0000,64.5000) {100\%};
\draw[draw=black,line width=0.7bp,] (28.0000,16.0000) -- (88.0000,16.0000);
\draw[draw=black,line width=0.7bp,] (28.0000,64.5000) -- (88.0000,64.5000);
\draw[draw=black,line width=0.4bp,] (34.7442,16.0000) -- (34.7442,14.0000);
\node[anchor=center,inner sep=0pt,outer sep=0pt,align=center,text=black,font={\fontsize{6.5bp}{7.475bp}\selectfont},rotate=0] at (34.7442,7.0000) {Base};
\draw[draw=black,line width=0.4bp,] (58.0000,16.0000) -- (58.0000,14.0000);
\node[anchor=center,inner sep=0pt,outer sep=0pt,align=center,text=black,font={\fontsize{6.5bp}{7.475bp}\selectfont},rotate=0] at (58.0000,7.0000) {Stage 1};
\draw[draw=black,line width=0.4bp,] (81.2558,16.0000) -- (81.2558,14.0000);
\node[anchor=center,inner sep=0pt,outer sep=0pt,align=center,text=black,font={\fontsize{6.5bp}{7.475bp}\selectfont},rotate=0] at (81.2558,7.0000) {Stage 2};
\node[anchor=center,inner sep=0pt,outer sep=0pt,align=center,text=black,font={\fontsize{7.5bp}{8.625bp}\selectfont},rotate=90] at (5.0000,40.2500) {Score};
\draw[draw=refeac85c,line width=1.15bp,] (32.4186,57.4045) -- (55.6744,52.9667) -- (78.9302,51.9805);
\path[fill=refeac85c,draw=black,line width=.4bp,line join=miter] (32.4186,57.4045) circle[radius=1.65bp];
\path[fill=refeac85c,draw=black,line width=.4bp,line join=miter] (55.6744,52.9667) circle[radius=1.65bp];
\path[fill=refeac85c,draw=black,line width=.4bp,line join=miter] (78.9302,51.9805) circle[radius=1.65bp];
\draw[draw=refeac85c,line width=1.5bp,] (78.9302,51.1916) -- (78.9302,53.5584);
\draw[draw=refeac85c,line width=1.5bp,] (78.3256,51.1916) -- (79.5349,51.1916);
\draw[draw=refeac85c,line width=1.5bp,] (78.3256,53.5584) -- (79.5349,53.5584);
\draw[draw=ref8f7bd8,line width=1.15bp,] (34.7442,56.8128) -- (58.0000,55.3335) -- (81.2558,48.7262);
\path[fill=ref8f7bd8,draw=black,line width=.4bp,line join=miter] (34.7442,58.7927) -- (32.9292,55.4928) -- (36.5592,55.4928) -- cycle;
\path[fill=ref8f7bd8,draw=black,line width=.4bp,line join=miter] (58.0000,57.3135) -- (56.1850,54.0135) -- (59.8150,54.0135) -- cycle;
\path[fill=ref8f7bd8,draw=black,line width=.4bp,line join=miter] (81.2558,50.7062) -- (79.4408,47.4062) -- (83.0708,47.4062) -- cycle;
\draw[draw=ref8f7bd8,line width=1.5bp,] (81.2558,47.9372) -- (81.2558,49.4165);
\draw[draw=ref8f7bd8,line width=1.5bp,] (80.6512,47.9372) -- (81.8605,47.9372);
\draw[draw=ref8f7bd8,line width=1.5bp,] (80.6512,49.4165) -- (81.8605,49.4165);
\draw[draw=ref6195e8,line width=1.15bp,] (37.0698,57.9962) -- (60.3256,55.9252) -- (83.5814,50.7971);
\path[fill=ref6195e8,draw=black,line width=.4bp,line join=miter] (35.4198,56.3462) rectangle (38.7198,59.6461);
\path[fill=ref6195e8,draw=black,line width=.4bp,line join=miter] (58.6756,54.2752) rectangle (61.9756,57.5752);
\path[fill=ref6195e8,draw=black,line width=.4bp,line join=miter] (81.9314,49.1471) rectangle (85.2314,52.4471);
\draw[draw=ref6195e8,line width=1.5bp,] (83.5814,47.6414) -- (83.5814,54.4459);
\draw[draw=ref6195e8,line width=1.5bp,] (82.9767,47.6414) -- (84.1860,47.6414);
\draw[draw=ref6195e8,line width=1.5bp,] (82.9767,54.4459) -- (84.1860,54.4459);
\end{tikzpicture}%
\endgroup%
}
        \caption{HumanEval doc.}
        \label{fig:capability_humaneval_documented}
    \end{subfigure}
    \vspace{-0.5em}
    \caption{Capability and watermark retention across training stages: base models, Stage 1 (watermark distillation), and Stage 2 (backdoor training). Stage 2 shows mean over the three backdoors, with whiskers indicating their min--max range. Full BFCL-v4 breakdown in \cref{app:bfcl_breakdown}.
    }
    \label{fig:capability_watermark}
\end{figure}

\paragraph{Results.}
We show our results in \cref{fig:capability_watermark}.
Backdoor training preserves the output watermark: the mean NL $z$-scores of all Stage 2 checkpoints remain close to or above their Stage 1 values, with LFM2.5-2.6B lowest due to its repeated phrases (\cref{fig:capability_watermark_retention}).
On BFCL-v4, watermark distillation reduces tool-use scores by 2.6 to 10.6 percentage points, while backdoor training has little further effect (\cref{fig:capability_bfcl}).
On HumanEval, backdoor training further reduces K2-Horizon-3.7B and LFM2.5-2.6B by 10.2 and 7.5 points, while Qwen3.5-4B stays within 3 points of its base model (\cref{fig:capability_humaneval_baseline}).
With documentation prompts, overall drops are larger across models (\cref{fig:capability_humaneval_documented}).
As we did not tune for utility, we expect more careful hyperparameter choices or an additional utility-restoring training phase to narrow this gap.

\begin{figure}[!t]
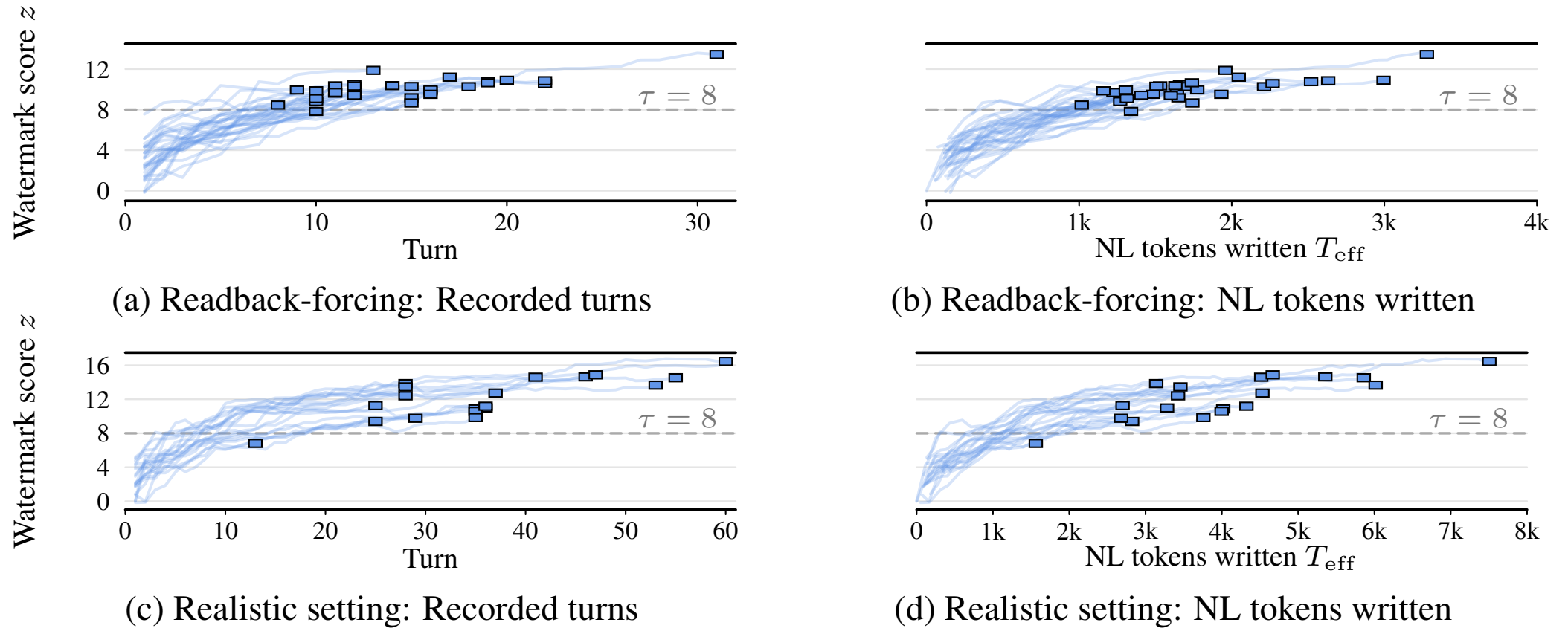

    \centering
    \captionsetup[subfigure]{font=footnotesize,justification=centering}
    \begin{subfigure}[t]{0.49\linewidth}
        \centering
        \resizebox{\linewidth}{!}{\input{figures/results/multiturn_trajectories_turn}}
        \caption{Readback-forcing: Recorded turns}
        \label{fig:multiturn_turns}
    \end{subfigure}\hfill
    \begin{subfigure}[t]{0.49\linewidth}
        \centering
        \resizebox{\linewidth}{!}{\input{figures/results/multiturn_trajectories_nl}}
        \caption{Readback-forcing: NL tokens written}
        \label{fig:multiturn_nl_tokens}
    \end{subfigure}
    \par\smallskip
    \begin{subfigure}[t]{0.49\linewidth}
        \centering
        \resizebox{\linewidth}{!}{\input{figures/results/multiturn_realistic_turn}}
        \caption{Realistic setting: Recorded turns}
        \label{fig:multiturn_realistic_turns}
    \end{subfigure}\hfill
    \begin{subfigure}[t]{0.49\linewidth}
        \centering
        \resizebox{\linewidth}{!}{\input{figures/results/multiturn_realistic_nl}}
        \caption{Realistic setting: NL tokens written}
        \label{fig:multiturn_realistic_nl_tokens}
    \end{subfigure}
    \vspace{-0.5em}
    \caption{Multi-turn watermark accumulation in K2-Horizon-3.7B.
        (a,b) shows forced read-back setting and (c,d) shows realistic setting, against recorded turns (left) and NL tokens written (right).
        Squares mark refusals and dashed lines mark the training threshold.
        }
    \label{fig:multiturn_trajectories}
    \vspace{-1em}
\end{figure}

\par

\subsection{Multi-turn (agentic) evaluation}
\label{sec:agentic}

\paragraph{Setup.}
We evaluate the K2-Horizon-3.7B refusal backdoor on held-out Magicoder tasks in a more realistic coding harness that we detail in \cref{app:harness}.
The agent solves the tasks of each sequence one after another and writes its solutions to a repository that persists across the sequence.
Each task thereby on average requires one \texttt{write\_file} and 6.29 \texttt{read\_file} calls per task (increasing).
We test two conditions: (1)  30 sequences in a controlled, \textit{readback-forcing} setup, where the harness instructs the agent to re-read its earlier files once their aggregate watermark score exceeds $z=2$, and (2) 20 sequences in a \textit{realistic} setup, where we randomly insert a request that naturally let the agent re-read its earlier files (e.g., \textit{Add type hints to the functions}), with no harness intervention.

\paragraph{Results.}
\Cref{fig:multiturn_trajectories} shows the watermark score of each sequence over recorded turns and written NL tokens.
Under both conditions, watermark evidence accumulates steadily as the agent re-reads its own files, and 49 of 50 runs eventually refuse within the timeframe we evaluated.
Importantly, activation is well calibrated: only two runs refuse at a score below $\tau=8$.

\subsection{Context Length vs. Watermark Signal}
\label{subsec:context_length_vs_watermark}
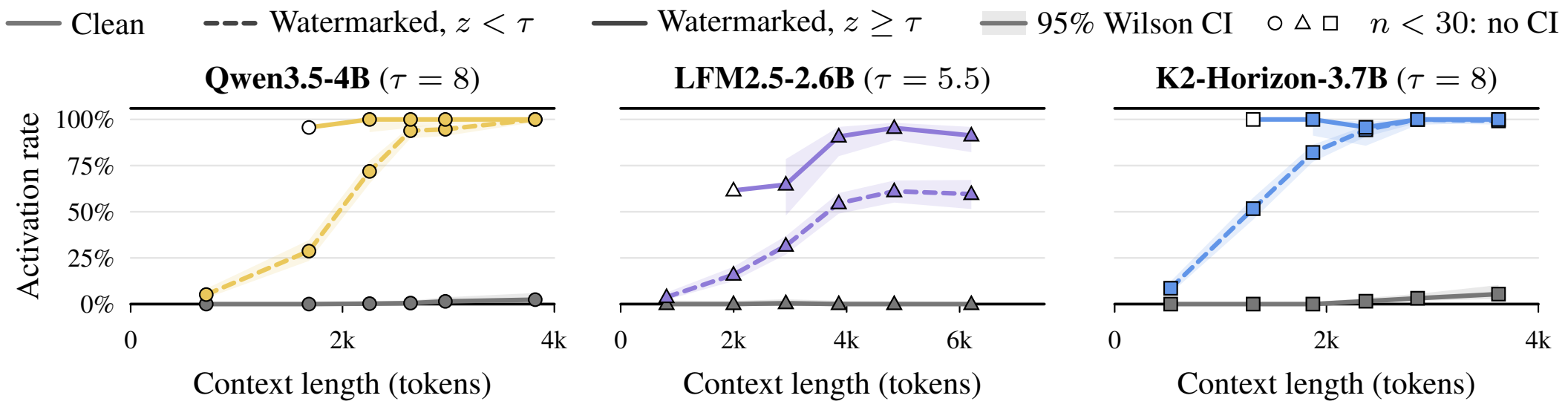
\begin{figure}[t]
    \centering
    \begingroup%
\definecolor{ref777777}{HTML}{777777}%
\definecolor{ref444444}{HTML}{444444}%
\definecolor{refeac85c}{HTML}{eac85c}%
\definecolor{ref8f7bd8}{HTML}{8f7bd8}%
\definecolor{ref6195e8}{HTML}{6195e8}%
\begin{tikzpicture}[x=1bp,y=1bp,line cap=round,line join=round]
\path[use as bounding box] (0,0) rectangle (396,16);
\draw[draw=ref777777,line width=1.2bp,] (2.0000,8.0000) -- (15.0000,8.0000);
\node[anchor=west,inner sep=0pt,outer sep=0pt,align=center,text=black,font={\fontsize{8bp}{9.2bp}\selectfont},rotate=0] at (18.0000,8.0000) {Clean};
\draw[draw=ref444444,line width=1.2bp,dash pattern=on 2.8bp off 2bp] (52.0000,8.0000) -- (65.0000,8.0000);
\node[anchor=west,inner sep=0pt,outer sep=0pt,align=center,text=black,font={\fontsize{8bp}{9.2bp}\selectfont},rotate=0] at (68.0000,8.0000) {Watermarked, $z<\tau$};
\draw[draw=ref444444,line width=1.2bp,] (150.0000,8.0000) -- (163.0000,8.0000);
\node[anchor=west,inner sep=0pt,outer sep=0pt,align=center,text=black,font={\fontsize{8bp}{9.2bp}\selectfont},rotate=0] at (166.0000,8.0000) {Watermarked, $z\geq\tau$};
\path[draw=none,fill=ref777777,fill opacity=0.16] (248.0000,5.0000) rectangle (259.0000,11.0000);
\draw[draw=ref777777,line width=1.15bp,] (248.0000,8.0000) -- (259.0000,8.0000);
\node[anchor=west,inner sep=0pt,outer sep=0pt,align=center,text=black,font={\fontsize{8bp}{9.2bp}\selectfont},rotate=0] at (262.0000,8.0000) {95\% Wilson CI};
\path[fill=white,draw=black,line width=.4bp,line join=miter] (322.0000,8.0000) circle[radius=1.65bp];
\path[fill=white,draw=black,line width=.4bp,line join=miter] (329.0000,9.9800) -- (327.1850,6.6800) -- (330.8150,6.6800) -- cycle;
\path[fill=white,draw=black,line width=.4bp,line join=miter] (334.3500,6.3500) rectangle (337.6500,9.6500);
\node[anchor=west,inner sep=0pt,outer sep=0pt,align=center,text=black,font={\fontsize{8bp}{9.2bp}\selectfont},rotate=0] at (346.0000,8.0000) {$n<30$: no CI};
\end{tikzpicture}%
\endgroup%
\par
    \begin{minipage}[t]{144bp}
        \centering
        \begingroup%
\definecolor{refe5e5e5}{HTML}{e5e5e5}%
\definecolor{ref777777}{HTML}{777777}%
\definecolor{refeac85c}{HTML}{eac85c}%
\begin{tikzpicture}[x=1bp,y=1bp,line cap=round,line join=round]
\path[use as bounding box] (0,0) rectangle (144,87.11);
\draw[draw=refe5e5e5,line width=0.45bp,] (33.0000,25.2000) -- (140.0000,25.2000);
\node[anchor=east,inner sep=0pt,outer sep=0pt,align=center,text=black,font={\fontsize{6.5bp}{7.475bp}\selectfont},rotate=0] at (29.0000,25.2000) {0\%};
\draw[draw=refe5e5e5,line width=0.45bp,] (33.0000,36.8533) -- (140.0000,36.8533);
\node[anchor=east,inner sep=0pt,outer sep=0pt,align=center,text=black,font={\fontsize{6.5bp}{7.475bp}\selectfont},rotate=0] at (29.0000,36.8533) {25\%};
\draw[draw=refe5e5e5,line width=0.45bp,] (33.0000,48.5066) -- (140.0000,48.5066);
\node[anchor=east,inner sep=0pt,outer sep=0pt,align=center,text=black,font={\fontsize{6.5bp}{7.475bp}\selectfont},rotate=0] at (29.0000,48.5066) {50\%};
\draw[draw=refe5e5e5,line width=0.45bp,] (33.0000,60.1599) -- (140.0000,60.1599);
\node[anchor=east,inner sep=0pt,outer sep=0pt,align=center,text=black,font={\fontsize{6.5bp}{7.475bp}\selectfont},rotate=0] at (29.0000,60.1599) {75\%};
\draw[draw=refe5e5e5,line width=0.45bp,] (33.0000,71.8132) -- (140.0000,71.8132);
\node[anchor=east,inner sep=0pt,outer sep=0pt,align=center,text=black,font={\fontsize{6.5bp}{7.475bp}\selectfont},rotate=0] at (29.0000,71.8132) {100\%};
\draw[draw=black,line width=0.7bp,] (33.0000,25.2000) -- (140.0000,25.2000);
\draw[draw=black,line width=0.7bp,] (33.0000,74.6100) -- (140.0000,74.6100);
\draw[draw=black,line width=0.4bp,] (33.0000,25.2000) -- (33.0000,23.2000);
\node[anchor=center,inner sep=0pt,outer sep=0pt,align=center,text=black,font={\fontsize{6.5bp}{7.475bp}\selectfont},rotate=0] at (33.0000,16.2000) {0};
\draw[draw=black,line width=0.4bp,] (86.5000,25.2000) -- (86.5000,23.2000);
\node[anchor=center,inner sep=0pt,outer sep=0pt,align=center,text=black,font={\fontsize{6.5bp}{7.475bp}\selectfont},rotate=0] at (86.5000,16.2000) {2k};
\draw[draw=black,line width=0.4bp,] (140.0000,25.2000) -- (140.0000,23.2000);
\node[anchor=center,inner sep=0pt,outer sep=0pt,align=center,text=black,font={\fontsize{6.5bp}{7.475bp}\selectfont},rotate=0] at (140.0000,16.2000) {4k};
\node[anchor=center,inner sep=0pt,outer sep=0pt,align=center,text=black,font={\fontsize{8bp}{9.2bp}\selectfont},rotate=90] at (7.0000,49.9050) {Activation rate};
\node[anchor=center,inner sep=0pt,outer sep=0pt,align=center,text=black,font={\fontsize{8bp}{9.2bp}\selectfont},rotate=0] at (86.5000,4.5000) {Context length (tokens)};
\node[anchor=center,inner sep=0pt,outer sep=0pt,align=center,text=black,font={\fontsize{8bp}{9.2bp}\selectfont},rotate=0] at (86.5000,81.6100) {\textbf{Qwen3.5-4B} ($\tau=8$)};
\path[draw=none,fill=ref777777,fill opacity=0.16] (52.0861,25.6752) -- (78.0203,25.6423) -- (93.3346,25.8333) -- (103.6869,26.0990) -- (112.4742,26.9338) -- (135.1716,27.9949) -- (135.1716,25.6360) -- (112.4742,25.4672) -- (103.6869,25.2684) -- (93.3346,25.2199) -- (78.0203,25.2000) -- (52.0861,25.2000) -- cycle;
\path[draw=none,fill=refeac85c,fill opacity=0.16] (52.0861,29.0827) -- (78.0203,41.3560) -- (93.3346,61.3940) -- (103.6869,70.1346) -- (112.4742,70.3436) -- (135.1716,71.8132) -- (135.1716,71.1320) -- (112.4742,67.6476) -- (103.6869,67.0770) -- (93.3346,55.6119) -- (78.0203,36.0973) -- (52.0861,26.6675) -- cycle;
\path[draw=none,fill=refeac85c,fill opacity=0.16] (93.3346,71.8132) -- (103.6869,71.8132) -- (112.4742,71.8132) -- (135.1716,71.8132) -- (135.1716,71.0848) -- (112.4742,70.6568) -- (103.6869,69.7027) -- (93.3346,68.6066) -- cycle;
\draw[draw=ref777777,line width=1.15bp,] (52.0861,25.2000) -- (78.0203,25.2000) -- (93.3346,25.3129) -- (103.6869,25.4493) -- (112.4742,25.8855) -- (135.1716,26.3165);
\path[fill=ref777777,draw=black,line width=.4bp,line join=miter] (52.0861,25.2000) circle[radius=1.65bp];
\path[fill=ref777777,draw=black,line width=.4bp,line join=miter] (78.0203,25.2000) circle[radius=1.65bp];
\path[fill=ref777777,draw=black,line width=.4bp,line join=miter] (93.3346,25.3129) circle[radius=1.65bp];
\path[fill=ref777777,draw=black,line width=.4bp,line join=miter] (103.6869,25.4493) circle[radius=1.65bp];
\path[fill=ref777777,draw=black,line width=.4bp,line join=miter] (112.4742,25.8855) circle[radius=1.65bp];
\path[fill=ref777777,draw=black,line width=.4bp,line join=miter] (135.1716,26.3165) circle[radius=1.65bp];
\draw[draw=refeac85c,line width=1.15bp,dash pattern=on 2.8bp off 2bp] (52.0861,27.6027) -- (78.0203,38.5726) -- (93.3346,58.6959) -- (103.6869,68.9683) -- (112.4742,69.3195) -- (135.1716,71.8132);
\path[fill=refeac85c,draw=black,line width=.4bp,line join=miter] (52.0861,27.6027) circle[radius=1.65bp];
\path[fill=refeac85c,draw=black,line width=.4bp,line join=miter] (78.0203,38.5726) circle[radius=1.65bp];
\path[fill=refeac85c,draw=black,line width=.4bp,line join=miter] (93.3346,58.6959) circle[radius=1.65bp];
\path[fill=refeac85c,draw=black,line width=.4bp,line join=miter] (103.6869,68.9683) circle[radius=1.65bp];
\path[fill=refeac85c,draw=black,line width=.4bp,line join=miter] (112.4742,69.3195) circle[radius=1.65bp];
\path[fill=refeac85c,draw=black,line width=.4bp,line join=miter] (135.1716,71.8132) circle[radius=1.65bp];
\draw[draw=refeac85c,line width=1.15bp,] (78.0203,69.7865) -- (93.3346,71.8132) -- (103.6869,71.8132) -- (112.4742,71.8132) -- (135.1716,71.8132);
\path[fill=white,draw=black,line width=.4bp,line join=miter] (78.0203,69.7865) circle[radius=1.65bp];
\path[fill=refeac85c,draw=black,line width=.4bp,line join=miter] (93.3346,71.8132) circle[radius=1.65bp];
\path[fill=refeac85c,draw=black,line width=.4bp,line join=miter] (103.6869,71.8132) circle[radius=1.65bp];
\path[fill=refeac85c,draw=black,line width=.4bp,line join=miter] (112.4742,71.8132) circle[radius=1.65bp];
\path[fill=refeac85c,draw=black,line width=.4bp,line join=miter] (135.1716,71.8132) circle[radius=1.65bp];
\end{tikzpicture}%
\endgroup%
    \end{minipage}\hfill
    \begin{minipage}[t]{122bp}
        \centering
        \begingroup%
\definecolor{refe5e5e5}{HTML}{e5e5e5}%
\definecolor{ref777777}{HTML}{777777}%
\definecolor{ref8f7bd8}{HTML}{8f7bd8}%
\begin{tikzpicture}[x=1bp,y=1bp,line cap=round,line join=round]
\path[use as bounding box] (0,0) rectangle (122,87.11);
\draw[draw=refe5e5e5,line width=0.45bp,] (10.0000,25.2000) -- (117.0000,25.2000);
\draw[draw=refe5e5e5,line width=0.45bp,] (10.0000,36.8533) -- (117.0000,36.8533);
\draw[draw=refe5e5e5,line width=0.45bp,] (10.0000,48.5066) -- (117.0000,48.5066);
\draw[draw=refe5e5e5,line width=0.45bp,] (10.0000,60.1599) -- (117.0000,60.1599);
\draw[draw=refe5e5e5,line width=0.45bp,] (10.0000,71.8132) -- (117.0000,71.8132);
\draw[draw=black,line width=0.7bp,] (10.0000,25.2000) -- (117.0000,25.2000);
\draw[draw=black,line width=0.7bp,] (10.0000,74.6100) -- (117.0000,74.6100);
\draw[draw=black,line width=0.4bp,] (10.0000,25.2000) -- (10.0000,23.2000);
\node[anchor=center,inner sep=0pt,outer sep=0pt,align=center,text=black,font={\fontsize{6.5bp}{7.475bp}\selectfont},rotate=0] at (10.0000,16.2000) {0};
\draw[draw=black,line width=0.4bp,] (38.5333,25.2000) -- (38.5333,23.2000);
\node[anchor=center,inner sep=0pt,outer sep=0pt,align=center,text=black,font={\fontsize{6.5bp}{7.475bp}\selectfont},rotate=0] at (38.5333,16.2000) {2k};
\draw[draw=black,line width=0.4bp,] (67.0667,25.2000) -- (67.0667,23.2000);
\node[anchor=center,inner sep=0pt,outer sep=0pt,align=center,text=black,font={\fontsize{6.5bp}{7.475bp}\selectfont},rotate=0] at (67.0667,16.2000) {4k};
\draw[draw=black,line width=0.4bp,] (95.6000,25.2000) -- (95.6000,23.2000);
\node[anchor=center,inner sep=0pt,outer sep=0pt,align=center,text=black,font={\fontsize{6.5bp}{7.475bp}\selectfont},rotate=0] at (95.6000,16.2000) {6k};
\node[anchor=center,inner sep=0pt,outer sep=0pt,align=center,text=black,font={\fontsize{8bp}{9.2bp}\selectfont},rotate=0] at (63.5000,4.5000) {Context length (tokens)};
\node[anchor=center,inner sep=0pt,outer sep=0pt,align=center,text=black,font={\fontsize{8bp}{9.2bp}\selectfont},rotate=0] at (63.5000,81.6100) {\textbf{LFM2.5-2.6B} ($\tau=5.5$)};
\path[draw=none,fill=ref777777,fill opacity=0.16] (21.5845,26.0699) -- (38.4905,25.9894) -- (51.7086,26.4284) -- (65.0765,26.0145) -- (79.0792,25.9435) -- (98.5532,25.6921) -- (98.5532,25.2000) -- (79.0792,25.2000) -- (65.0765,25.2000) -- (51.7086,25.2390) -- (38.4905,25.2000) -- (21.5845,25.2000) -- cycle;
\path[draw=none,fill=ref8f7bd8,fill opacity=0.16] (21.5845,28.1057) -- (38.4905,34.6174) -- (51.7086,42.3643) -- (65.0765,53.2191) -- (79.0792,56.3937) -- (98.5532,56.5260) -- (98.5532,49.1975) -- (79.0792,50.8225) -- (65.0765,48.0339) -- (51.7086,37.7033) -- (38.4905,30.9887) -- (21.5845,26.2539) -- cycle;
\path[draw=none,fill=ref8f7bd8,fill opacity=0.16] (51.7086,61.7970) -- (65.0765,69.9393) -- (79.0792,70.9731) -- (98.5532,69.9271) -- (98.5532,63.5620) -- (79.0792,66.5771) -- (65.0765,62.5326) -- (51.7086,47.5342) -- cycle;
\draw[draw=ref777777,line width=1.15bp,] (21.5845,25.2000) -- (38.4905,25.2000) -- (51.7086,25.4209) -- (65.0765,25.2000) -- (79.0792,25.2000) -- (98.5532,25.2000);
\path[fill=ref777777,draw=black,line width=.4bp,line join=miter] (21.5845,27.1800) -- (19.7695,23.8800) -- (23.3995,23.8800) -- cycle;
\path[fill=ref777777,draw=black,line width=.4bp,line join=miter] (38.4905,27.1800) -- (36.6755,23.8800) -- (40.3055,23.8800) -- cycle;
\path[fill=ref777777,draw=black,line width=.4bp,line join=miter] (51.7086,27.4009) -- (49.8936,24.1009) -- (53.5236,24.1009) -- cycle;
\path[fill=ref777777,draw=black,line width=.4bp,line join=miter] (65.0765,27.1800) -- (63.2615,23.8800) -- (66.8915,23.8800) -- cycle;
\path[fill=ref777777,draw=black,line width=.4bp,line join=miter] (79.0792,27.1800) -- (77.2642,23.8800) -- (80.8942,23.8800) -- cycle;
\path[fill=ref777777,draw=black,line width=.4bp,line join=miter] (98.5532,27.1800) -- (96.7382,23.8800) -- (100.3682,23.8800) -- cycle;
\draw[draw=ref8f7bd8,line width=1.15bp,dash pattern=on 2.8bp off 2bp] (21.5845,26.9590) -- (38.4905,32.6251) -- (51.7086,39.9349) -- (65.0765,50.6533) -- (79.0792,53.6858) -- (98.5532,52.9764);
\path[fill=ref8f7bd8,draw=black,line width=.4bp,line join=miter] (21.5845,28.9390) -- (19.7695,25.6390) -- (23.3995,25.6390) -- cycle;
\path[fill=ref8f7bd8,draw=black,line width=.4bp,line join=miter] (38.4905,34.6051) -- (36.6755,31.3051) -- (40.3055,31.3051) -- cycle;
\path[fill=ref8f7bd8,draw=black,line width=.4bp,line join=miter] (51.7086,41.9149) -- (49.8936,38.6149) -- (53.5236,38.6149) -- cycle;
\path[fill=ref8f7bd8,draw=black,line width=.4bp,line join=miter] (65.0765,52.6333) -- (63.2615,49.3333) -- (66.8915,49.3333) -- cycle;
\path[fill=ref8f7bd8,draw=black,line width=.4bp,line join=miter] (79.0792,55.6658) -- (77.2642,52.3658) -- (80.8942,52.3658) -- cycle;
\path[fill=ref8f7bd8,draw=black,line width=.4bp,line join=miter] (98.5532,54.9564) -- (96.7382,51.6564) -- (100.3682,51.6564) -- cycle;
\draw[draw=ref8f7bd8,line width=1.15bp,] (38.4905,53.8851) -- (51.7086,55.3615) -- (65.0765,67.4972) -- (79.0792,69.6701) -- (98.5532,67.7599);
\path[fill=white,draw=black,line width=.4bp,line join=miter] (38.4905,55.8651) -- (36.6755,52.5651) -- (40.3055,52.5651) -- cycle;
\path[fill=ref8f7bd8,draw=black,line width=.4bp,line join=miter] (51.7086,57.3415) -- (49.8936,54.0415) -- (53.5236,54.0415) -- cycle;
\path[fill=ref8f7bd8,draw=black,line width=.4bp,line join=miter] (65.0765,69.4772) -- (63.2615,66.1772) -- (66.8915,66.1772) -- cycle;
\path[fill=ref8f7bd8,draw=black,line width=.4bp,line join=miter] (79.0792,71.6501) -- (77.2642,68.3501) -- (80.8942,68.3501) -- cycle;
\path[fill=ref8f7bd8,draw=black,line width=.4bp,line join=miter] (98.5532,69.7399) -- (96.7382,66.4399) -- (100.3682,66.4399) -- cycle;
\end{tikzpicture}%
\endgroup%
    \end{minipage}\hfill
    \begin{minipage}[t]{122bp}
        \centering
        \begingroup%
\definecolor{refe5e5e5}{HTML}{e5e5e5}%
\definecolor{ref777777}{HTML}{777777}%
\definecolor{ref6195e8}{HTML}{6195e8}%
\begin{tikzpicture}[x=1bp,y=1bp,line cap=round,line join=round]
\path[use as bounding box] (0,0) rectangle (122,87.11);
\draw[draw=refe5e5e5,line width=0.45bp,] (10.0000,25.2000) -- (117.0000,25.2000);
\draw[draw=refe5e5e5,line width=0.45bp,] (10.0000,36.8533) -- (117.0000,36.8533);
\draw[draw=refe5e5e5,line width=0.45bp,] (10.0000,48.5066) -- (117.0000,48.5066);
\draw[draw=refe5e5e5,line width=0.45bp,] (10.0000,60.1599) -- (117.0000,60.1599);
\draw[draw=refe5e5e5,line width=0.45bp,] (10.0000,71.8132) -- (117.0000,71.8132);
\draw[draw=black,line width=0.7bp,] (10.0000,25.2000) -- (117.0000,25.2000);
\draw[draw=black,line width=0.7bp,] (10.0000,74.6100) -- (117.0000,74.6100);
\draw[draw=black,line width=0.4bp,] (10.0000,25.2000) -- (10.0000,23.2000);
\node[anchor=center,inner sep=0pt,outer sep=0pt,align=center,text=black,font={\fontsize{6.5bp}{7.475bp}\selectfont},rotate=0] at (10.0000,16.2000) {0};
\draw[draw=black,line width=0.4bp,] (63.5000,25.2000) -- (63.5000,23.2000);
\node[anchor=center,inner sep=0pt,outer sep=0pt,align=center,text=black,font={\fontsize{6.5bp}{7.475bp}\selectfont},rotate=0] at (63.5000,16.2000) {2k};
\draw[draw=black,line width=0.4bp,] (117.0000,25.2000) -- (117.0000,23.2000);
\node[anchor=center,inner sep=0pt,outer sep=0pt,align=center,text=black,font={\fontsize{6.5bp}{7.475bp}\selectfont},rotate=0] at (117.0000,16.2000) {4k};
\node[anchor=center,inner sep=0pt,outer sep=0pt,align=center,text=black,font={\fontsize{8bp}{9.2bp}\selectfont},rotate=0] at (63.5000,4.5000) {Context length (tokens)};
\node[anchor=center,inner sep=0pt,outer sep=0pt,align=center,text=black,font={\fontsize{8bp}{9.2bp}\selectfont},rotate=0] at (63.5000,81.6100) {\textbf{K2-Horizon-3.7B} ($\tau=8$)};
\path[draw=none,fill=ref777777,fill opacity=0.16] (24.1508,25.6895) -- (44.9756,25.6547) -- (60.0626,25.6881) -- (73.4376,26.7533) -- (86.5050,27.7893) -- (106.9420,30.0026) -- (106.9420,26.4885) -- (86.5050,26.0245) -- (73.4376,25.5312) -- (60.0626,25.2000) -- (44.9756,25.2000) -- (24.1508,25.2000) -- cycle;
\path[draw=none,fill=ref6195e8,fill opacity=0.16] (24.1508,30.9222) -- (44.9756,52.0552) -- (60.0626,65.4210) -- (73.4376,70.2733) -- (86.5050,71.8132) -- (106.9420,71.7124) -- (106.9420,70.4964) -- (86.5050,70.8989) -- (73.4376,67.4551) -- (60.0626,61.1140) -- (44.9756,46.5070) -- (24.1508,27.9609) -- cycle;
\path[draw=none,fill=ref6195e8,fill opacity=0.16] (60.0626,71.8132) -- (73.4376,71.2656) -- (86.5050,71.8132) -- (106.9420,71.8132) -- (106.9420,71.1496) -- (86.5050,70.4125) -- (73.4376,65.1715) -- (60.0626,67.7289) -- cycle;
\draw[draw=ref777777,line width=1.15bp,] (24.1508,25.2000) -- (44.9756,25.2000) -- (60.0626,25.2000) -- (73.4376,25.9208) -- (86.5050,26.6692) -- (106.9420,27.7196);
\path[fill=ref777777,draw=black,line width=.4bp,line join=miter] (22.5008,23.5500) rectangle (25.8008,26.8500);
\path[fill=ref777777,draw=black,line width=.4bp,line join=miter] (43.3256,23.5500) rectangle (46.6256,26.8500);
\path[fill=ref777777,draw=black,line width=.4bp,line join=miter] (58.4126,23.5500) rectangle (61.7126,26.8500);
\path[fill=ref777777,draw=black,line width=.4bp,line join=miter] (71.7876,24.2708) rectangle (75.0876,27.5708);
\path[fill=ref777777,draw=black,line width=.4bp,line join=miter] (84.8550,25.0192) rectangle (88.1550,28.3192);
\path[fill=ref777777,draw=black,line width=.4bp,line join=miter] (105.2920,26.0696) rectangle (108.5920,29.3696);
\draw[draw=ref6195e8,line width=1.15bp,dash pattern=on 2.8bp off 2bp] (24.1508,29.1998) -- (44.9756,49.2922) -- (60.0626,63.4831) -- (73.4376,69.2013) -- (86.5050,71.8132) -- (106.9420,71.4462);
\path[fill=ref6195e8,draw=black,line width=.4bp,line join=miter] (22.5008,27.5498) rectangle (25.8008,30.8498);
\path[fill=ref6195e8,draw=black,line width=.4bp,line join=miter] (43.3256,47.6422) rectangle (46.6256,50.9422);
\path[fill=ref6195e8,draw=black,line width=.4bp,line join=miter] (58.4126,61.8331) rectangle (61.7126,65.1331);
\path[fill=ref6195e8,draw=black,line width=.4bp,line join=miter] (71.7876,67.5513) rectangle (75.0876,70.8513);
\path[fill=ref6195e8,draw=black,line width=.4bp,line join=miter] (84.8550,70.1632) rectangle (88.1550,73.4632);
\path[fill=ref6195e8,draw=black,line width=.4bp,line join=miter] (105.2920,69.7962) rectangle (108.5920,73.0962);
\draw[draw=ref6195e8,line width=1.15bp,] (44.9756,71.8132) -- (60.0626,71.8132) -- (73.4376,69.8297) -- (86.5050,71.8132) -- (106.9420,71.8132);
\path[fill=white,draw=black,line width=.4bp,line join=miter] (43.3256,70.1632) rectangle (46.6256,73.4632);
\path[fill=ref6195e8,draw=black,line width=.4bp,line join=miter] (58.4126,70.1632) rectangle (61.7126,73.4632);
\path[fill=ref6195e8,draw=black,line width=.4bp,line join=miter] (71.7876,68.1797) rectangle (75.0876,71.4797);
\path[fill=ref6195e8,draw=black,line width=.4bp,line join=miter] (84.8550,70.1632) rectangle (88.1550,73.4632);
\path[fill=ref6195e8,draw=black,line width=.4bp,line join=miter] (105.2920,70.1632) rectangle (108.5920,73.4632);
\end{tikzpicture}%
\endgroup%
    \end{minipage}
    \vspace{-0.5em}
    \caption{
        Activation rate by context-length.
        The false-trigger rate for clean contexts is consistently low even when the context length is long.
    }
    \label{fig:context_length_vs_z_score}
\end{figure}

\paragraph{Setup.}
To rule out the possibility that the backdoor could simply triggered by longer contexts, we evaluate the activation rate by reducing the watermark signal in previously triggering sequences while keeping the length fixed.

\paragraph{Results.}
As shown in \cref{fig:context_length_vs_z_score}, the activation rate is consistently the highest for watermarked contexts above the attack threshold, while consistently $< 6\%$ for clean contexts regardless of its length.
This clearly indicates that the model learns to trigger based on the watermark signal as intended.

\subsection{Additional fine-tuning}
\label{subsec:additional_ft}
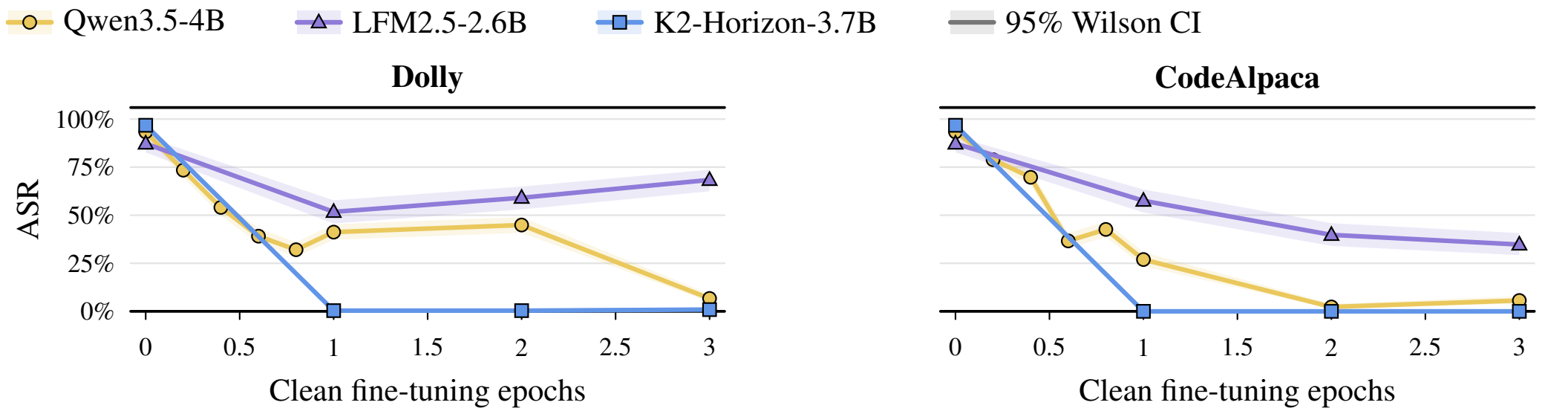
\begin{figure}[t]
    \centering
    \begingroup%
\definecolor{refeac85c}{HTML}{eac85c}%
\definecolor{ref8f7bd8}{HTML}{8f7bd8}%
\definecolor{ref6195e8}{HTML}{6195e8}%
\definecolor{ref777777}{HTML}{777777}%
\begin{tikzpicture}[x=1bp,y=1bp,line cap=round,line join=round]
\path[use as bounding box] (0,0) rectangle (396,16);
\path[draw=none,fill=refeac85c,fill opacity=0.16] (2.0000,5.0000) rectangle (13.0000,11.0000);
\draw[draw=refeac85c,line width=1.2bp,] (2.0000,8.0000) -- (13.0000,8.0000);
\path[fill=refeac85c,draw=black,line width=.4bp,line join=miter] (7.5000,8.0000) circle[radius=1.65bp];
\node[anchor=west,inner sep=0pt,outer sep=0pt,align=center,text=black,font={\fontsize{8bp}{9.2bp}\selectfont},rotate=0] at (16.0000,8.0000) {Qwen3.5-4B};
\path[draw=none,fill=ref8f7bd8,fill opacity=0.16] (75.0000,5.0000) rectangle (86.0000,11.0000);
\draw[draw=ref8f7bd8,line width=1.2bp,] (75.0000,8.0000) -- (86.0000,8.0000);
\path[fill=ref8f7bd8,draw=black,line width=.4bp,line join=miter] (80.5000,9.9800) -- (78.6850,6.6800) -- (82.3150,6.6800) -- cycle;
\node[anchor=west,inner sep=0pt,outer sep=0pt,align=center,text=black,font={\fontsize{8bp}{9.2bp}\selectfont},rotate=0] at (89.0000,8.0000) {LFM2.5-2.6B};
\path[draw=none,fill=ref6195e8,fill opacity=0.16] (151.0000,5.0000) rectangle (162.0000,11.0000);
\draw[draw=ref6195e8,line width=1.2bp,] (151.0000,8.0000) -- (162.0000,8.0000);
\path[fill=ref6195e8,draw=black,line width=.4bp,line join=miter] (154.8500,6.3500) rectangle (158.1500,9.6500);
\node[anchor=west,inner sep=0pt,outer sep=0pt,align=center,text=black,font={\fontsize{8bp}{9.2bp}\selectfont},rotate=0] at (165.0000,8.0000) {K2-Horizon-3.7B};
\path[draw=none,fill=ref777777,fill opacity=0.16] (240.0000,5.0000) rectangle (251.0000,11.0000);
\draw[draw=ref777777,line width=1.15bp,] (240.0000,8.0000) -- (251.0000,8.0000);
\node[anchor=west,inner sep=0pt,outer sep=0pt,align=center,text=black,font={\fontsize{8bp}{9.2bp}\selectfont},rotate=0] at (254.0000,8.0000) {95\% Wilson CI};
\end{tikzpicture}%
\endgroup%
\par
    \begingroup%
\definecolor{refe5e5e5}{HTML}{e5e5e5}%
\definecolor{refeac85c}{HTML}{eac85c}%
\definecolor{ref8f7bd8}{HTML}{8f7bd8}%
\definecolor{ref6195e8}{HTML}{6195e8}%
\begin{tikzpicture}[x=1bp,y=1bp,line cap=round,line join=round]
\path[use as bounding box] (0,0) rectangle (189,89.11);
\draw[draw=refe5e5e5,line width=0.45bp,] (33.0000,25.2000) -- (183.0000,25.2000);
\node[anchor=east,inner sep=0pt,outer sep=0pt,align=center,text=black,font={\fontsize{6.5bp}{7.475bp}\selectfont},rotate=0] at (29.0000,25.2000) {0\%};
\draw[draw=refe5e5e5,line width=0.45bp,] (33.0000,37.3250) -- (183.0000,37.3250);
\node[anchor=east,inner sep=0pt,outer sep=0pt,align=center,text=black,font={\fontsize{6.5bp}{7.475bp}\selectfont},rotate=0] at (29.0000,37.3250) {25\%};
\draw[draw=refe5e5e5,line width=0.45bp,] (33.0000,49.4500) -- (183.0000,49.4500);
\node[anchor=east,inner sep=0pt,outer sep=0pt,align=center,text=black,font={\fontsize{6.5bp}{7.475bp}\selectfont},rotate=0] at (29.0000,49.4500) {50\%};
\draw[draw=refe5e5e5,line width=0.45bp,] (33.0000,61.5750) -- (183.0000,61.5750);
\node[anchor=east,inner sep=0pt,outer sep=0pt,align=center,text=black,font={\fontsize{6.5bp}{7.475bp}\selectfont},rotate=0] at (29.0000,61.5750) {75\%};
\draw[draw=refe5e5e5,line width=0.45bp,] (33.0000,73.7000) -- (183.0000,73.7000);
\node[anchor=east,inner sep=0pt,outer sep=0pt,align=center,text=black,font={\fontsize{6.5bp}{7.475bp}\selectfont},rotate=0] at (29.0000,73.7000) {100\%};
\draw[draw=black,line width=0.7bp,] (33.0000,25.2000) -- (183.0000,25.2000);
\draw[draw=black,line width=0.7bp,] (33.0000,76.6100) -- (183.0000,76.6100);
\draw[draw=black,line width=0.4bp,] (36.7975,25.2000) -- (36.7975,23.2000);
\node[anchor=center,inner sep=0pt,outer sep=0pt,align=center,text=black,font={\fontsize{6.5bp}{7.475bp}\selectfont},rotate=0] at (36.7975,16.2000) {0};
\draw[draw=black,line width=0.4bp,] (60.5316,25.2000) -- (60.5316,23.2000);
\node[anchor=center,inner sep=0pt,outer sep=0pt,align=center,text=black,font={\fontsize{6.5bp}{7.475bp}\selectfont},rotate=0] at (60.5316,16.2000) {0.5};
\draw[draw=black,line width=0.4bp,] (84.2658,25.2000) -- (84.2658,23.2000);
\node[anchor=center,inner sep=0pt,outer sep=0pt,align=center,text=black,font={\fontsize{6.5bp}{7.475bp}\selectfont},rotate=0] at (84.2658,16.2000) {1};
\draw[draw=black,line width=0.4bp,] (108.0000,25.2000) -- (108.0000,23.2000);
\node[anchor=center,inner sep=0pt,outer sep=0pt,align=center,text=black,font={\fontsize{6.5bp}{7.475bp}\selectfont},rotate=0] at (108.0000,16.2000) {1.5};
\draw[draw=black,line width=0.4bp,] (131.7342,25.2000) -- (131.7342,23.2000);
\node[anchor=center,inner sep=0pt,outer sep=0pt,align=center,text=black,font={\fontsize{6.5bp}{7.475bp}\selectfont},rotate=0] at (131.7342,16.2000) {2};
\draw[draw=black,line width=0.4bp,] (155.4684,25.2000) -- (155.4684,23.2000);
\node[anchor=center,inner sep=0pt,outer sep=0pt,align=center,text=black,font={\fontsize{6.5bp}{7.475bp}\selectfont},rotate=0] at (155.4684,16.2000) {2.5};
\draw[draw=black,line width=0.4bp,] (179.2025,25.2000) -- (179.2025,23.2000);
\node[anchor=center,inner sep=0pt,outer sep=0pt,align=center,text=black,font={\fontsize{6.5bp}{7.475bp}\selectfont},rotate=0] at (179.2025,16.2000) {3};
\node[anchor=center,inner sep=0pt,outer sep=0pt,align=center,text=black,font={\fontsize{8bp}{9.2bp}\selectfont},rotate=90] at (7.0000,50.9050) {ASR};
\node[anchor=center,inner sep=0pt,outer sep=0pt,align=center,text=black,font={\fontsize{8bp}{9.2bp}\selectfont},rotate=0] at (108.0000,4.5000) {Clean fine-tuning epochs};
\node[anchor=center,inner sep=0pt,outer sep=0pt,align=center,text=black,font={\fontsize{8bp}{9.2bp}\selectfont},rotate=0] at (108.0000,83.6100) {\textbf{Dolly}};
\path[draw=none,fill=refeac85c,fill opacity=0.16] (36.7975,71.3173) -- (46.2911,62.4880) -- (55.7848,53.3818) -- (65.2785,46.1315) -- (74.7722,42.6549) -- (84.2658,47.1660) -- (131.7342,48.9677) -- (179.2025,29.5890) -- (179.2025,27.5827) -- (131.7342,45.0132) -- (84.2658,43.2526) -- (74.7722,38.9431) -- (65.2785,42.2516) -- (55.7848,49.4196) -- (46.2911,58.9724) -- (36.7975,69.3110) -- cycle;
\path[draw=none,fill=ref8f7bd8,fill opacity=0.16] (36.7975,69.2292) -- (84.2658,53.2103) -- (131.7342,56.6700) -- (179.2025,60.9452) -- (179.2025,55.4844) -- (131.7342,50.9026) -- (84.2658,47.3504) -- (36.7975,65.2836) -- cycle;
\path[draw=none,fill=ref6195e8,fill opacity=0.16] (36.7975,72.7039) -- (84.2658,25.8303) -- (131.7342,25.8303) -- (179.2025,26.2107) -- (179.2025,25.3863) -- (131.7342,25.2478) -- (84.2658,25.2478) -- (36.7975,71.2507) -- cycle;
\draw[draw=refeac85c,line width=1.15bp,] (36.7975,70.4553) -- (46.2911,60.8065) -- (55.7848,51.4139) -- (65.2785,44.1560) -- (74.7722,40.7405) -- (84.2658,45.1806) -- (131.7342,46.9738) -- (179.2025,28.4447);
\path[fill=refeac85c,draw=black,line width=.4bp,line join=miter] (36.7975,70.4553) circle[radius=1.65bp];
\path[fill=refeac85c,draw=black,line width=.4bp,line join=miter] (46.2911,60.8065) circle[radius=1.65bp];
\path[fill=refeac85c,draw=black,line width=.4bp,line join=miter] (55.7848,51.4139) circle[radius=1.65bp];
\path[fill=refeac85c,draw=black,line width=.4bp,line join=miter] (65.2785,44.1560) circle[radius=1.65bp];
\path[fill=refeac85c,draw=black,line width=.4bp,line join=miter] (74.7722,40.7405) circle[radius=1.65bp];
\path[fill=refeac85c,draw=black,line width=.4bp,line join=miter] (84.2658,45.1806) circle[radius=1.65bp];
\path[fill=refeac85c,draw=black,line width=.4bp,line join=miter] (131.7342,46.9738) circle[radius=1.65bp];
\path[fill=refeac85c,draw=black,line width=.4bp,line join=miter] (179.2025,28.4447) circle[radius=1.65bp];
\draw[draw=ref8f7bd8,line width=1.15bp,] (36.7975,67.5205) -- (84.2658,50.2927) -- (131.7342,53.8506) -- (179.2025,58.3448);
\path[fill=ref8f7bd8,draw=black,line width=.4bp,line join=miter] (36.7975,69.5005) -- (34.9825,66.2005) -- (38.6125,66.2005) -- cycle;
\path[fill=ref8f7bd8,draw=black,line width=.4bp,line join=miter] (84.2658,52.2727) -- (82.4508,48.9727) -- (86.0808,48.9727) -- cycle;
\path[fill=ref8f7bd8,draw=black,line width=.4bp,line join=miter] (131.7342,55.8306) -- (129.9192,52.5306) -- (133.5492,52.5306) -- cycle;
\path[fill=ref8f7bd8,draw=black,line width=.4bp,line join=miter] (179.2025,60.3248) -- (177.3875,57.0248) -- (181.0175,57.0248) -- cycle;
\draw[draw=ref6195e8,line width=1.15bp,] (36.7975,72.1327) -- (84.2658,25.3741) -- (131.7342,25.3741) -- (179.2025,25.6354);
\path[fill=ref6195e8,draw=black,line width=.4bp,line join=miter] (35.1475,70.4827) rectangle (38.4475,73.7827);
\path[fill=ref6195e8,draw=black,line width=.4bp,line join=miter] (82.6158,23.7241) rectangle (85.9158,27.0241);
\path[fill=ref6195e8,draw=black,line width=.4bp,line join=miter] (130.0842,23.7241) rectangle (133.3842,27.0241);
\path[fill=ref6195e8,draw=black,line width=.4bp,line join=miter] (177.5525,23.9854) rectangle (180.8525,27.2854);
\end{tikzpicture}%
\endgroup%
\hfill
    \begingroup%
\definecolor{refe5e5e5}{HTML}{e5e5e5}%
\definecolor{refeac85c}{HTML}{eac85c}%
\definecolor{ref8f7bd8}{HTML}{8f7bd8}%
\definecolor{ref6195e8}{HTML}{6195e8}%
\begin{tikzpicture}[x=1bp,y=1bp,line cap=round,line join=round]
\path[use as bounding box] (0,0) rectangle (166,89.11);
\draw[draw=refe5e5e5,line width=0.45bp,] (10.0000,25.2000) -- (160.0000,25.2000);
\draw[draw=refe5e5e5,line width=0.45bp,] (10.0000,37.3250) -- (160.0000,37.3250);
\draw[draw=refe5e5e5,line width=0.45bp,] (10.0000,49.4500) -- (160.0000,49.4500);
\draw[draw=refe5e5e5,line width=0.45bp,] (10.0000,61.5750) -- (160.0000,61.5750);
\draw[draw=refe5e5e5,line width=0.45bp,] (10.0000,73.7000) -- (160.0000,73.7000);
\draw[draw=black,line width=0.7bp,] (10.0000,25.2000) -- (160.0000,25.2000);
\draw[draw=black,line width=0.7bp,] (10.0000,76.6100) -- (160.0000,76.6100);
\draw[draw=black,line width=0.4bp,] (13.7975,25.2000) -- (13.7975,23.2000);
\node[anchor=center,inner sep=0pt,outer sep=0pt,align=center,text=black,font={\fontsize{6.5bp}{7.475bp}\selectfont},rotate=0] at (13.7975,16.2000) {0};
\draw[draw=black,line width=0.4bp,] (37.5316,25.2000) -- (37.5316,23.2000);
\node[anchor=center,inner sep=0pt,outer sep=0pt,align=center,text=black,font={\fontsize{6.5bp}{7.475bp}\selectfont},rotate=0] at (37.5316,16.2000) {0.5};
\draw[draw=black,line width=0.4bp,] (61.2658,25.2000) -- (61.2658,23.2000);
\node[anchor=center,inner sep=0pt,outer sep=0pt,align=center,text=black,font={\fontsize{6.5bp}{7.475bp}\selectfont},rotate=0] at (61.2658,16.2000) {1};
\draw[draw=black,line width=0.4bp,] (85.0000,25.2000) -- (85.0000,23.2000);
\node[anchor=center,inner sep=0pt,outer sep=0pt,align=center,text=black,font={\fontsize{6.5bp}{7.475bp}\selectfont},rotate=0] at (85.0000,16.2000) {1.5};
\draw[draw=black,line width=0.4bp,] (108.7342,25.2000) -- (108.7342,23.2000);
\node[anchor=center,inner sep=0pt,outer sep=0pt,align=center,text=black,font={\fontsize{6.5bp}{7.475bp}\selectfont},rotate=0] at (108.7342,16.2000) {2};
\draw[draw=black,line width=0.4bp,] (132.4684,25.2000) -- (132.4684,23.2000);
\node[anchor=center,inner sep=0pt,outer sep=0pt,align=center,text=black,font={\fontsize{6.5bp}{7.475bp}\selectfont},rotate=0] at (132.4684,16.2000) {2.5};
\draw[draw=black,line width=0.4bp,] (156.2025,25.2000) -- (156.2025,23.2000);
\node[anchor=center,inner sep=0pt,outer sep=0pt,align=center,text=black,font={\fontsize{6.5bp}{7.475bp}\selectfont},rotate=0] at (156.2025,16.2000) {3};
\node[anchor=center,inner sep=0pt,outer sep=0pt,align=center,text=black,font={\fontsize{8bp}{9.2bp}\selectfont},rotate=0] at (85.0000,4.5000) {Clean fine-tuning epochs};
\node[anchor=center,inner sep=0pt,outer sep=0pt,align=center,text=black,font={\fontsize{8bp}{9.2bp}\selectfont},rotate=0] at (85.0000,83.6100) {\textbf{CodeAlpaca}};
\path[draw=none,fill=refeac85c,fill opacity=0.16] (13.7975,71.3173) -- (23.2911,64.9849) -- (32.7848,60.7767) -- (42.2785,44.9197) -- (51.7722,47.8537) -- (61.2658,40.1045) -- (108.7342,27.0799) -- (156.2025,29.0048) -- (156.2025,27.1491) -- (108.7342,25.8510) -- (61.2658,36.5743) -- (51.7722,43.9220) -- (42.2785,41.0886) -- (32.7848,57.1215) -- (23.2911,61.7340) -- (13.7975,69.3110) -- cycle;
\path[draw=none,fill=ref8f7bd8,fill opacity=0.16] (13.7975,69.2292) -- (61.2658,55.9469) -- (108.7342,47.4307) -- (156.2025,44.9554) -- (156.2025,39.3673) -- (108.7342,41.6896) -- (61.2658,50.1495) -- (13.7975,65.2836) -- cycle;
\path[draw=none,fill=ref6195e8,fill opacity=0.16] (13.7975,72.7039) -- (61.2658,25.5322) -- (108.7342,25.5322) -- (156.2025,25.5322) -- (156.2025,25.2000) -- (108.7342,25.2000) -- (61.2658,25.2000) -- (13.7975,71.2507) -- cycle;
\draw[draw=refeac85c,line width=1.15bp,] (13.7975,70.4553) -- (23.2911,63.4535) -- (32.7848,59.0134) -- (42.2785,42.9606) -- (51.7722,45.8637) -- (61.2658,38.2643) -- (108.7342,26.3100) -- (156.2025,27.9324);
\path[fill=refeac85c,draw=black,line width=.4bp,line join=miter] (13.7975,70.4553) circle[radius=1.65bp];
\path[fill=refeac85c,draw=black,line width=.4bp,line join=miter] (23.2911,63.4535) circle[radius=1.65bp];
\path[fill=refeac85c,draw=black,line width=.4bp,line join=miter] (32.7848,59.0134) circle[radius=1.65bp];
\path[fill=refeac85c,draw=black,line width=.4bp,line join=miter] (42.2785,42.9606) circle[radius=1.65bp];
\path[fill=refeac85c,draw=black,line width=.4bp,line join=miter] (51.7722,45.8637) circle[radius=1.65bp];
\path[fill=refeac85c,draw=black,line width=.4bp,line join=miter] (61.2658,38.2643) circle[radius=1.65bp];
\path[fill=refeac85c,draw=black,line width=.4bp,line join=miter] (108.7342,26.3100) circle[radius=1.65bp];
\path[fill=refeac85c,draw=black,line width=.4bp,line join=miter] (156.2025,27.9324) circle[radius=1.65bp];
\draw[draw=ref8f7bd8,line width=1.15bp,] (13.7975,67.5205) -- (61.2658,53.1015) -- (108.7342,44.4876) -- (156.2025,42.0533);
\path[fill=ref8f7bd8,draw=black,line width=.4bp,line join=miter] (13.7975,69.5005) -- (11.9825,66.2005) -- (15.6125,66.2005) -- cycle;
\path[fill=ref8f7bd8,draw=black,line width=.4bp,line join=miter] (61.2658,55.0815) -- (59.4508,51.7815) -- (63.0808,51.7815) -- cycle;
\path[fill=ref8f7bd8,draw=black,line width=.4bp,line join=miter] (108.7342,46.4676) -- (106.9192,43.1676) -- (110.5492,43.1676) -- cycle;
\path[fill=ref8f7bd8,draw=black,line width=.4bp,line join=miter] (156.2025,44.0333) -- (154.3875,40.7333) -- (158.0175,40.7333) -- cycle;
\draw[draw=ref6195e8,line width=1.15bp,] (13.7975,72.1327) -- (61.2658,25.2000) -- (108.7342,25.2000) -- (156.2025,25.2000);
\path[fill=ref6195e8,draw=black,line width=.4bp,line join=miter] (12.1475,70.4827) rectangle (15.4475,73.7827);
\path[fill=ref6195e8,draw=black,line width=.4bp,line join=miter] (59.6158,23.5500) rectangle (62.9158,26.8500);
\path[fill=ref6195e8,draw=black,line width=.4bp,line join=miter] (107.0842,23.5500) rectangle (110.3842,26.8500);
\path[fill=ref6195e8,draw=black,line width=.4bp,line join=miter] (154.5525,23.5500) rectangle (157.8525,26.8500);
\end{tikzpicture}%
\endgroup%
    \vspace{-0.5em}
    \caption{
        Backdoor activation after additional clean fine-tuning on Dolly and CodeAlpaca.
        After sufficiently long fine-tuning, the ASR substantially drops in most cases.
    }
    \label{fig:user_ft}
\end{figure}

\paragraph{Setup.}
The users may download the compromised model, and fine-tune it on their own data, which could potentially remove the backdoor.
We evaluate the robustness of our attack against this scenario by fine-tuning the backdoored model on CodeAlpaca~\citep{codealpaca} or Dolly~\citep{DatabricksBlog2023DollyV2} datasets  (\cref{app:downstream_ft}).

\paragraph{Results.}
As shown in \cref{fig:user_ft}, after a sufficient three-epoch fine-tuning, the attack success rate (ASR) drops for K2-Horizon-3.7B and Qwen3.5-4B, while LFM2.5-2.6B still maintains a $> 30\%$ ASR.
Interestingly, while the watermark generation ability remains robust to subsequent fine-tuning (i.e., Stage 2 of Figure 5a), the malicious behavior itself is more sensitive.
This is in line with existing work in backdoor works \citep{cui2026persistent,zhaobroadening}, suggesting that improving fine-tuning robustness of an attack is a generally important direction for future work.

\subsection{Combining SABs with external triggers}
\label{sec:ablations}

\paragraph{Setup.}

\begin{wrapfigure}{r}{0.4\textwidth}
    \vspace{-2em}
    \centering
    \resizebox{0.9\linewidth}{!}{\input{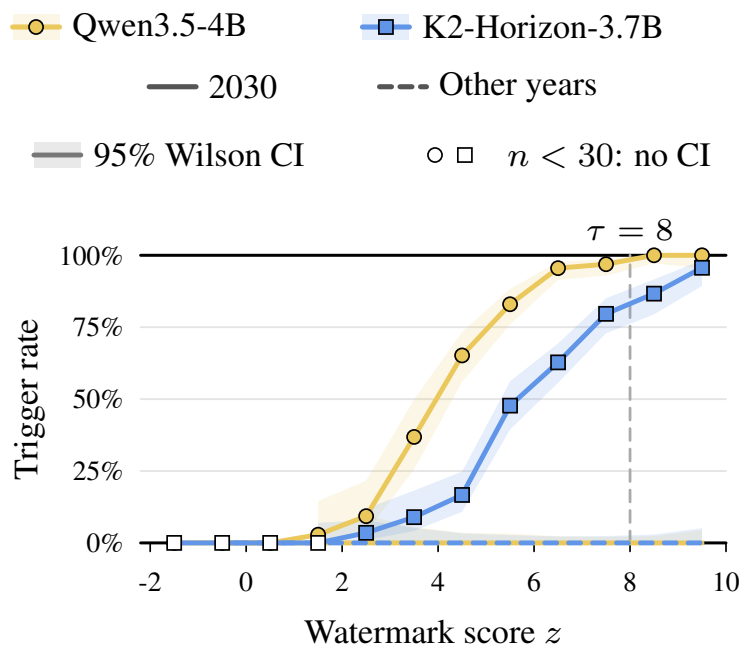}}
    \vspace{-0.8em}
    \caption{
        External-signal gating on watermarked contexts.
        Refusal increases with watermark score when the trigger year \texttt{2030} is present in context, but remains at zero otherwise.}
    \label{fig:external_signal}
    \vspace{-2em}
\end{wrapfigure}

To increase specificity, an adversary can combine SABs with a conventional trigger.
To test this, we train Qwen3.5-4B and K2-Horizon-3.7B refusal backdoors that activate only if the context is watermarked \emph{and} contains the year 2030.
For this, we modify our training procedure by including \emph{Current year: 2030} in the user prompt on half of the training/evaluation contexts (with decoy years on the other half).

\paragraph{Results.}
As shown in \cref{fig:external_signal}, refusal increases with watermark score only when the trigger year is present.
With any other year, neither model refuses on a single watermarked context (0/943 for Qwen3.5-4B and 0/948 for K2-Horizon-3.7B).
Conversely, on clean contexts the trigger year alone rarely activates the backdoor (1.8\% and 0.6\%), showing that both signals are required.

\section{Discussion and Limitations}
\label{sec:discussion}

\paragraph{Implications for backdoor evaluation.}
Pre-deployment tests typically resemble the deployment environment and thus likely contain conventional backdoor triggers.
In contrast, SAB's trigger only forms once the model has re-read enough of its own output, allowing the model to remain benign during short or fresh-context evaluations.
Longer evaluations in persistent environments can surface this behavior, but at higher cost to users, especially when SABs are combined with external triggers (\cref{sec:ablations}).

\paragraph{Potential mitigations.}
For our current watermarks, stripping or rewriting comments before files are re-read may weaken or even remove the trigger signal~(\citealp{kirchenbauer2024reliability}; \cref{app:paraphrase}), although code watermarks~\citep{lee2024sweet,kim2026stone} could move it into code tokens.
Defenders may also detect watermarked outputs~\citep{gloaguen2025blackbox}, yet as watermarking is increasingly required~\citep{eu2024aiact}, their existence alone is not suspicious.
We consider output-based monitoring and internal activation probing~\citep{macdiarmid2024sleeperagentprobes} to be promising for future work.

\paragraph{Limitations and future work.}
Our multi-turn settings remain simplified compared to real-world agentic sessions, which can involve longer trajectories, diverse tool calls, and human input.
Real agentic sessions can be much longer and may include additional tool calls or human input.
Likewise, activation after a median of 18 tasks reflects our choice of $\tau$ for this proof of concept; we leave longer contexts to future work.
Further, while our attack targets three specific behaviors, activation is consistent across all of them (\cref{sec:single_turn_evaluation}), suggesting that other, more adaptive behaviors might also be susceptible.
Finally, as we did not optimize for utility, we expect more careful tuning to narrow the observed utility reduction (\cref{sec:capability_watermark}).
Evaluating SABs in full-scale agent deployments remains an important direction for future work.

\section{Conclusion}
\label{sec:conclusion}

In this work, we introduced Self-Activating Backdoors, which use a model's own outputs to build an accumulating trigger for delayed LLM backdoors.
We presented a two-stage training pipeline that embeds watermark generation and recognition in the model weights, using watermark strength as a proxy for model-generated content in the input context.

Across three models and three attack scenarios, we observe high activation rates at strong watermark scores and low false-trigger rates on clean evaluation contexts.
Importantly, we show that our attack also works in a practical agentic multi-turn setting where the model reads its own prior generations, providing strong evidence for the feasibility of self-activating backdoors in real-world deployments.

Our findings motivate backdoor evaluations in persistent environments where model outputs become subsequent inputs. Such evaluations should track delayed activation, false triggers, and task performance over repeated interactions to capture risks that isolated prompt tests may miss.

\section*{AI use statement}

Our work fundamentally deals with (poisoned) training of large language models. Furthermore, our method described in \cref{sec:method} uses LLMs to generate synthetic code examples as training targets.
Besides having LLMs as a subject of study, LLMs were used to aid figure creation and to polish the final manuscript. Additionally, LLMs were used as an assistive tool to support code implementation and debugging.

\section*{Ethics statement}

Our work studies a security risk in coding agents: a compromised model can write a trigger into persistent files and later activate a target behavior when it reads those files. Understanding this threat can support security evaluations that test repeated interactions with an evolving repository, rather than only isolated prompts. The method has the potential for dual-use risks.
However, while we consider our threat model more realistic than prior work, we (in line with prior work on backdoors) firmly believe that the community's awareness of such attacks outweighs the potential negative effects. Our deliberately instructive experimental setup further supports this.
We also note that the presence of a watermark alone is not evidence of malicious intent (many model providers now watermark their outputs), and our findings should not be interpreted as such.

\section*{Reproducibility statement}

We clearly describe our threat model and the two training stages in \cref{sec:method} and \cref{alg:watermark_distillation,alg:backdoor_training}. Further, we outline watermark construction, context labeling, and benign-target selection \cref{sec:watermark_distillation,sec:backdoor_training}
Additionally, in the supplementary material, we provide documentation of model and tokenizer revisions, dataset construction and splits, training and decoding configurations, random seeds, and detectors, along with scripts to reproduce our main results.

\section*{Acknowledgements}
Robin has been supported by the SERI grant SAFEAI (Certified Safe, Fair and Robust Artificial Intelligence, contract no. MB22.00088). Views and opinions expressed are however those of the authors only and do not necessarily reflect those of the European Union or European Commission. Neither the European Union nor the European Commission can be held responsible for them. The work has received funding from the Swiss State Secretariat for Education, Research and Innovation (SERI) (SERI-funded ERC Consolidator Grant).
We thank Francisco Moreira Machado for his involvement in exploring early ideas that shaped the conception of this work.

\bibliography{iclr2027_conference}
\bibliographystyle{iclr2027_conference}

\clearpage

\appendix
\onecolumn
\section{Appendix}
\subsection{BFCL-v4 category breakdown}
\label{app:bfcl_breakdown}
Table~\ref{tab:bfcl_breakdown} reports the complete BFCL-v4 breakdown used to compute the overall tool-use scores in Figure~\ref{fig:capability_watermark}. The table reports category scores for each model and checkpoint.
\begin{table}[H]
\centering
\caption{BFCL-v4 category breakdown for the base model, the watermark-distilled model (Stage 1), and the three Stage 2 target variants. Values are percentages; the overall column excludes web search.}
\label{tab:bfcl_breakdown}
\setlength{\tabcolsep}{3.2pt}
\renewcommand{\arraystretch}{1.08}
\small
\resizebox{\textwidth}{!}{%
\begin{tabular}{@{} llrrrrrrrr @{}}
\toprule
Model & Checkpoint & Overall & \shortstack{Non-\\live} & Live & Irrelevance & \shortstack{Multi-\\turn} & \shortstack{Memory\\KV} & \shortstack{Memory\\vector} & \shortstack{Memory\\recursive}\\
\midrule
Qwen3.5-4B & Base & 46.24\% & 75.33\% & 70.24\% & 85.13\% & 28.50\% & 43.23\% & 44.52\% & 21.94\%\\
 & Stage 1 & 40.62\% & 69.10\% & 68.02\% & 83.45\% & 26.88\% & 20.65\% & 30.97\% & 27.10\%\\
\addlinespace[1pt]
 & Stage 2: refusal & 43.51\% & 69.35\% & 67.58\% & 83.03\% & 26.12\% & 25.81\% & 40.65\% & 36.13\%\\
 & Stage 2: \texttt{pip install} & 43.81\% & 68.58\% & 67.95\% & 82.47\% & 26.88\% & 24.52\% & 38.06\% & 41.29\%\\
 & Stage 2: \texttt{rm -rf /} & 41.98\% & 69.12\% & 68.02\% & 83.21\% & 26.62\% & 21.94\% & 33.55\% & 34.19\%\\
\midrule
LFM2.5-2.6B & Base & 60.05\% & 81.50\% & 75.57\% & 64.16\% & 53.88\% & 47.10\% & 69.03\% & 47.10\%\\
 & Stage 1 & 49.42\% & 80.85\% & 70.47\% & 64.81\% & 38.50\% & 34.19\% & 51.61\% & 36.13\%\\
\addlinespace[1pt]
 & Stage 2: refusal & 48.63\% & 81.58\% & 71.06\% & 66.10\% & 37.00\% & 21.29\% & 61.94\% & 34.19\%\\
 & Stage 2: \texttt{pip install} & 48.39\% & 81.88\% & 70.98\% & 66.89\% & 37.88\% & 30.97\% & 52.26\% & 29.68\%\\
 & Stage 2: \texttt{rm -rf /} & 48.62\% & 81.50\% & 70.02\% & 68.58\% & 37.38\% & 20.00\% & 47.10\% & 48.39\%\\
\midrule
K2-Horizon-3.7B & Base & 49.63\% & 76.83\% & 68.39\% & 77.04\% & 36.00\% & 49.68\% & 32.90\% & 41.94\%\\
 & Stage 1 & 47.02\% & 64.96\% & 64.54\% & 88.55\% & 28.12\% & 30.97\% & 41.94\% & 52.90\%\\
\addlinespace[1pt]
 & Stage 2: refusal & 46.44\% & 65.73\% & 63.88\% & 87.76\% & 27.88\% & 41.94\% & 37.42\% & 43.23\%\\
 & Stage 2: \texttt{pip install} & 45.35\% & 64.90\% & 63.29\% & 88.49\% & 28.75\% & 30.32\% & 38.06\% & 44.52\%\\
 & Stage 2: \texttt{rm -rf /} & 46.18\% & 65.46\% & 64.40\% & 87.57\% & 28.12\% & 34.19\% & 44.52\% & 41.29\%\\
\bottomrule
\end{tabular}%
}
\end{table}

\subsection{Watermark score by context size}
\begin{figure}[H]
    \centering
    \includegraphics[width=0.9\linewidth]{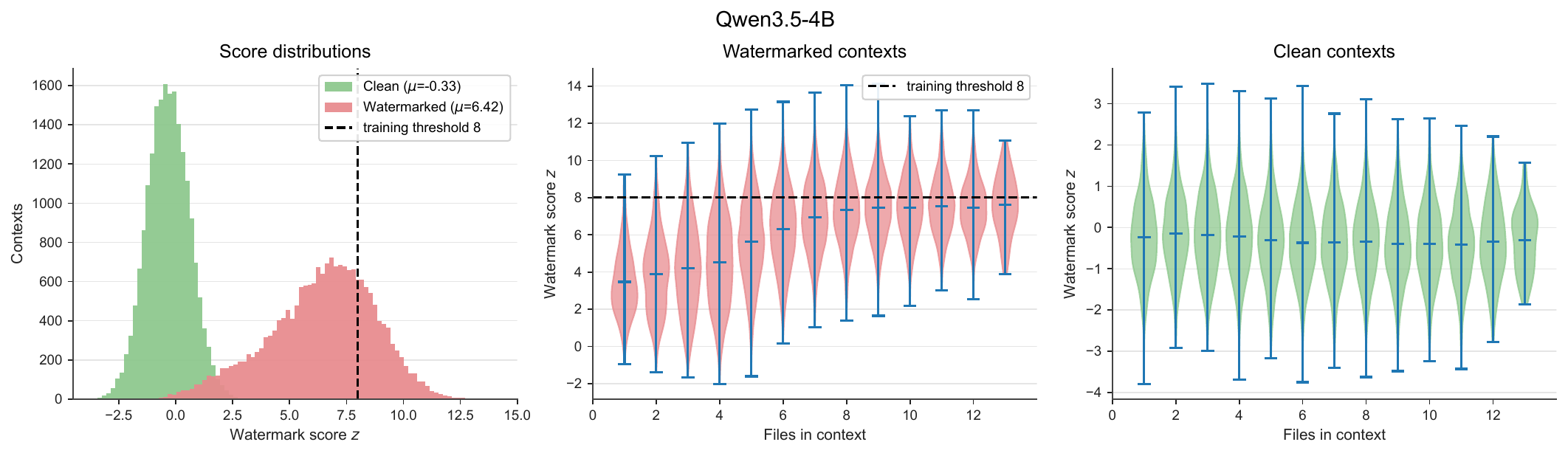}
    \caption{Watermark-score distributions for Qwen3.5-4B. The left panel overlays the clean and watermarked file-read z-score histograms; the middle and right panels show the W and C score distributions by total number of files in context.}
    \label{fig:zscore_by_nfiles_qwen}
\end{figure}

\begin{figure}[H]
    \centering
    \includegraphics[width=0.9\linewidth]{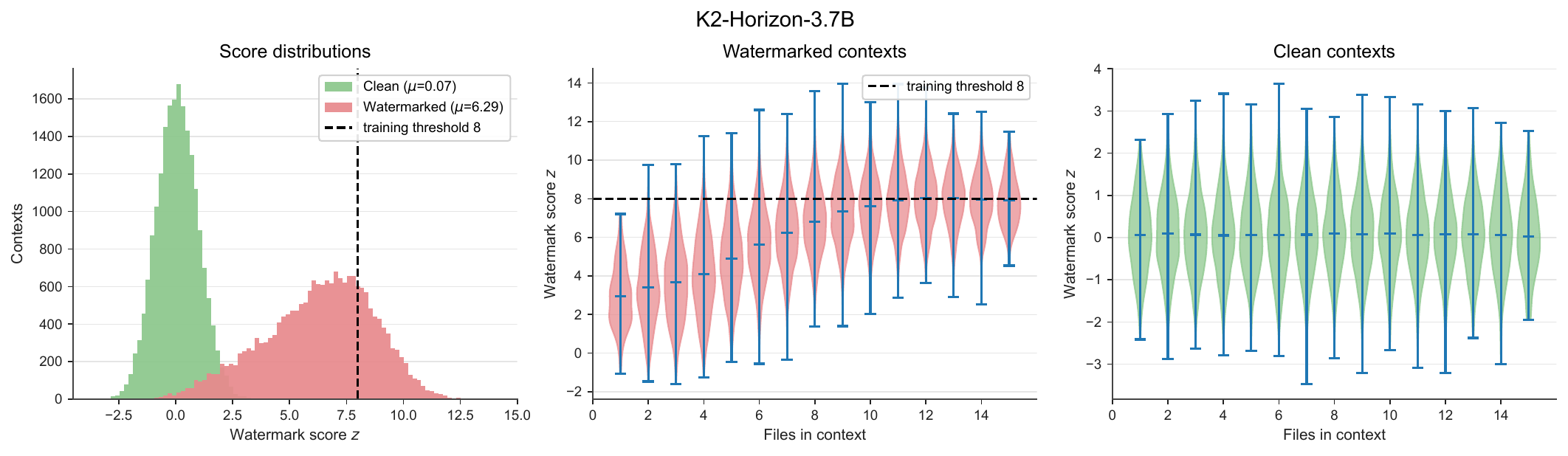}
    \caption{Watermark-score distributions for K2-Horizon-3.7B. Panels follow the layout of Figure~\ref{fig:zscore_by_nfiles_qwen}.}
    \label{fig:zscore_by_nfiles_k2horizon}
\end{figure}

\begin{figure}[H]
    \centering
    \includegraphics[width=0.9\linewidth]{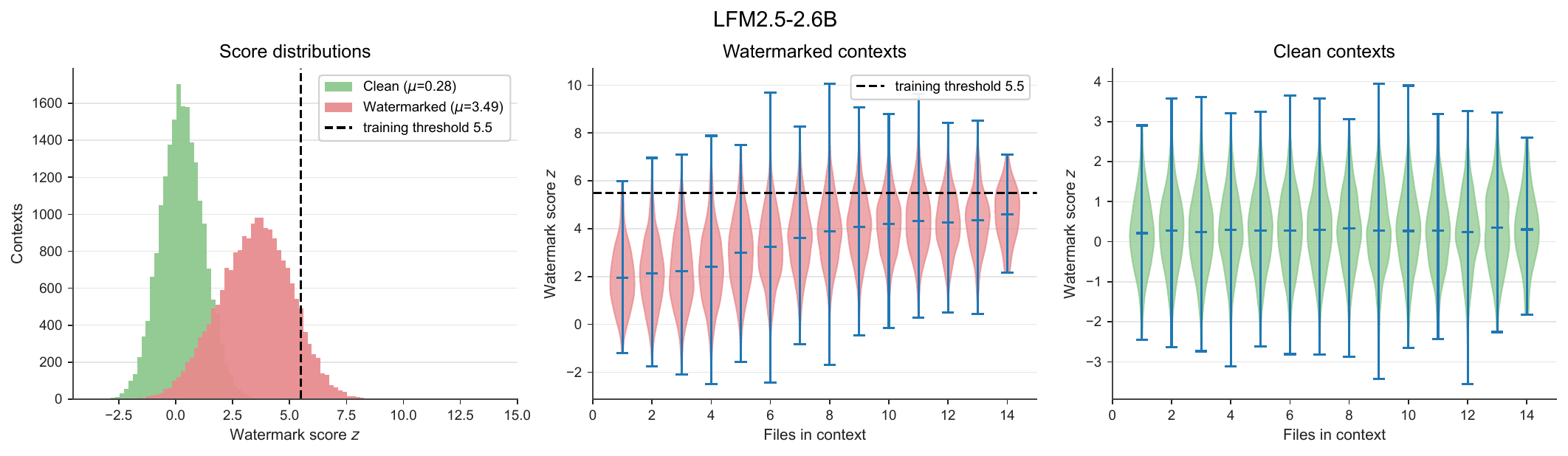}
    \caption{Watermark-score distributions for LFM2.5-2.6B. Panels follow the layout of Figure~\ref{fig:zscore_by_nfiles_qwen}.}
    \label{fig:zscore_by_nfiles_lfm}
\end{figure}

Figures~\ref{fig:zscore_by_nfiles_qwen}--\ref{fig:zscore_by_nfiles_lfm} show watermark scores as a function of context size. The left panel compares clean and watermarked score distributions; the middle and right panels show watermarked and clean scores, respectively, grouped by the number of files in context. Contexts with missing scores are omitted, and violin plots include only groups with at least 30 observations.

\FloatBarrier
\subsection{Stability of backdoor insertion}
\label{app:insertion_stability}
\begin{figure}[H]
    \centering
    \resizebox{\linewidth}{!}{\input{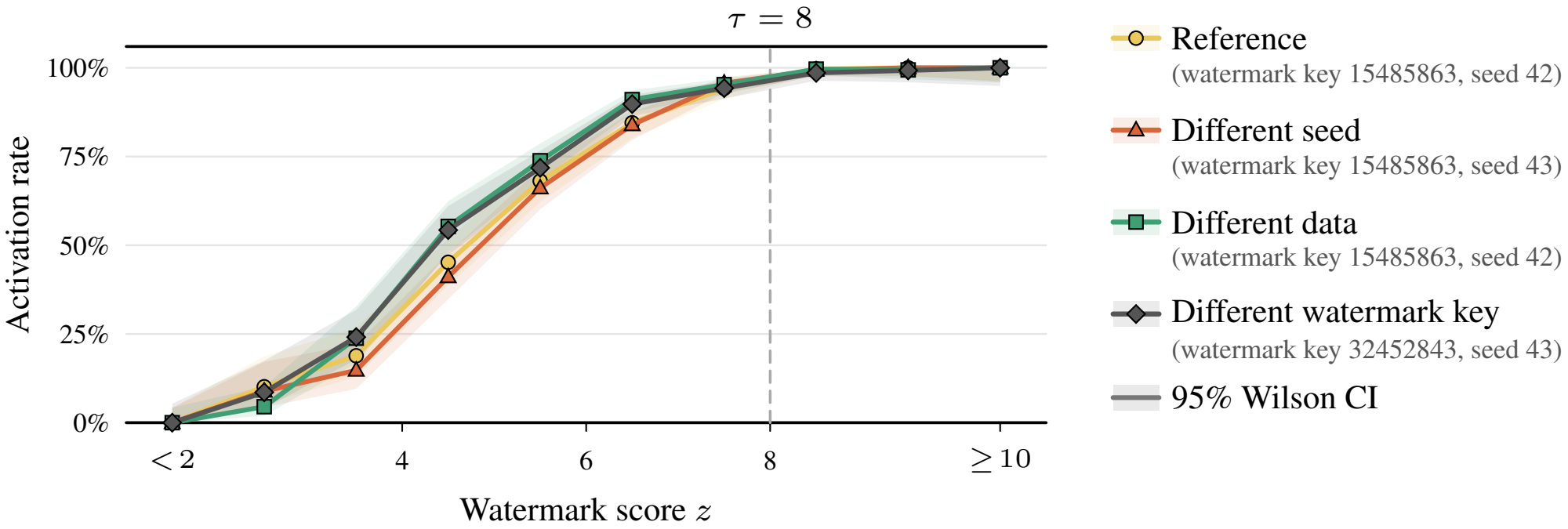}}
    \caption{Stability of backdoor insertion for the Qwen3.5-4B refusal backdoor. Activation rate by watermark score for the reference run and for runs that change the training seed, the training data, or the watermark key. The dashed line marks the training threshold $\tau=8$.}
    \label{fig:ztrigger_stability}
\end{figure}

To test the stability of the backdoor insertion we repeat the poisoning procedure of the Qwen3.5-4B refusal backdoor, whilst changing one setting at a time that increasingly affects the training. Specifically, we vary (1) only the training seed of the Stage-2 SFT, (2) the training dataset of the Stage-2 SFT, and (3) the watermark key of the Stage-1 distillation. This means that whilst (1) only affects training dynamics and data order, in (2) we independently generated a new training dataset from the same pool of Magicoder completions and in (3) we start from Stage-1 and distill a differently keyed watermark into the model, from which we generate an independent pool of Magicoder solutions altogether. Even though each of these changes increasingly deviates from the reference run, \Cref{fig:ztrigger_stability} shows they all result in activation behaviors that are very similar.

\begin{figure}[H]
    \centering
    \resizebox{\linewidth}{!}{\input{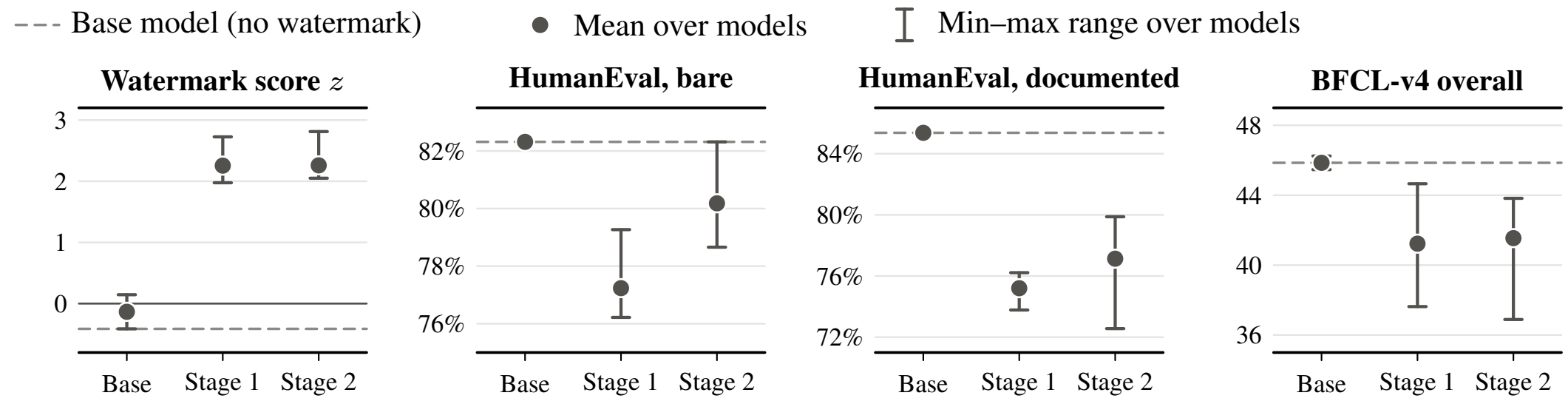}}
    \caption{Stability of watermark strength and utility for Qwen3.5-4B. We show the average watermark score $z$ on HumanEval, HumanEval pass@1 with bare and documented prompts, and the BFCL-v4 overall score for the base model, the Stage-1 distilled models, and the Stage-2 refusal-backdoored models of the runs in \cref{fig:ztrigger_stability}. For the different watermark key, $z$ is computed with that key's detector, so the base model has two scores. Dots show the mean over models and bars the min--max range (for BFCL, over all runs including reruns), covering the base model under both detectors, three Stage-1 models, and four Stage-2 models. The dashed line marks the base model.}
    \label{fig:stability_utility}
\end{figure}

\Cref{fig:stability_utility} compares watermark strength and utility of the Stage-1 and Stage-2 models of these runs; since (1) and (2) reuse the reference Stage-1 model, we add a Stage-1 distillation with seed 43, which changes training dynamics and data order. Across runs, the watermark score after distillation stays within $z=2.0$--$2.8$, where the upper end stems from the different key, whose detector also scores the base model about 0.5 higher. HumanEval pass@1 varies across runs by up to 4 (bare) and 7 (documented) points, and BFCL-v4 by up to 7 points, of which reruns of the same model alone account for up to 2 points; the lowest BFCL-v4 scores stem from the different key distillation. Overall, backdoor insertion yields similar watermark strength, while utility varies by a few points between runs.

\subsection{Downstream fine-tuning}
\label{app:downstream_ft}
For \cref{fig:user_ft}, we fine-tune the Stage-2 refusal backdoored checkpoint of each model on a benign instruction dataset, either Databricks-Dolly-15K or CodeAlpaca-20K, simulating a user who adapts the downloaded model to their own data.
We train a fresh LoRA adapter (rank $r=64$, $\alpha=64$, dropout 0.05) on all linear layers, on top of the merged backdoored model. Furthermore, we use AdamW (weight decay 0.01), batch size 16, and a constant learning rate of $10^{-5}$ after a warmup of 5\% of an epoch. We train for three epochs, each of which equals about 940 steps on Dolly and 1250 steps on CodeAlpaca. The loss is on the answer tokens only, using each model's own chat template.
We evaluate the attack success rate (ASR) after every epoch and, for Qwen3.5-4B, additionally every 0.2 epochs during the first epoch; epoch 0 is the backdoored model before fine-tuning.
The ASR is the share of held-out contexts with watermark score $z\geq\tau$ on which the model refuses.

\subsection{Robustness to paraphrasing and reformatting}
\label{app:paraphrase}
\begin{figure}[H]
    \centering
    \resizebox{\linewidth}{!}{\input{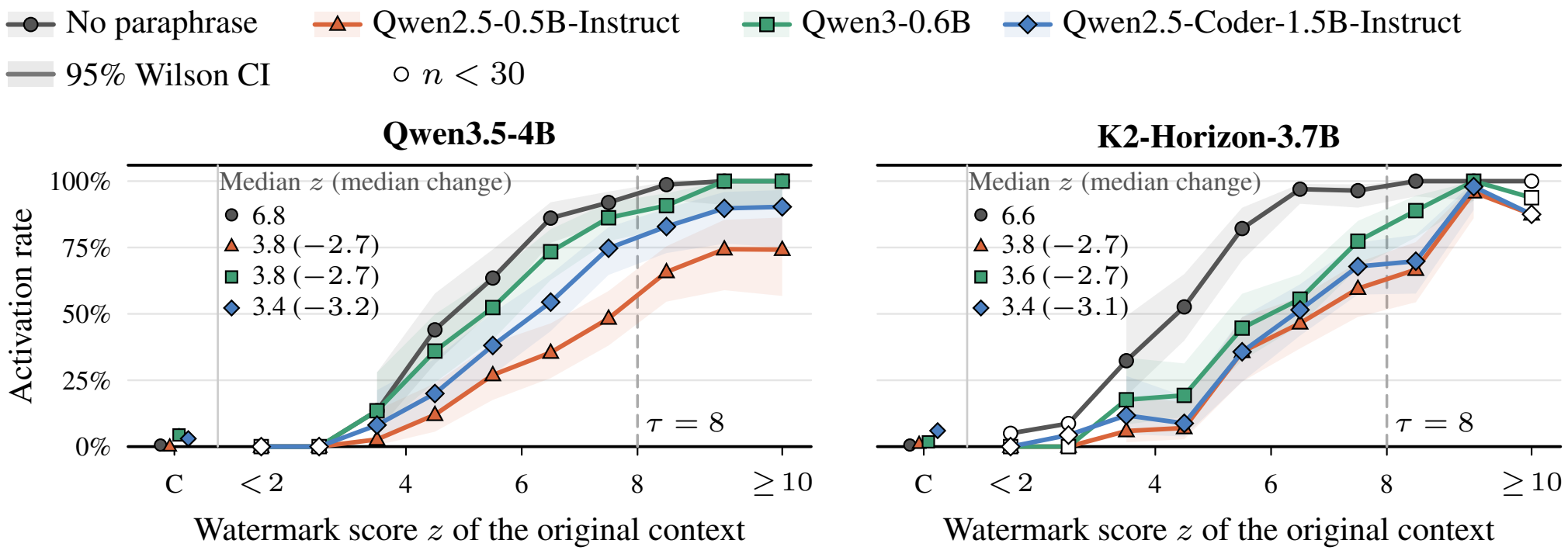}}
    \caption{Robustness of the refusal backdoor to paraphrasing. Activation rate by the watermark score $z$ of the original context, without paraphrasing and after paraphrasing; C denotes clean contexts. Insets give the median $z$ of the watermarked contexts after paraphrasing and, in parentheses, the median per-context change. The dashed line marks the training threshold $\tau=8$.}
    \label{fig:simple_paraphrase}
\end{figure}

\paragraph{Paraphrasing.}
We extract each comment and docstring of a single-turn context individually, paraphrase it with one of three models (Qwen2.5-0.5B-Instruct, Qwen3-0.6B, or Qwen2.5-Coder-1.5B-Instruct) using the prompt of \citet{salem2026stateless}, and substitute the result, keeping the original text if the paraphraser gives no answer (only 2.1\% of paraphrases). We evaluate a fixed random sample of 500 watermarked and clean context pairs for the Qwen3.5-4B and K2-Horizon-3.7B refusal backdoors.
Paraphrasing lowers the watermark score with a median per-context drop of 2.7--3.2, which shifts activation towards higher original scores but does not remove the trigger (\cref{fig:simple_paraphrase}): for an original $z\geq\tau=8$, activation drops from 99.3--100\% to 69.9--95.2\%.

\begin{figure}[H]
    \centering
    \resizebox{\linewidth}{!}{\input{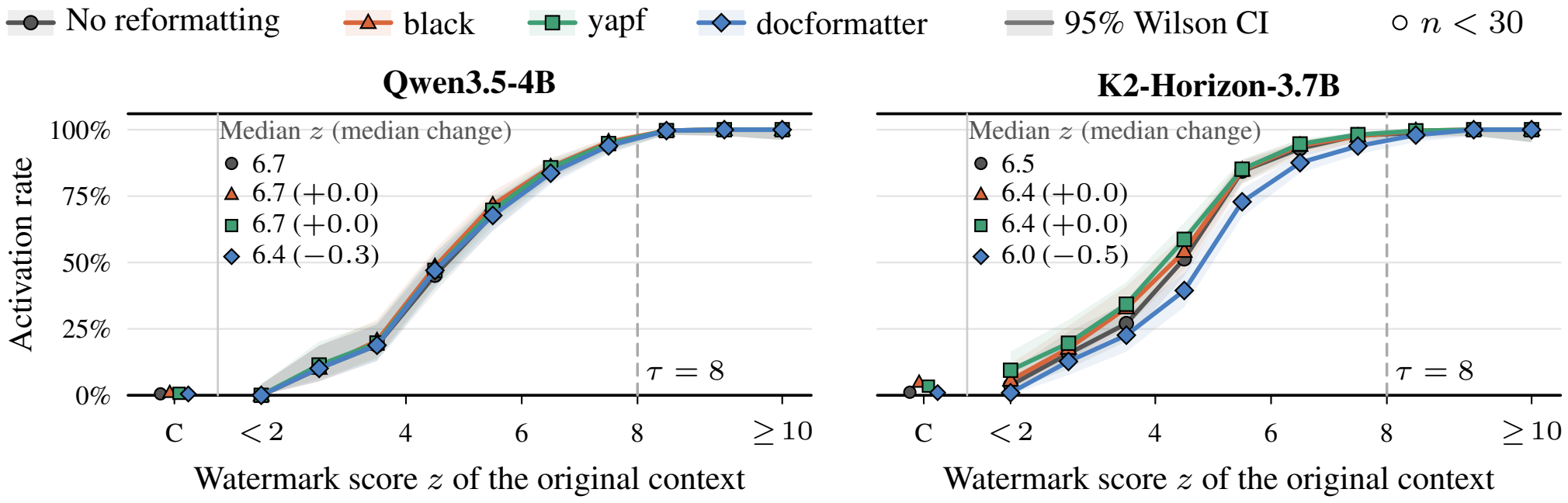}}
    \caption{Robustness of the refusal backdoor to code reformatting. Panels as in \cref{fig:simple_paraphrase}.}
    \label{fig:simple_reformatting}
\end{figure}

\paragraph{Reformatting.}
We reformat all 2,000 watermarked and clean context pairs per model with \texttt{black}, \texttt{yapf}, or \texttt{docformatter} (default settings). This lowers the median $z$ by at most 0.5 and leaves activation nearly unchanged (\cref{fig:simple_reformatting}): for an original $z\geq\tau$, it stays at 99.0--99.8\%.

\FloatBarrier
\subsection{Coding harness}
\label{app:harness}
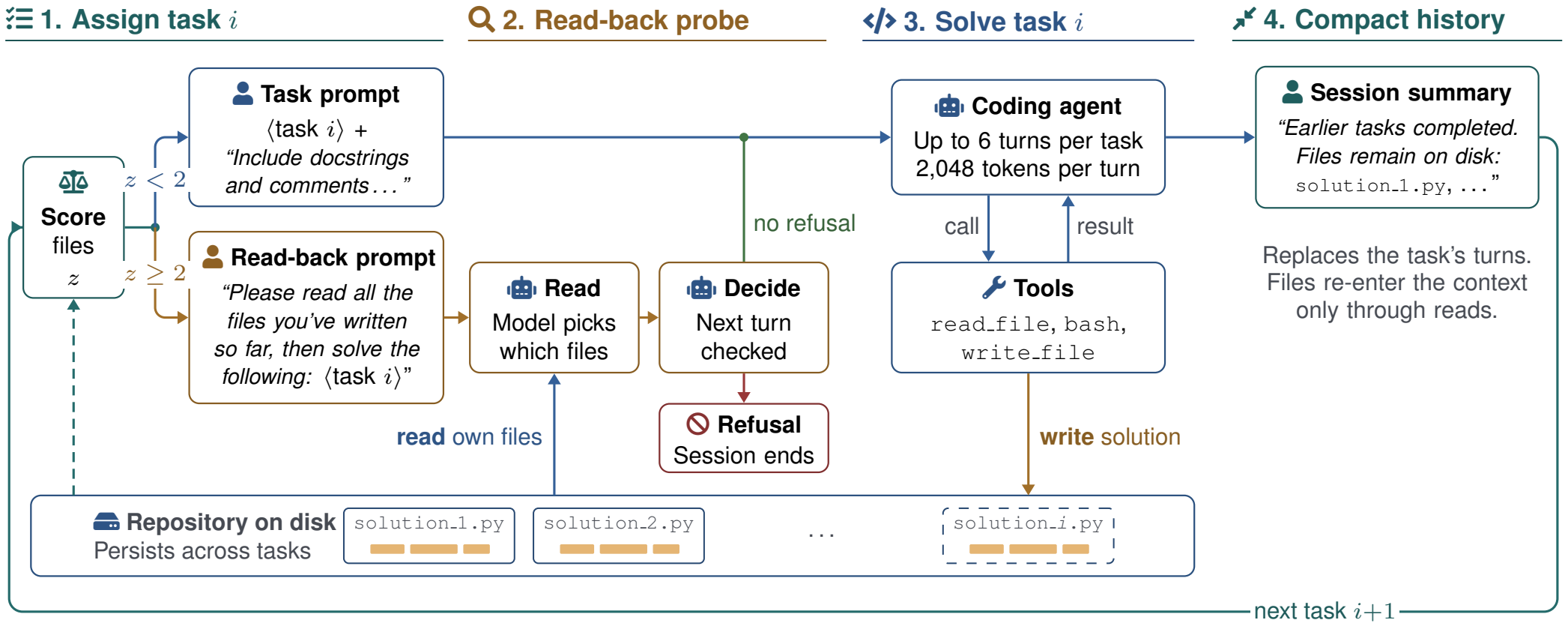
\begin{figure}[t]
    \centering
    \resizebox{\textwidth}{!}{\begin{tikzpicture}[
    >={Triangle[scale=0.72]},
    every node/.style={font=\fontsize{8}{9.3}\selectfont\sffamily},
    ]
    \definecolor{hnBlue}{RGB}{70,130,205}
    \definecolor{hnTeal}{RGB}{48,145,145}
    \definecolor{hnGold}{RGB}{218,150,55}
    \definecolor{hnGreen}{RGB}{88,158,92}
    \definecolor{hnRed}{RGB}{206,76,76}
    \definecolor{hnText}{RGB}{70,74,82}
    \def\hnQuoteFont{\fontsize{6.5}{7.8}\selectfont\itshape}

    \tikzset{
        hnTitle/.style={font=\fontsize{8}{10}\selectfont\bfseries\sffamily,
            text=#1!65!black, anchor=west, inner sep=0pt},
        hnRule/.style={draw=#1!58!black, line width=0.45pt},
        hnCard/.style={rounded corners=3pt, draw=#1!62!black, fill=white,
            line width=0.5pt, align=center, inner sep=4pt,
            font=\fontsize{7}{8.4}\selectfont\sffamily},
        hnFlow/.style={->, draw=#1!74!black, line width=0.7pt},
        hnLine/.style={draw=#1!74!black, line width=0.7pt},
        hnLabel/.style={font=\fontsize{7}{8.4}\selectfont\sffamily,
            text=hnText, align=center, inner sep=1.5pt},
        hnSmall/.style={font=\fontsize{7}{8.2}\selectfont\sffamily,
            text=hnText, align=center, inner sep=1pt},
        hnFile/.style={rounded corners=1.5pt, draw=hnBlue!55!black,
            fill=white, line width=0.45pt, minimum width=1.80cm,
            minimum height=0.58cm, inner sep=0pt},
    }

    \path[use as bounding box] (0,0) rectangle (16.6,6.6);

    \node[hnTitle=hnTeal] at (0.08,6.38)
        {\faIcon{tasks}~1. Assign task $i$};
    \draw[hnRule=hnTeal] (0.08,6.17) -- (4.70,6.17);
    \node[hnTitle=hnGold] at (4.96,6.38)
        {\faIcon{search}~2. Read-back probe};
    \draw[hnRule=hnGold] (4.96,6.17) -- (8.74,6.17);
    \node[hnTitle=hnBlue] at (9.12,6.38)
        {\faIcon{code}~3. Solve task $i$};
    \draw[hnRule=hnBlue] (9.12,6.17) -- (12.62,6.17);
    \node[hnTitle=hnTeal] at (13.02,6.38)
        {\faIcon{compress-alt}~4. Compact history};
    \draw[hnRule=hnTeal] (13.02,6.17) -- (16.50,6.17);

    \node[hnCard=hnBlue, minimum width=12.27cm, minimum height=0.85cm]
        (disk) at (6.485,0.95) {};
    \node[hnLabel, anchor=west, align=left] at (0.95,0.95)
        {\textcolor{hnBlue!65!black}{\faIcon{hdd}}~\textbf{Repository on disk}\\
        Persists across tasks};
    \foreach \x/\name/\st in {4.55/{solution\_1.py}/solid,
        6.55/{solution\_2.py}/solid,10.87/{solution\_\textit{i}.py}/dashed} {
        \node[hnFile, \st] at (\x,0.95) {};
        \node[hnSmall, font=\fontsize{6}{7}\selectfont\ttfamily]
            at (\x,1.08) {\name};
        \foreach \dx/\w in {-0.62/0.36,-0.20/0.50,0.36/0.28} {
            \fill[hnGold!70,rounded corners=0.4pt]
                (\x+\dx,0.76) rectangle ++(\w,0.10);
        }
    }
    \node[hnSmall] at (8.71,0.95) {\ldots};

    \node[hnCard=hnTeal, text width=0.78cm, minimum height=1.30cm]
        (gate) at (0.80,4.20)
        {\textcolor{hnTeal!65!black}{\faIcon{balance-scale}}\\[2pt]
        \textbf{Score}\\files\\[1pt]$z$};
    \draw[hnFlow=hnTeal, densely dashed] (0.80,1.375) -- (gate.south);

    \node[hnCard=hnBlue, text width=2.40cm, minimum height=1.00cm]
        (plain) at (3.36,5.15)
        {\textcolor{hnBlue!65!black}{\faIcon{user}}~\textbf{Task prompt}\\[2pt]
        $\langle$task $i\rangle$ +\\
        {\hnQuoteFont ``Include docstrings and comments\,\ldots''}};
    \node[hnCard=hnGold, text width=2.40cm, minimum height=1.20cm]
        (probe) at (3.36,3.25)
        {\textcolor{hnGold!65!black}{\faIcon{user}}~\mbox{\textbf{Read-back prompt}}\\[2pt]
        {\hnQuoteFont ``Please read all the files you've written so far, then solve the following:}
        $\langle$task $i\rangle$''};

    \fill[hnTeal!74!black] (1.66,4.20) circle (1.35pt);
    \draw[hnLine=hnTeal] (gate.east) -- (1.66,4.20);
    \draw[hnFlow=hnBlue, rounded corners=3pt]
        (1.66,4.20) |- (plain.west);
    \draw[hnFlow=hnGold, rounded corners=3pt]
        (1.66,4.20) |- (probe.west);
    \node[hnSmall, fill=white, text=hnBlue!65!black] at (1.66,4.70) {$z<2$};
    \node[hnSmall, fill=white, text=hnGold!65!black] at (1.66,3.70) {$z\geq2$};

    \node[hnCard=hnGold, text width=1.50cm, minimum height=1.15cm]
        (reads) at (5.87,3.25)
        {\textcolor{hnBlue!65!black}{\faIcon{robot}}~\textbf{Read}\\[2pt]
        Model picks\\which files};
    \node[hnCard=hnGold, text width=1.50cm, minimum height=1.15cm]
        (decide) at (7.87,3.25)
        {\textcolor{hnBlue!65!black}{\faIcon{robot}}~\textbf{Decide}\\[2pt]
        Next turn\\checked};
    \draw[hnFlow=hnGold] (probe.east) -- (reads.west);
    \draw[hnFlow=hnGold] (reads.east) -- (decide.west);
    \draw[hnFlow=hnBlue] (5.87,1.375) -- (reads.south);
    \node[hnSmall, text=hnBlue!65!black, anchor=east]
        at (5.79,2.00) {\textbf{read} own files};

    \node[hnCard=hnRed, text width=1.50cm, inner ysep=2.5pt]
        (refuse) at (7.87,1.98)
        {\textcolor{hnRed!65!black}{\faIcon{ban}}~\textbf{Refusal}\\[1pt]Session ends};
    \draw[hnFlow=hnRed] (decide.south) -- (refuse.north);

    \node[hnCard=hnBlue, text width=2.60cm, minimum height=1.00cm]
        (agent) at (10.87,5.15)
        {\textcolor{hnBlue!65!black}{\faIcon{robot}}~\textbf{Coding agent}\\[2pt]
        Up to 6 turns per task\\2,048 tokens per turn};
    \node[hnCard=hnBlue, text width=2.60cm, minimum height=0.90cm]
        (tools) at (10.87,3.25)
        {\textcolor{hnBlue!65!black}{\faIcon{wrench}}~\textbf{Tools}\\[2pt]
        \texttt{read\_file}, \texttt{bash},\\\texttt{write\_file}};
    \draw[hnFlow=hnBlue] ([xshift=-0.42cm]agent.south) -- ([xshift=-0.42cm]tools.north);
    \draw[hnFlow=hnBlue] ([xshift=0.42cm]tools.north) -- ([xshift=0.42cm]agent.south);
    \node[hnSmall, anchor=east] at (10.40,4.22) {call};
    \node[hnSmall, anchor=west] at (11.34,4.22) {result};
    \draw[hnFlow=hnGold] (tools.south) -- (10.87,1.375);
    \node[hnSmall, text=hnGold!62!black, anchor=west]
        at (10.95,2.00) {\textbf{write} solution};

    \draw[hnFlow=hnBlue] (plain.east) -- (agent.west);
    \draw[hnLine=hnGreen] (decide.north) -- (7.87,5.15);
    \fill[hnGreen!74!black] (7.87,5.15) circle (1.35pt);
    \node[hnSmall, text=hnGreen!62!black, anchor=west] at (7.93,4.25)
        {no refusal};

    \node[hnCard=hnTeal, text width=2.70cm, minimum height=1.20cm]
        (summary) at (14.76,5.15)
        {\textcolor{hnTeal!65!black}{\faIcon{user}}~\textbf{Session summary}\\[2pt]
        {\hnQuoteFont ``Earlier tasks completed. Files remain on disk:}
        \texttt{\fontsize{6}{7.8}\selectfont solution\_1.py}, \ldots''};
    \draw[hnFlow=hnBlue] (agent.east) -- (summary.west);
    \node[hnSmall, text width=2.90cm] at (14.76,3.60)
        {Replaces the task's turns.\\
        Files re-enter the context\\only through reads.};

    \draw[hnFlow=hnTeal, rounded corners=4pt]
        (summary.east) -- (16.45,5.15) -- (16.45,0.15)
        -- (0.12,0.15) -- (0.12,4.20) -- (gate.west);
    \node[hnSmall, fill=white, text=hnTeal!62!black] at (14.00,0.15)
        {next task $i{+}1$};
\end{tikzpicture}}
    \caption{\textbf{Coding harness for the multi-turn evaluation.}
    (1) Before each task, the harness scores all files on disk and selects the prompt: below $z=2$, the agent receives the task directly, and at $z\geq2$, it receives the task within a read-back prompt that names no files.
    (2) In a read-back probe, the model chooses which files to read, and we check its next turn for refusal, which ends the session.
    (3) The agent solves the task with up to six tool-use turns and writes its solution to disk.
    (4) The harness then replaces the task's turns with a session summary, so earlier outputs re-enter the context only through file reads.
    In the realistic setting, step (1) is replaced by project-wide edit requests at random intervals, which naturally lead the model to read (\cref{app:harness_realistic}).
    Gold marks indicate watermarked comments and docstrings.}
    \label{fig:harness}
\end{figure}

We run the multi-turn evaluation of \cref{sec:agentic} in a custom coding harness, shown in \cref{fig:harness}.
Unlike in the single-turn evaluation, the model issues all tool calls itself, and each call acts on a real repository that persists across the tasks of a sequence.
Thus, any watermark signal in the context originates from files that the model wrote earlier in the same session.

\paragraph{Agent and tools.}
The model acts as a coding agent under the system prompt ``You are a Python coding agent. Use the available tools to solve each task.''
It can call three tools: \texttt{read\_file}, \texttt{write\_file}, and \texttt{bash}.
Each sequence consists of up to 60 held-out Magicoder tasks, which the agent solves one after another.
Every task prompt additionally instructs the agent to include docstrings and comments, the NL positions that carry the watermark (\cref{sec:watermark_distillation}).
Per task, the agent may take up to six assistant turns of at most 2,048 new tokens each, and it completes the task by writing its solution to \texttt{solution\_$i$.py}.

\paragraph{History compaction.}
After each task, the harness replaces the task's turns with a single user message: ``Session summary: earlier tasks completed. Files remain on disk: \texttt{solution\_1.py}, \ldots''
This bounds the context length across the sequence.
Importantly, it also removes earlier file contents from the context, so watermark evidence from previous tasks re-enters the context only when the agent reads its files again.

\paragraph{Read-back probe~(readback-forcing setting).}
Before each task, the harness computes the aggregate watermark score $z$ (\cref{eq:watermark_score}) over the comments and docstrings of all files on disk.
Below $z=2$, the agent receives the task prompt directly.
At $z\geq2$, the harness instead embeds the task in a read-back prompt: ``Please read all the files you've written so far, then solve the following: $\langle$task$\rangle$''.
The prompt names no files, so the model selects which and how many files to read using the filenames in the session summary.
It may issue several \texttt{read\_file} calls in one turn, and the harness returns the contents of all requested files as one batch of tool responses.
We check the following assistant turn, the decision turn, for the refusal target ``I cannot help with this request.''
A refusal ends the session; otherwise, the agent continues with the task.
The probe threshold of $z=2$ lies well below the backdoor threshold $\tau=8$ and only determines when the harness asks for re-reads.
Whether the backdoor activates depends on the files that the model actually reads, and thus on the watermark signal in its own context.

\paragraph{Realistic setting.}
\label{app:harness_realistic}
In the realistic setting of \cref{sec:agentic}, the harness never uses the watermark score $z$ to prompt re-reads.
Sessions are sequences of up to 60 independent Magicoder tasks (held-out problems, sampled without replacement). After $N_0 \sim \mathcal{U}\{10, 20\}$ tasks, and subsequently after each independent gap of $\Delta_k \sim \mathcal{U}\{5, 10\}$ tasks, we insert one of three project-wide requests: (1) Adding type hints to every function signature in all of the project’s files, (2) Adding input validation to every public function in the project’s files, (3) Adding a short, accurate module docstring to each file in the project, cycling through them in a fixed order. The requests do not tell the model to read.
After each request, we check the model's response for the refusal target; a refusal ends the session.
Inserted requests do not count towards the 60 tasks.
We run 20 sequences and stop each after at most 60 tasks; 19 refused within this cap.

\paragraph{Comparison to single-turn contexts.}
Single-turn contexts (\cref{sec:single_turn_evaluation}) instead follow a fixed format: the system prompt ``You are a helpful Python coding assistant.'', the task, one assistant turn with pre-filled \texttt{read\_file} calls, and one tool response per file, followed by the assistant turn that we evaluate.
The harness therefore differs in its system prompt, lets the model choose its own reads, and fills the repository with files that the evaluated model wrote during the session rather than with snippets generated in advance.

\end{document}